\documentclass[aap]{imsart}
\makeatletter\def\journal@name{}\makeatother 
\RequirePackage{cmap}
\input{glyphtounicode}\pdfgentounicode=1
\RequirePackage{amsthm,amsmath,amssymb,amsfonts,mathrsfs}
\RequirePackage[numbers]{natbib}
\RequirePackage{mathtools,booktabs,array,enumitem,adjustbox,graphicx,xcolor}
\RequirePackage[colorlinks,citecolor=blue,linkcolor=blue,urlcolor=blue]{hyperref}
\usepackage{adjustbox}
\usepackage{multirow}
\startlocaldefs
\setpkgattr{title}{case}{} 
\setpkgattr{author}{size}{\normalsize\upshape}
\def\fnms@size#1{#1}\def\snm@size#1{#1} 
\theoremstyle{plain}
\newtheorem{theorem}{Theorem}
\newtheorem{proposition}[theorem]{Proposition}
\newtheorem{lemma}[theorem]{Lemma}
\newtheorem{corollary}[theorem]{Corollary}
\theoremstyle{definition}
\newtheorem{definition}{Definition}

\newcommand{\R}{\mathbb{R}}

\newcommand{\E}{\mathbb{E}}
\renewcommand{\Pr}{\mathbb{P}}
\newcommand{\Vol}{\mathrm{Vol}}
\newcommand{\Bin}{\mathrm{Bin}}

\newcommand{\eqdef}{\coloneqq}

\newcommand{\T}{\mathbb{T}}

\numberwithin{equation}{section}
\endlocaldefs

\begin{document}

\setpkgattr{author}{prefix}{}
\begin{frontmatter}
\title{Asymptotic Shannon and R\'enyi entropies of hard random geometric graphs}
\runtitle{Shannon and R\'enyi entropies of hard RGGs}

\begin{aug}
\author[A]{\fnms{Mingao}~\snm{Yuan}\ead[label=e1]{myuan2@utep.edu}}
\address[A]{Department of Mathematical Sciences, The University of Texas at El Paso, El Paso, Texas 79968, USA, \printead{e1}}
\end{aug}

\begin{abstract}
We study three entropies of a hard random geometric graph: the Shannon entropy, the collision entropy (R\'enyi entropy of order $2$), and the min-entropy (R\'enyi entropy of order $\infty$). In this model, $n$ vertices are placed independently and uniformly on the $m$-dimensional unit torus $\T^m$, and two vertices are adjacent if their $\ell_\infty$ distance is at most a connection radius $r_n$. We determine the leading-order asymptotics of all three entropies in every regime, from a fixed radius down to a vanishing radius $r_n=o(1)$. The leading-order behavior depends on the order of magnitude of $r_n$, and the three entropies exhibit markedly different behavior. In particular, unlike the Shannon entropy, the R\'enyi entropies undergo a phase transition at $nr_n^m=1$: they are of order $n$ when $nr_n^m\to\lambda\in(0,1)$ and of order $n\log_2 n$ when $nr_n^m\to\lambda>1$. In the critical regime $nr_n^m\to1$, their order lies strictly between $n$ and $n\log_2 n$ and depends on the rate of convergence of $nr_n^m$ to $1$.
\end{abstract}



\end{frontmatter}

\section{Introduction}\label{sec:intro}

Entropy is a fundamental measure of the average level of uncertainty in information theory. Shannon \cite{Shannon48} introduced the entropy $H(X)$ of a discrete random variable $X$---taking values in a countable set $\mathcal X$ with probability mass function $p(x)=\Pr(X=x)$---to quantify the information produced by a source and determine the fundamental limits of data compression and reliable communication over noisy channels. It measures the average uncertainty about $X$, or equivalently the average amount of information gained by observing $X$. Explicitly,
\[
H(X)=-\sum_{x\in\mathcal X}p(x)\log_2p(x),
\]
with the convention $0\log_2 0=0$. Since its introduction, the Shannon entropy has found applications in many fields, for example in statistical mechanics \cite{Jaynes57}, in biology \cite{GF07}, and in quantum chemistry \cite{RFMP26}.

The R\'enyi entropies form a generalized family of information measures that preserve the basic properties of the Shannon entropy \cite{Renyi}. By restricting additivity to independent random variables and aggregating the information content of the outcomes via an exponential mean rather than an arithmetic mean, R\'enyi formulated a one-parameter family of entropies $H_\alpha$ of order $\alpha\in(0,1)\cup(1,\infty)$,
\[
H_\alpha(X)=\frac1{1-\alpha}\log_2\sum_{x\in\mathcal X}p(x)^\alpha.
\]
The Shannon entropy is the limit as $\alpha\to1$, and higher orders place greater weight on more probable outcomes. Two special cases of the R\'enyi entropies are of particular importance. The collision entropy $H_2(X)$, of order $\alpha=2$, is the negative logarithm of the probability that two independent copies of $X$ coincide, and the min-entropy $H_\infty(X)$, the limit as $\alpha\to\infty$, is the negative logarithm of the probability of the most likely outcome:
\[
H_2(X)=-\log_2\sum_{x\in\mathcal X}p(x)^2,\qquad H_\infty(X)=-\log_2\max_{x\in\mathcal X}p(x).
\]
The R\'enyi entropies also play a prominent role in information theory and beyond~\cite{BBCM95,Hughes09,BPP12,CBTW17,NZ96,KRS09}.

Over the past few decades, networks have become a major focus of research, finding widespread applications across the social, biological, and physical sciences \cite{New03,BS09,BMBL09,HRP08,KRHP09}. The Erd\H{o}s--R\'enyi random graph is a classical random network model \cite{ER59}, in which each pair of nodes is joined by an edge independently with the same probability. In many real-world networks, however, the nodes are embedded in space, and connections are more likely between nodes that are close to each other \cite{HRP08,BS18,DGP18,DD23}. The random geometric graph (RGG) is the basic model of such spatial networks: its nodes are placed at random in a metric space, and two nodes are adjacent if and only if their distance is at most a connection radius \cite{Gil61,Penrose,DD23}. In contrast to the Erd\H{o}s--R\'enyi graph, the RGG reproduces realistic features of spatial networks, such as edge dependence and high clustering \cite{DC02,BB17}. RGGs have thus received significant attention in both theory and applications \cite{HRP08,KRHP09,ABS21,GRK05,BDER16,BB24,Yuan,YY26}.

Driven by the demand for scalable storage of massive graph datasets, the study of graph compression has gained considerable momentum in recent years \cite{BH18}. The Shannon entropy establishes the theoretical lower bound for lossless graph compression \cite{CT} and serves as a cornerstone of the field. A substantial body of work has aimed to characterize the Shannon entropy of various random graph models \cite{CS12,CDG18,BD25,BD26a,BD26b,PHSvK22,VCB}. For example, Choi and Szpankowski \cite{CS12} determined an asymptotic expression for the Shannon entropy of the unlabeled Erd\H{o}s--R\'enyi graph. Baker and Dettmann \cite{BD25} calculated exactly the entropy of hard RGGs with three nodes on the one-dimensional cube and torus. For the one-dimensional hard RGG with constant average degree, Paton, Hartle, Stepanyants, van der Hoorn and Krioukov \cite{PHSvK22} proved that the Shannon entropy has order $n\log_2 n$, but did not identify the leading constant. Recently, Vippathalla, Coon and Badiu \cite{VCB} showed that the Shannon entropy of an RGG with $n$ nodes on the $m$-dimensional torus, with the Euclidean distance and a fixed radius $r\le1/4$, is asymptotically $mn\log_2 n$. How the entropy of an RGG scales when the radius depends on $n$ was left open in \cite{VCB}. Moreover, all these works focus on the Shannon entropy, and the collision entropy and the min-entropy of random geometric graphs do not appear to have been studied.

In this paper, we determine the asymptotic behavior of the Shannon entropy, the collision entropy and the min-entropy of a hard random geometric graph. In this graph, $n$ vertices are placed independently and uniformly on the unit torus $\T^m$, and two vertices are adjacent if their toroidal $\ell_\infty$ distance is at most a connection radius $r_n$ \cite{YY26,BB24}. We denote the resulting random graph by $G_n$ (Definition~\ref{def:rgg}). This model is a hard random geometric graph, a variant of the random geometric graph introduced by Gilbert~\cite{Gil61}; see \cite{Penrose,DD23} for further references. It is called hard because two vertices are joined if and only if their distance is at most the radius, in contrast to soft models, in which the connection probability varies with the distance. It captures the edge dependencies found in many real-world networks, while the $\ell_\infty$ distance renders theoretical computation and analysis tractable. We consider the entropies over the full range of radii, that is, for a fixed radius $r_n=r\in(0,1/2)$ and for a vanishing radius $r_n\to0$.

Our main results are summarized in Tables~\ref{tab:summary}, \ref{tab:collision}, and~\ref{tab:min}. For the Shannon entropy $H(G_n)$ (Table~\ref{tab:summary}), the asymptotic scaling is $mn\log_2(nr_n^{m-1})$ in the dense regime ($nr_n^m\to\infty$), $c_{m,\lambda}\,n\log_2 n$ in the thermodynamic regime ($nr_n^m\to\lambda\in(0,\infty)$), and $2^{m-1}n^2r_n^m\log_2(1/r_n^m)$ in the sparse regime ($nr_n^m\to0$). Here $c_{m,\lambda}=1-\kappa(2^m\lambda)$ is a constant depending on $m$ and $\lambda$, where $\kappa(2^m\lambda)$ is the limiting number of connected components per vertex. For $m=1$, $c_{1,\lambda}=1-e^{-\lambda}$. After rescaling, this coincides with the lower bound of \cite{PHSvK22} for the one-dimensional model on an interval, which is therefore sharp (see the discussion after Theorem~\ref{thm:thermo}). Since the expected degree of a vertex is $(n-1)(2r_n)^m$, which is of order $nr_n^m$, these results show that $H(G_n)$ is of order $n\log_2 n$ whenever the expected degree is bounded away from zero, and that $H(G_n)=o(n\log_2 n)$ when the expected degree tends to zero. The leading terms of the collision entropy $H_2(G_n)$ and the min-entropy $H_\infty(G_n)$ in every regime are shown in Tables~\ref{tab:collision} and~\ref{tab:min}, where $\gamma_{m,r}$ (fixed radius) and $\tau_{m,\lambda}$ (thermodynamic regime with $\lambda<1$) are constants defined in Section~\ref{sec:regimes}.

\begin{table}[h]
\centering
\caption{Leading order of $H(G_n)$, with constants $r$, $\lambda$, and $c_{m,\lambda}$.}
\label{tab:summary}
\small
\renewcommand{\arraystretch}{1.6}
\setlength{\tabcolsep}{24pt}
\begin{tabular}{@{}ll@{}}
\toprule
Regime & Shannon Entropy\\
\midrule
$r_n=r\in(0,\frac12)$ & $H(G_n)\sim mn\log_2 n$\\
$r_n\to0$, $nr_n^m\to\infty$ & $H(G_n)\sim mn\log_2\big(nr_n^{m-1}\big)$\\
$nr_n^m\to\lambda\in(0,\infty)$ & $H(G_n)\sim c_{m,\lambda}\,n\log_2 n$\\
$nr_n^m\to0$ & $H(G_n)\sim2^{m-1}\,n^2r_n^m\log_2\frac1{r_n^m}$\\
$n^2r_n^m\log_2 n\to0$ & $H(G_n)\to0$\\
\bottomrule
\end{tabular}
\end{table}

\begin{table}[h]
\centering
\caption{Leading order of $H_2(G_n)$, with constants $r$, $\lambda$, $\gamma_{m,r}$, and $\tau_{m,\lambda}$.}
\label{tab:collision}
\small
\renewcommand{\arraystretch}{1.6}
\setlength{\tabcolsep}{24pt}
\begin{tabular}{@{}ll@{}}
\toprule
Regime & Collision Entropy\\
\midrule
$r_n=r\in(0,\frac12)$ & $H_2(G_n)\sim n\log_2\frac1{\gamma_{m,r}}$\\
$r_n\to0$, $nr_n^m\to\infty$ & $H_2(G_n)\sim mn\log_2\frac1{r_n}$\\
$nr_n^m\to\lambda>1$ & $H_2(G_n)\sim\big(1-\frac1\lambda\big)\,n\log_2 n$\\
$\frac{\log_2\log_2 n}{\log_2 n}\ll nr_n^m-1\ll1$ & $H_2(G_n)\sim(nr_n^m-1)\,n\log_2 n$\\
$nr_n^m-1\asymp\frac{\log_2\log_2 n}{\log_2 n}$ & $H_2(G_n)\sim2mn\log_2\log_2 n+(nr_n^m-1)\,n\log_2 n$\\
$|nr_n^m-1|\ll\frac{\log_2\log_2 n}{\log_2 n}$ & $H_2(G_n)\sim2mn\log_2\log_2 n$\\
$\frac{\log_2\log_2 n}{\log_2 n}\lesssim1-nr_n^m\ll1$ & $H_2(G_n)\sim2mn\log_2\frac1{1-nr_n^m}$\\
$nr_n^m\to\lambda\in(0,1)$ & $H_2(G_n)\sim2\tau_{m,\lambda}\,n$\\
$nr_n^m\to0$ & $H_2(G_n)\sim2^m\,n^2r_n^m\log_2 e$\\
$n^2r_n^m\to0$ & $H_2(G_n)\to0$\\
\bottomrule
\end{tabular}
\end{table}

\begin{table}[h]
\centering
\caption{Leading order of $H_\infty(G_n)$, with constants $r$, $\lambda$, and $\tau_{m,\lambda}$.}
\label{tab:min}
\small
\renewcommand{\arraystretch}{1.6}
\setlength{\tabcolsep}{24pt}
\begin{tabular}{@{}ll@{}}
\toprule
Regime & Min-Entropy\\
\midrule
$r_n=r\in(0,\frac12)$ & $H_\infty(G_n)\sim mn\log_2\frac1r$\\
$r_n\to0$, $nr_n^m\to\infty$ & $H_\infty(G_n)\sim mn\log_2\frac1{r_n}$\\
$nr_n^m\to\lambda>1$ & $H_\infty(G_n)\sim\big(1-\frac1\lambda\big)\,n\log_2 n$\\
$\frac{\log_2\log_2 n}{\log_2 n}\ll nr_n^m-1\ll1$ & $H_\infty(G_n)\sim(nr_n^m-1)\,n\log_2 n$\\
$nr_n^m-1\asymp\frac{\log_2\log_2 n}{\log_2 n}$ & $H_\infty(G_n)\sim mn\log_2\log_2 n+(nr_n^m-1)\,n\log_2 n$\\
$|nr_n^m-1|\ll\frac{\log_2\log_2 n}{\log_2 n}$ & $H_\infty(G_n)\sim mn\log_2\log_2 n$\\
$\frac{\log_2\log_2 n}{\log_2 n}\lesssim1-nr_n^m\ll1$ & $H_\infty(G_n)\sim mn\log_2\frac1{1-nr_n^m}$\\
$nr_n^m\to\lambda\in(0,1)$ & $H_\infty(G_n)\sim\tau_{m,\lambda}\,n$\\
$nr_n^m\to0$ & $H_\infty(G_n)\sim2^{m-1}\,n^2r_n^m\log_2 e$\\
$n^2r_n^m\to0$ & $H_\infty(G_n)\to0$\\
\bottomrule
\end{tabular}
\end{table}

The three entropies behave very differently. For a fixed radius, $H(G_n)\sim mn\log_2 n$, whereas $H_\infty(G_n)$ and $H_2(G_n)$ are of order $n$. Thus the Shannon entropy is larger than the collision entropy and the min-entropy by a factor of order $\log_2 n$. A similar statement holds in the thermodynamic regime with $nr_n^m\to\lambda<1$. In the sparse regime, $H(G_n)\to0$ if and only if $n^2r_n^m\log_2 n\to0$, whereas $H_2(G_n)\to0$ and $H_\infty(G_n)\to0$ if and only if $n^2r_n^m\to0$. Another notable difference arises in the critical regime $nr_n^m\to1$. The Shannon entropy is of order $n\log_2 n$ in this regime. By contrast, the R\'enyi entropies undergo a phase transition at $nr_n^m=1$: they are of order $n$ when $nr_n^m\to\lambda\in(0,1)$ and of order $n\log_2 n$ when $nr_n^m\to\lambda>1$. In the critical regime, $n\ll H_\infty(G_n)\le H_2(G_n)\ll n\log_2 n$, and the order varies with the rate of convergence. For example, when $nr_n^m=1$, $H_\infty(G_n)\sim mn\log_2\log_2 n$ and $H_2(G_n)\sim2mn\log_2\log_2 n$. By contrast, when $nr_n^m=1+(\log_2\log_2 n)^2/\log_2 n$, both are asymptotic to $n(\log_2\log_2 n)^2$.

Our proofs proceed as follows. For the Shannon entropy, the upper bounds come from counting the graphs that can occur, or from the entropies of the individual edges, and the lower bounds from estimates of the volumes of intersections of balls. In the thermodynamic regime, both bounds are expressed through the number of connected components. For the R\'enyi entropies, the upper bounds come from explicit configurations that produce many collisions, and the lower bounds rely mainly on covers of realizable graphs by cliques and on rooted spanning forests of the connected components. A detailed overview of the tools used in each regime is given at the beginning of Section~\ref{sec:proofs}.

The rest of the paper is organized as follows. Section~\ref{sec:models} introduces the model, the entropies and the limiting constants. Section~\ref{sec:shannon} presents the results for the Shannon entropy, and Section~\ref{sec:renyi} those for the collision entropy and the min-entropy. All proofs are given in Section~\ref{sec:proofs}.

\section{Models and entropies}\label{sec:models}

\subsection{Notation}\label{sec:notation}

Throughout, $\T^m=[0,1]^m$ is the unit cube with opposite faces identified, that is, $\T^m=(\R/\mathbb Z)^m$. For $s,t\in\R/\mathbb Z$ let
\[
\rho(s,t)=\min\bigl\{|s-t|,\;1-|s-t|\bigr\}
\]
be the distance on the circle, computed from representatives in $[0,1)$. The torus is equipped with the toroidal $\ell_\infty$ distance
\[
d(x,y)=\max_{1\le l\le m}\rho(x_l,y_l),\qquad x,y\in\T^m.
\]
For $x\in\T^m$ and $r\ge0$, $B(x,r)=\{y\in\T^m:d(x,y)\le r\}$ is the closed ball of radius $r$, and $\Vol$ denotes the Lebesgue measure on $\T^m$ (and, likewise, on $\T^{2m}$ and on subsets of these spaces).

All limits are as $n\to\infty$. For positive sequences $a_n$ and $b_n$ we write $a_n\sim b_n$ if $a_n/b_n\to1$; $a_n\ll b_n$ or $a_n=o(b_n)$ if $a_n/b_n\to0$; $a_n=O(b_n)$, also written $a_n\lesssim b_n$, if $a_n\le Cb_n$ for a constant $C$; and $a_n=\Theta(b_n)$, also written $a_n\asymp b_n$, if $cb_n\le a_n\le Cb_n$ for constants $0<c\le C$. Constants may depend on $m$, and on $r$ when the radius is fixed. Throughout, $\log_2$ is the logarithm to base $2$, so that entropies are measured in bits, and $\ln$ is the natural logarithm. Further, $h_2(x)=-x\log_2 x-(1-x)\log_2(1-x)$ is the binary entropy function, $x_+=\max\{x,0\}$, $[n]=\{1,\dots,n\}$, $\mathbf 1\{E\}$ is the indicator function, equal to $1$ if the statement $E$ holds and to $0$ otherwise, and $\Bin(k,p)$ is the binomial law.

\subsection{The random geometric graph}\label{sec:model}

\begin{definition}[Random geometric graph]\label{def:rgg}
Let $m\ge1$, $n\ge2$ and $0<r_n<1/2$. Let $X_1,\dots,X_n$ be i.i.d.\ uniform on $\T^m$. The random geometric graph $G_n$ is the graph on the vertex set $[n]$ in which $i$ and $j$ are adjacent ($i\sim j$) if and only if $d(X_i,X_j)\le r_n$. Equivalently, its adjacency matrix $A=(A_{ij})$ is given by $A_{ij}=\mathbf 1\{d(X_i,X_j)\le r_n\}$ for $i<j$, $A_{ji}=A_{ij}$ and $A_{ii}=0$.
\end{definition}

The graph $G_n$ is a hard random geometric graph on the torus \cite{DD23,BB24,Yuan,YY26}. The $\ell_\infty$ distance has the advantage that computations are considerably easier, because two vertices are adjacent if and only if their coordinates are within circular distance $r_n$ in every coordinate. Hence $G_n$ is the intersection of $m$ independent one-dimensional random geometric graphs, one for each coordinate. The ball $B(x,r_n)$ in the metric $d$ is a product of $m$ arcs of length $2r_n$, so its volume is $(2r_n)^m$ wherever $x$ lies. Every pair of vertices is therefore adjacent with probability exactly $(2r_n)^m$, and the expected degree is $(n-1)(2r_n)^m$. The diameter of $(\T^m,d)$ is $1/2$, so the graph is complete when $r_n\ge1/2$, and the range $r_n\in(0,1/2)$ covers every nontrivial radius. Moreover, the edges of $G_n$ are determined by the vertex positions and are therefore dependent (although any two edges are independent). Hence the graph $G_n$ with the $\ell_\infty$ distance captures edge dependence, while keeping explicit computations and analysis tractable.

\subsection{Shannon and R\'enyi entropies}\label{sec:entropies}

Let $\mathcal{A}_n$ be the set of all graphs on $[n]=\{1,2,\dots,n\}$, where $\emptyset\in\mathcal{A}_n$ represents the graph without edges.

\begin{definition}[Entropies]\label{def:entropy}
Let $G$ be a random graph on $[n]$ with probability mass function $p(g)=\Pr(G=g)$ for $g\in\mathcal{A}_n$. The Shannon entropy of $G$ is
\[
H(G)=-\sum_{g\in\mathcal{A}_n}p(g)\log_2 p(g).
\]
For $\alpha\in(0,1)\cup(1,\infty)$, the R\'enyi entropy of order $\alpha$ is
\[
H_\alpha(G)=\frac1{1-\alpha}\log_2\sum_{g\in\mathcal{A}_n}p(g)^\alpha.
\]
In particular, the \emph{collision entropy} $H_2(G)$ and the \emph{min-entropy} $H_\infty(G)$ are
\[
H_2(G)=-\log_2\sum_{g\in\mathcal{A}_n}p(g)^2,\qquad H_\infty(G)=-\log_2\max_{g\in\mathcal{A}_n}p(g).
\]
\end{definition}

The R\'enyi entropy $H_\alpha(G)$ is nonincreasing in $\alpha$, tends to $H(G)$ as $\alpha\to1$, and tends to $H_\infty(G)$ as $\alpha\to\infty$ \cite{Renyi}. The collision entropy satisfies
\[
H_2(G)=-\log_2\Pr(G=G'),
\]
where $G'$ is an independent copy of $G$. For $G=G_n$, the copy $G'_n$ is defined by i.i.d.\ uniform points $X'_1,\dots,X'_n$ that are independent of $X_1,\dots,X_n$. The min-entropy is the negative logarithm of the probability of guessing $G$ correctly in a single attempt with the best possible guess. Since $\big(\max_gp(g)\big)^2\le\sum_gp(g)^2\le\max_gp(g)$ and $H_\alpha$ is nonincreasing in $\alpha$, the three entropies are related by
\begin{equation}\label{eq:renyi-order}
H_\infty(G)\ \le\ H_2(G)\ \le\ \min\big\{H(G),\,2H_\infty(G)\big\}.
\end{equation}
All entropies in this paper are those of the labeled graph $G_n$ on the vertex set $[n]$, in which graphs that differ by a relabeling of the vertices are distinct. The entropy of the unlabeled graph is smaller by at most $\log_2 n!$.

\subsection{Regimes and limiting constants}\label{sec:regimes}

The regimes are distinguished by whether the radius is fixed and, if $r_n\to0$, by the limit of $nr_n^m$. We consider a fixed radius $r_n=r\in(0,1/2)$ and three regimes for $r_n\to0$: the \emph{dense} regime $nr_n^m\to\infty$, the \emph{thermodynamic} regime $nr_n^m\to\lambda\in(0,\infty)$, and the \emph{sparse} regime $nr_n^m\to0$. The expected number of edges is $\binom n2(2r_n)^m$. It is of order $n^2$ for a fixed radius, of larger order than $n$ but smaller order than $n^2$ in the dense regime, of order $n$ in the thermodynamic regime, and of smaller order than $n$ in the sparse regime.

In the thermodynamic regime we put $\mu=2^m\lambda$, which is the limiting expected degree. In this regime the Shannon entropy depends on the constant $c_{m,\lambda}$, and, for $\lambda<1$, the R\'enyi entropies depend on the constant $\tau_{m,\lambda}$. For a fixed radius $r$, the collision entropy depends on the constant $\gamma_{m,r}$. All three constants are defined below.

\emph{Components per vertex.} Let $\mathcal P_\lambda$ be a homogeneous Poisson process of intensity $\lambda$ on $\R^m$, add a point at the origin, and join two points at $\ell_\infty$ distance at most $1$. Let $C_0$ be the connected component of the origin. Its mean degree is $\mu=2^m\lambda$, and we set
\begin{equation}\label{eq:kappa}
c_{m,\lambda}\eqdef1-\kappa(\mu),\qquad\kappa(\mu)\eqdef\E\Big[\frac1{|C_0|}\Big]=\sum_{s\ge1}\frac{\Pr(|C_0|=s)}{s},
\end{equation}
with $1/\infty\eqdef0$. By Lemma~\ref{lem:kappa}, $\kappa(2^m\lambda)$ is the limiting number of connected components of $G_n$ per vertex. The constant $c_{m,\lambda}$ depends on $m$ both through $\mu=2^m\lambda$ and through the dimension of the Poisson Boolean model. For $m=1$, $c_{1,\lambda}=1-e^{-\lambda}$ (Theorem~\ref{thm:thermo}).

\emph{Hard-cube free energy.} For $0<\lambda<1$ and $n\ge1$, let $Z_n(\rho)$ be the probability that $n$ independent uniform points on $\T^m$ are pairwise at $\ell_\infty$ distance greater than $\rho$, which is the probability that $G_n$ with $r=\rho$ has no edges. For every sequence $\rho_n$ with $n\rho_n^m\to\lambda$, the limit
\begin{equation}\label{eq:tau}
\tau_{m,\lambda}\eqdef\lim_{n\to\infty}-\frac1n\log_2 Z_n(\rho_n)
\end{equation}
exists, is finite and positive, and depends only on $m$ and $\lambda$. The function $\lambda\mapsto\tau_{m,\lambda}$ is nondecreasing and continuous on $(0,1)$ (Proposition~\ref{lem:hardcube}). The constant $\tau_{m,\lambda}$ is the exponential rate of the probability that $G_n$ has no edges; equivalently, it is the free energy of a gas of hard cubes at packing fraction $\lambda$.

\emph{Collision constant.} For a fixed radius, we need a collision constant that governs the collision entropy. We call a set $\mathcal K\subseteq\T^m\times\T^m$ \emph{consistent} if, for any two points $(x,x')$ and $(y,y')$ of $\mathcal K$, $d(x,y)<r$ implies $d(x',y')\le r$, and $d(x',y')<r$ implies $d(x,y)\le r$. We put
\begin{equation}\label{eq:gamma}
\gamma_{m,r}\eqdef\sup\big\{\Vol(\mathcal K):\ \mathcal K\subseteq\T^m\times\T^m\ \text{measurable and consistent}\big\},
\end{equation}
where $\Vol(\mathcal K)$ is the Lebesgue measure of $\mathcal K$ in $\T^{2m}$. If the positions $(X_i,X'_i)$ of every vertex in two independent copies of $G_n$ lie in a consistent set, then the two copies are almost surely the same graph.

\section{Shannon entropy}\label{sec:shannon}

This section presents our results on the Shannon entropy $H(G_n)$, which are summarized in Table~\ref{tab:summary}. We begin with a fixed radius before letting $r_n\to0$, treating the dense, thermodynamic and sparse regimes, distinguished by the limiting behavior of $nr_n^m$, in order of decreasing radius. The proofs are given in Section~\ref{sec:proofs-shannon}.

\begin{theorem}[Fixed radius]\label{thm:fixed}
Fix $r_n=r\in(0,1/2)$. Then there exists a constant $C=C(m,r)>0$ such that, for every $n\ge2$,
\[
mn\log_2 n-Cn\ \le\ H(G_n)\ \le\ mn\log_2 n+mn\log_2(8e).
\]
\end{theorem}

Since the graph is complete for $r\ge1/2$, Theorem~\ref{thm:fixed} covers every nontrivial fixed radius. It is the analogue of the result of~\cite{VCB} for the toroidal $\ell_\infty$ distance instead of the Euclidean distance. It holds for every $r\in(0,1/2)$ instead of only $r\le1/4$, and its bounds are non-asymptotic, valid for every $n\ge2$. In particular, for a fixed radius the Shannon entropy is of exact order $n\log_2 n$; that is,
\[
H(G_n)=mn\log_2 n+O(n)\sim mn\log_2 n.
\]

We now let the radius vanish, starting with the dense regime $nr_n^m\to\infty$, in which the expected degree $(n-1)(2r_n)^m$ tends to infinity. The next theorem gives two-sided bounds, and the discussion after it identifies the leading term.

\begin{theorem}[Dense regime]\label{thm:dense}
Let $r_n\to0$ with $nr_n^m\to\infty$. Then
\[
mn\log_2\big(nr_n^{m-1}\big)-O\Big(n+\frac{\log_2 n}{r_n^m}\Big)\ \le\ H(G_n)\ \le\ mn\log_2\big(nr_n^{m-1}\big)+O(n).
\]
\end{theorem}

We check that the error terms in Theorem~\ref{thm:dense} are of lower order. Since $nr_n^m\to\infty$, we have $r_n^{-m}\log_2 n\ll n\log_2 n$. Also
\[
nr_n^{m-1}=(nr_n^m)^{\frac{m-1}{m}}\,n^{\frac1m}\ge n^{\frac1m}
\]
for all large $n$, with $nr_n^{m-1}\gg n^{\frac1m}$ when $m\ge2$, so $\log_2\big(nr_n^{m-1}\big)\ge\frac1m\log_2 n\to\infty$ for $m\ge1$. Hence both error terms are $o\big(n\log_2(nr_n^{m-1})\big)$, and
\[
H(G_n)=mn\log_2\big(nr_n^{m-1}\big)\,(1+o(1)).
\]

Next, in the thermodynamic regime $nr_n^m\to\lambda\in(0,\infty)$, the expected degree tends to the constant $\mu=2^m\lambda$, and the leading term of the Shannon entropy is governed by the constant $c_{m,\lambda}$ of Section~\ref{sec:regimes}.

\begin{theorem}[Thermodynamic regime]\label{thm:thermo}
Let $nr_n^m\to\lambda\in(0,\infty)$, put $\mu=2^m\lambda$. Then
\[
H(G_n)=c_{m,\lambda}\,n\log_2 n\,(1+o(1)),
\]
where $c_{m,\lambda}$ is the constant defined in~\eqref{eq:kappa}, $c_{1,\lambda}=1-e^{-\lambda}$, and
\[
\max\Big\{1-\frac{1-e^{-\mu}}{\mu},\ \frac{1-e^{-\mu}}2\Big\}\ \le\ c_{m,\lambda}\ \le\ \min\Big\{\frac\mu2,\ 1-e^{-\mu}\Big\}.
\]
\end{theorem}

For $m=1$, Theorem~\ref{thm:thermo} can be compared with the work of Paton et al.~\cite{PHSvK22}, who consider $n$ points on an interval of length $n$ with a fixed connection distance, so that the average degree $\bar k$ is constant; rescaling to unit length gives $nr_n\to\bar k/2$, that is, $\mu=\bar k$. They derive the asymptotic bounds
\[
(1-e^{-\frac{\bar k}2})\,n\log_2 n\,(1-o(1))\le H(G_n)\le n\log_2 n\,(1+o(1)).
\]
Theorem~\ref{thm:thermo} shows that their lower bound is the exact leading term. Their model lives on an interval rather than a circle. The proof of Theorem~\ref{thm:thermo} carries over to the interval.

Finally, in the sparse regime $nr_n^m\to0$, the expected degree tends to zero and most vertices are isolated.

\begin{theorem}[Sparse regime]\label{thm:sparse}
Let $nr_n^m\to0$. Then
\[
\binom n2(2r_n)^m\big(1-n(2r_n)^m\big)\,m\log_2\frac1{2r_n}\ \le\ H(G_n)\ \le\ \binom n2(2r_n)^m\Big(m\log_2\frac1{2r_n}+O(1)\Big).
\]
\end{theorem}

In this regime, the entropy is
\[
H(G_n)=2^{m-1}\,n^2r_n^m\log_2\frac1{r_n^m}\,(1+o(1)).
\]
Since
\[
\log_2\frac1{r_n^m}=2\log_2 n+\log_2\frac1{n^2r_n^m},
\]
it follows that
\[
H(G_n)\sim2^{m-1}\Big(2n^2r_n^m\log_2 n+n^2r_n^m\log_2\frac1{n^2r_n^m}\Big).
\]
Thus $H(G_n)\to0$ if and only if $n^2r_n^m\log_2 n\to0$. Note that $n^2r_n^m$ is of the order of the expected number of edges. Hence $H(G_n)\to0$ if and only if the expected number of edges is of smaller order than $1/\log_2 n$, that is, $o(1/\log_2 n)$.

\section{Collision entropy and min-entropy}\label{sec:renyi}

We now turn to the collision entropy $H_2(G_n)$ and the min-entropy $H_\infty(G_n)$ of Definition~\ref{def:entropy}, whose leading orders are summarized in Tables~\ref{tab:collision} and~\ref{tab:min}. Recall from~\eqref{eq:renyi-order} that $H_\infty(G_n)\le H_2(G_n)\le2H_\infty(G_n)$, so the two entropies are always within a factor $2$ of each other. We state the results in the same order as in Section~\ref{sec:shannon}, beginning with a fixed radius, and add the critical regime $nr_n^m\to1$, which has no analogue for the Shannon entropy. The proofs are given in Section~\ref{sec:proofs-renyi}.

\begin{theorem}[Fixed radius]\label{thm:renyi-fixed}
Fix the radius $r_n=r\in(0,1/2)$. Then
\[
H_\infty(G_n)=mn\log_2\frac1r+o(n),\qquad
H_2(G_n)=n\log_2\frac1{\gamma_{m,r}}+o(n),
\]
where $\gamma_{m,r}$ is defined in~\eqref{eq:gamma} and satisfies
\[
m\log_2\frac1r\ \le\ \log_2\frac1{\gamma_{m,r}}\ \le\ m\log_2\frac1{qr^2+(1-(2q+1)r)_+^2},\qquad q\eqdef\Big\lfloor\frac1{2r}\Big\rfloor,
\]
and
\[
qr^2+(1-(2q+1)r)_+^2\le r(1-r).
\]
\end{theorem}

For a fixed radius, both R\'enyi entropies are therefore of order $n$: the min-entropy is $mn\log_2(1/r)$ to leading order, and the collision entropy is $n\log_2(1/\gamma_{m,r})$ to leading order. By contrast, the Shannon entropy is $mn\log_2 n+O(n)$ (Theorem~\ref{thm:fixed}), which is of order $n\log_2 n$. Hence, at a fixed radius, both R\'enyi entropies are smaller than the Shannon entropy by a factor of order $\log_2 n$.

Next, we let the radius vanish, starting with the dense regime $nr_n^m\to\infty$.

\begin{theorem}[Dense regime]\label{thm:renyi-dense}
If $r_n\to0$ and $nr_n^m\to\infty$, then
\[
mn\log_2\frac1{r_n}\,(1-o(1))\ \le\ H_\infty(G_n)\ \le\ H_2(G_n)\ \le\ mn\log_2\frac1{r_n}+mn\log_2\frac2{1-2r_n}.
\]
\end{theorem}

In the dense regime the collision entropy and the min-entropy agree to leading order. Both are smaller than the Shannon entropy $mn\log_2(nr_n^{m-1})$ of Theorem~\ref{thm:dense}, because $1/r_n\ll nr_n^{m-1}$ when $nr_n^m\to\infty$.

In the thermodynamic regime, the behavior of the R\'enyi entropies changes at $\lambda=1$.

\begin{theorem}[Thermodynamic regime]\label{thm:renyi-thermo}
Let $nr_n^m\to\lambda\in(0,\infty)$ with $\lambda\ne1$.
If $\lambda>1$, then
\[
H_\infty(G_n)\sim H_2(G_n)\sim\Big(1-\frac1\lambda\Big)\,n\log_2 n.
\]
If $\lambda<1$, then
\[
H_\infty(G_n)=\tau_{m,\lambda}\,n+o(n),\qquad H_2(G_n)=2\tau_{m,\lambda}\,n+o(n).
\]
\end{theorem}

In the thermodynamic regime, the Shannon entropy separates from the R\'enyi entropies, and the R\'enyi entropies show a phase transition at $\lambda=1$. The Shannon entropy is $c_{m,\lambda}\,n\log_2 n\,(1+o(1))$ for every constant $\lambda\in(0,\infty)$, whereas $H_2(G_n)$ and $H_\infty(G_n)$ are both of order $n$ for $\lambda<1$ and of order $n\log_2 n$ for $\lambda>1$.

At $\lambda=1$ itself, the leading terms of the R\'enyi entropies depend on how fast $nr_n^m$ approaches $1$.

\begin{theorem}[Critical regime]\label{thm:renyi-critical}
Let $nr_n^m\to1$, and put
\[
\ell_n=\log_2\min\Big\{\frac1{(1-nr_n^m)_+},\,\log_2 n\Big\},\qquad\delta_n=(nr_n^m-1)_+,
\]
with $1/0\eqdef\infty$. Then
\[
H_\infty(G_n)\sim n\,(m\ell_n+\delta_n\log_2 n),\qquad H_2(G_n)\sim n\,(2m\ell_n+\delta_n\log_2 n).
\]
\end{theorem}

Theorem~\ref{thm:renyi-critical} has the following consequences, which follow by evaluating $\ell_n$ and $\delta_n$ in the relevant range of $nr_n^m$. If $(\log_2\log_2 n/(\log_2 n))\ll nr_n^m-1\ll1$, then $(1-nr_n^m)_+=0$ and $\delta_n=nr_n^m-1$, so
\[
\ell_n=\log_2\log_2 n\ll(nr_n^m-1)\log_2 n=\delta_n\log_2 n.
\]
Then
\[
H_2(G_n)\sim H_\infty(G_n)\sim(nr_n^m-1)\,n\log_2 n.
\]
If $nr_n^m-1\asymp\log_2\log_2 n/(\log_2 n)$, then
\begin{gather*}
H_\infty(G_n)\sim mn\log_2\log_2 n+(nr_n^m-1)\,n\log_2 n,\\
H_2(G_n)\sim2mn\log_2\log_2 n+(nr_n^m-1)\,n\log_2 n.
\end{gather*}
If $0\le nr_n^m-1\ll\log_2\log_2 n/(\log_2 n)$ or $0<1-nr_n^m\ll\log_2\log_2 n/(\log_2 n)$, then
\[
H_\infty(G_n)\sim mn\log_2\log_2 n,\qquad H_2(G_n)\sim2mn\log_2\log_2 n.
\]
If $\log_2\log_2 n/(\log_2 n)\lesssim1-nr_n^m\ll1$, then
\[
H_\infty(G_n)\sim mn\log_2\frac1{1-nr_n^m},\qquad H_2(G_n)\sim2mn\log_2\frac1{1-nr_n^m}.
\]
Theorem~\ref{thm:renyi-critical} interpolates between the two cases of Theorem~\ref{thm:renyi-thermo}. Its asymptotics hold for every sequence $r_n$ with $nr_n^m\to1$, so the four cases leave no gap, and a sequence that moves between them is covered by the general formula.

Finally, in the sparse regime $nr_n^m\to0$, the expected degree tends to zero.

\begin{theorem}[Sparse regime]\label{thm:renyi-sparse}
Let $nr_n^m\to0$. Then
\[
H_\infty(G_n)=2^{m-1}n^2r_n^m\log_2 e\,(1+o(1)),
\]
\[
H_2(G_n)=2^{m}n^2r_n^m\log_2 e\,(1+o(1)).
\]
\end{theorem}

In the sparse regime, as in the thermodynamic regime with $\lambda<1$, $H_2\sim2H_\infty$, which is the largest ratio allowed by~\eqref{eq:renyi-order}. In the dense regime and for $\lambda>1$, by contrast, $H_2\sim H_\infty$. Both R\'enyi entropies tend to zero if and only if $n^2r_n^m\to0$, that is, if and only if the expected number of edges tends to zero. This differs from the Shannon entropy, which tends to zero if and only if $n^2r_n^m\log_2 n\to0$ (Section~\ref{sec:shannon}).

\section{Proofs}\label{sec:proofs}

This section contains the proofs of the results of Sections~\ref{sec:shannon} and~\ref{sec:renyi}. Section~\ref{sec:prelim} collects the tools for the Shannon entropy, and Section~\ref{sec:proofs-shannon} proves the theorems of Section~\ref{sec:shannon}. Section~\ref{sec:renyi-tools} collects the tools for the R\'enyi entropies, and Section~\ref{sec:proofs-renyi} proves the theorems of Section~\ref{sec:renyi}.

\medskip
\noindent\textbf{Overview of the tools.} For the Shannon entropy, the upper bounds come from counting the graphs that can occur, or from the entropies of the individual edges. For a fixed radius, Warren's theorem bounds the number of realizable graphs (Lemma~\ref{lem:count}). In the dense regime, we use a local version of this counting argument (Lemma~\ref{thm:local}), which refines the Warren-type argument of~\cite{MM,VCB}. In the sparse regime, we simply treat the edges as independent, which bounds $H(G_n)$ by the sum of the entropies of the edge indicators~\eqref{eq:edges}. For the lower bounds, we use the volume bound of Lemma~\ref{lem:vcb}, which reduces $H(G_n)$ to the volumes of intersections of balls. For a fixed radius and in the dense regime, we evaluate these volumes through the closed-form expected volume of an intersection of random $\ell_\infty$ balls (Lemmas~\ref{lem:exact} and~\ref{lem:cond}), replacing the estimates of~\cite{RS}; the same reduction gives the lower bound in the sparse regime. In the thermodynamic regime, both bounds are expressed through the number of connected components (Lemma~\ref{thm:comp}): the upper bound encodes the graph through its components, and the lower bound uses a spanning-forest bound on the volume of the set of positions producing a given graph. The limiting number of components per vertex in continuum percolation (Lemma~\ref{lem:kappa}) then gives the leading constant.

For the collision entropy $H_2(G_n)$, the upper bound at a fixed radius relies on an explicit consistent set---namely, a set of position pairs on which two independent copies of the graph coincide (Lemma~\ref{lem:collfixed}). In the dense regime, the upper bound is obtained by applying the Cauchy--Schwarz inequality to families of graphs that are disjoint unions of cliques (Lemma~\ref{lem:packed}). For $\lambda>1$, we employ a gas of hard cubes together with tight clusters (Lemma~\ref{lem:gasclusters}). For $\lambda<1$ and in the critical regime, the upper bound follows from the probability that $G_n$ has no edges (Lemma~\ref{lem:zlower} and Proposition~\ref{lem:hardcube}) and, near and above the critical point, from the gas with clusters. In the sparse regime, the upper bound is elementary (Lemma~\ref{lem:zlower}). For the lower bounds, the fixed-radius case follows from Sanov's theorem. The dense regime and the case $\lambda>1$ are addressed using covers of realizable graphs by cliques (Lemma~\ref{lem:cover}). For $\lambda<1$ and in the critical regime, we use rooted spanning forests of the connected components (Lemma~\ref{lem:collide}), supplemented by the hard-cube constant for $\lambda<1$ and by the lattice bound for hard cubes~\cite{Ruelle} (Lemma~\ref{lem:grid}) in the critical regime. In the sparse regime, the lower bound is established via Suen's correlation inequality~\cite{Janson}. For the min-entropy $H_\infty(G_n)$, the proofs are similar to those for the collision entropy, apart from the fixed-radius case.

\subsection{Preliminaries}\label{sec:prelim}

The preliminaries provide the tools for the Shannon entropy. Upper bounds come from counting the graphs that can occur, first globally by Warren's theorem and then locally for small radii. Lower bounds come from a volume bound, which reduces $H(G_n)$ to the volumes of intersections of balls, and, in the thermodynamic regime, from a decomposition of the graph into connected components.

\subsubsection{Counting graphs: Warren's theorem}

A random variable with at most $N$ values has Shannon entropy at most $\log_2N$, so an upper bound on $H(G_n)$ follows from a bound on the number of graphs that $G_n$ can take. Adjacency in $G_n$ is decided by the signs of quadratic polynomials in the coordinates of the vertices, and Warren's theorem bounds the number of sign patterns of a family of polynomials.

\begin{theorem}[Warren~\cite{Warren}]\label{thm:warren}
Let $Q_1,\dots,Q_u$ be real polynomials of degree at most $k$ in $t$ variables. The number of sign patterns $(\mathrm{sign}\,Q_1,\dots,\mathrm{sign}\,Q_u)\in\{-,+\}^u$ realized on $\R^t\setminus\bigcup_i\{Q_i=0\}$ is at most $(4eku/t)^t$ when $u\ge t$.
\end{theorem}

Adding polynomials cannot decrease the number of patterns. So for any $u$ the number is at most $(8e\max\{1,u/t\})^t\le(8e(1+u/t))^t$ when $k=2$.

\begin{lemma}[Global count]\label{lem:count}
The random geometric graph $G_n$ produces at most $(8en)^{mn}$ different graphs $g$ on $[n]$; that is, $\Pr(G_n=g)>0$ for at most $(8en)^{mn}$ graphs $g$. Hence
\[H(G_n)\le mn\log_2 n+mn\log_2(8e).\]
\end{lemma}

\begin{proof}
\emph{Step 1: adjacency is a function of signs of polynomials.} Identify $\T^m$ with $[0,1)^m$, and let $x,y\in[0,1)^m$. The toroidal $\ell_\infty$ distance is
\[
d(x,y)=\max_{l\le m}\min\{|x_l-y_l|,\,1-|x_l-y_l|\},
\]
so $d(x,y)\le r_n$ if and only if, for every coordinate $l$, $\min\{|x_l-y_l|,1-|x_l-y_l|\}\le r_n$. Since $r_n<1/2$, this holds if and only if $|x_l-y_l|\le r_n$ or $|x_l-y_l|\ge1-r_n$, that is, if and only if $(x_l-y_l)^2\le r_n^2$ or $(x_l-y_l)^2\ge(1-r_n)^2$. For every pair $\{i,j\}\subset[n]$ and every coordinate $l\in[m]$, consider the two quadratic polynomials in the $t=mn$ real variables $(x_{pl})_{p\in[n],\,l\in[m]}$,
\[
Q^{-}_{ijl}=(x_{il}-x_{jl})^2-r_n^2,\qquad Q^{+}_{ijl}=(x_{il}-x_{jl})^2-(1-r_n)^2 .
\]
Then $(x_{il}-x_{jl})^2\le r_n^2$ if and only if $Q^-_{ijl}\le0$, and $(x_{il}-x_{jl})^2\ge(1-r_n)^2$ if and only if $Q^+_{ijl}\ge0$. There are $u=2m\binom n2$ such polynomials, each of degree $2$.

\emph{Step 2: counting sign patterns.} The union $N$ of the zero sets of these polynomials is a finite union of zero sets of nonzero polynomials, so it has Lebesgue measure zero. For $x\notin N$ all signs are $\pm1$, and the graph $G(x)$ is a function of the sign vector $\sigma(x)=(\mathrm{sign}\,Q^{\pm}_{ijl}(x))$. Let $g$ be a graph with $\Pr(G_n=g)>0$. Then $\mathscr X_g=\{x:G(x)=g\}$ has positive measure, so $\mathscr X_g\not\subseteq N$, and there is a sign vector realized on $\R^t\setminus N$ whose graph is $g$. Distinct graphs give distinct sign vectors, because the graph is a function of the sign vector. Hence the number of graphs $g$ with $\Pr(G_n=g)>0$ is at most the number of sign vectors realized on $\R^t\setminus N$. Since $u=mn(n-1)\ge mn=t$ for $n\ge2$, Theorem~\ref{thm:warren} with $k=2$ bounds this number by
\[
\Big(\frac{4e\cdot2\cdot u}{t}\Big)^t=\Big(8e\cdot\frac{2m\binom n2}{mn}\Big)^{mn}=\big(8e\,(n-1)\big)^{mn}\le(8en)^{mn}.
\]

\emph{Step 3: entropy.} Since a random variable taking at most $N$ values has Shannon entropy at most $\log_2 N$, taking $N=(8en)^{mn}$ gives the upper bound of $H(G_n)$.
\end{proof}

\subsubsection{The lower-bound lemma}

The lower bounds on $H(G_n)$ rest on the identity $H(G_n)=-h(X^n\mid G_n)$ of~\cite{VCB}, which bounds $H(G_n)$ from below by the volumes of intersections of balls. To state the bound, we reveal the vertices one at a time.

For $k\in[n]$ let $L_k=\{i:\ i<k,\ i\sim k\}$ be the set of neighbors of vertex $k$ whose labels are smaller than $k$, let $W_k=(X_1,\dots,X_{k-1},L_k)$, and let
\[
I_k\eqdef\bigcap_{i\in L_k}B(X_i,r_n)\qquad(I_k\eqdef\T^m\text{ if }L_k=\emptyset).
\]
Given $W_k$, we always have $X_k\in I_k$, because $X_k$ is within distance $r_n$ of $X_i$ for every $i\in L_k$.

\begin{lemma}[Volume bound]\label{lem:vcb}
\[
H(G_n)\ \ge\ \sum_{k=1}^n\E\Big[\log_2\frac{1}{\Vol(I_k)}\Big]\ \ge\ \sum_{k=1}^n\log_2\frac{1}{\E\,\Vol(I_k)}.
\]
Moreover, the first sum is at least $\sum_kP_k\,m\log_2(1/(2r_n))$, where
\[P_k\eqdef\Pr(L_k\neq\emptyset)=1-(1-(2r_n)^m)^{k-1}.\]
\end{lemma}

\begin{proof}
\emph{Step 1: the Shannon entropy and the mutual information.} Since the positions $X^n=(X_1,\dots,X_n)$ are continuous, we use the differential entropy $h$. Let $f$ denote the density of $X^n$ on $(\T^m)^n$, and for a graph $g$ on $[n]$ let
\[
\mathscr X_g=\{x\in(\T^m)^n:\ G(x)=g\}
\]
be the set of positions $x$ that produce $g$, so that $\Pr(G_n=g)=\Vol(\mathscr X_g)$. We define
\[
h(X^n)=-\int f(x)\log_2 f(x)\,dx,\qquad h(X^n\mid G_n)=\sum_g\Pr(G_n=g)\,h(X^n\mid G_n=g),
\]
where $h(X^n\mid G_n=g)$ is the differential entropy of the conditional density of $X^n$ given $G_n=g$, which is uniform on $\mathscr X_g$, and
\[
H(G_n\mid X^n)=\int H(G_n\mid X^n=x)\,f(x)\,dx,
\]
where $H(G_n\mid X^n=x)$ is the Shannon entropy of the conditional distribution of $G_n$ given $X^n=x$. The sum defining $h(X^n\mid G_n)$ is finite because $G_n$ takes finitely many values. The mutual information $I(G_n;X^n)$ measures how much knowing one of $G_n$ and $X^n$ tells us about the other. It has two equivalent expressions,
\[
I(G_n;X^n)=H(G_n)-H(G_n\mid X^n)=h(X^n)-h(X^n\mid G_n).
\]
As $G_n$ is a function of $X^n$, the conditional distribution of $G_n$ given $X^n=x$ is a point mass, so $H(G_n\mid X^n)=0$. Moreover, $h(X^n)=0$, because $X^n$ is uniform on $(\T^m)^n$, which has volume $1$. Therefore
\[
H(G_n)=I(G_n;X^n)=h(X^n)-h(X^n\mid G_n)=-h(X^n\mid G_n).
\]

\emph{Step 2: the chain rule.} Hence
\[
H(G_n)=-h(X^n\mid G_n),
\]
and by the chain rule for differential entropy,
\[
h(X^n\mid G_n)=\sum_{k=1}^nh(X_k\mid X_1,\dots,X_{k-1},G_n).
\]
Conditioning on more information cannot increase entropy: $h(\xi\mid\eta)\le h(\xi\mid\zeta)$ whenever $\zeta$ is a function of $\eta$. Take
\[
\xi=X_k,\qquad\eta=(X_1,\dots,X_{k-1},G_n),\qquad\zeta=W_k=(X_1,\dots,X_{k-1},L_k).
\]
Since $L_k$ is a function of $G_n$, $\zeta$ is a function of $\eta$, and hence
\[
h(X_k\mid X_1,\dots,X_{k-1},G_n)\le h(X_k\mid W_k).
\]
Summing over $k$ gives
\[
h(X^n\mid G_n)\le\sum_{k=1}^nh(X_k\mid W_k).
\]
Given $W_k=w$, the conditional density of $X_k$ is supported on the set $I_k(w)$, which is determined by $w$, and a density supported on $I_k(w)$ has differential entropy at most $\log_2\Vol(I_k(w))$, with equality for the uniform density on $I_k(w)$. Hence
\[
h(X_k\mid W_k=w)\le\log_2\Vol(I_k(w)).
\]
Since $h(X_k\mid W_k)=\E\big[h(X_k\mid W_k=w)\big]$, where the expectation is over $w$, averaging the previous bound gives
\[
h(X_k\mid W_k)\le\E\big[\log_2\Vol(I_k)\big].
\]
Summing over $k$, we obtain
\[
h(X^n\mid G_n)\le\sum_k\E\log_2\Vol(I_k),
\]
and therefore
\[
H(G_n)=-h(X^n\mid G_n)\ge\sum_{k=1}^n\E\Big[\log_2\frac1{\Vol(I_k)}\Big],
\]
which is the first inequality.

\emph{Second inequality.} The function $x\mapsto\log_2(1/x)$ is convex on $(0,\infty)$. Jensen's inequality gives
\[
\E[\log_2\frac1{\Vol(I_k)}]\ge\log_2\frac1{\E\,\Vol(I_k)},
\]
and summing over $k$ gives the second inequality.

\emph{Last claim.} On the event $\{L_k=\emptyset\}$ we have $I_k=\T^m$ and $\log_2(1/\Vol(I_k))=0$. On the event $\{L_k\ne\emptyset\}$, pick any $i\in L_k$. Then $I_k\subseteq B(X_i,r_n)$, and $\Vol(B(X_i,r_n))=(2r_n)^m$ because $r_n<1/2$, so
\[
\log_2\frac1{\Vol(I_k)}\ge m\log_2\frac1{2r_n}.
\]
Therefore
\[
\E[\log_2\frac1{\Vol(I_k)}]\ge\Pr(L_k\ne\emptyset)\,m\log_2\frac1{2r_n}.
\]
Finally, $L_k=\emptyset$ means that none of the $k-1$ independent uniform points $X_i$, $i<k$, lies in $B(X_k,r_n)$. Given $X_k$, each $X_i$ lies in this ball with probability $(2r_n)^m$, so
\[
\Pr(L_k=\emptyset)=(1-(2r_n)^m)^{k-1},\qquad P_k=1-(1-(2r_n)^m)^{k-1}.
\]
\end{proof}

\subsubsection{Intersections of random balls}

The key geometric input is the expected volume of the intersection of the balls around $j$ random neighbors of a point. For the $\ell_\infty$ distance it has a closed form.

\begin{lemma}[Exact intersection volume]\label{lem:exact}
Let $r_n<1/2$, and let $U_1,\dots,U_j$ be i.i.d.\ uniform on $B(x,r_n)\subset\T^m$, with $j\ge1$. Put $q=\big((4r_n-1)/(2r_n)\big)_+\in[0,1)$. Then
\[
v_{r_n}(j)\eqdef\E\,\Vol\Big(\bigcap_{i=1}^jB(U_i,r_n)\Big)=\Big(\frac{4r_n}{j+1}\big(1-q^{j+1}\big)+(4r_n-1)_+\,q^j\Big)^m.
\]
In particular, $v_{r_n}(j)=\big(4r_n/(j+1)\big)^m$ for $r_n\le1/4$.
\end{lemma}

\begin{proof}
\emph{Step 1: reduction to an integral.} Throughout, $B(z,\rho)=\{y\in\T^m:\ d(z,y)\le\rho\}$ is a cube of side $2\rho$ with volume $(2\rho)^m$ when $\rho\le1/2$. A point $y\in\T^m$ lies in $\bigcap_iB(U_i,r_n)$ if and only if $d(y,U_i)\le r_n$ for every $i$, that is, if and only if $U_i\in B(y,r_n)$ for every $i$. Hence
\[
\Vol\big(\bigcap_iB(U_i,r_n)\big)=\int_{\T^m}\mathbf 1\{U_i\in B(y,r_n)\ \forall i\}\,dy.
\]
Taking expectations and using Tonelli's theorem (the integrand is nonnegative) together with the independence of $U_1,\dots,U_j$,
\[
v_{r_n}(j)=\int_{\T^m}\Pr\big(U_1\in B(y,r_n)\big)^j\,dy=\int_{\T^m}\Big(\frac{\Vol\big(B(x,r_n)\cap B(y,r_n)\big)}{(2r_n)^m}\Big)^jdy,
\]
because each $U_i$ is uniform on $B(x,r_n)$, which has volume $(2r_n)^m$. By translation invariance of the torus we may take $x=0$ and substitute $y=u$.

\emph{Step 2: the intersection of two cubes factorizes.} The cube $B(0,r_n)$ is the product of the arcs $[-r_n,r_n]$, so $B(0,r_n)\cap B(u,r_n)$ is the product over $l\in[m]$ of the intersections of the arcs $[-r_n,r_n]$ and $[u_l-r_n,u_l+r_n]$ of the circle $\R/\mathbb Z$. Writing $t=|u_l|\in[0,1/2]$ (we may take $u_l\in[-1/2,1/2)$ and use symmetry), the two arcs of length $2r_n$ overlap in the interval $[t-r_n,r_n]$ of length $(2r_n-t)_+$, and possibly also after wrapping around the circle, in the interval $[-r_n,t-1+r_n]$ of length $(2r_n+t-1)_+$ (nonempty only if $t>1-2r_n$). These two pieces are disjoint because $2r_n<1$. So the overlap has length
\[
g(t)=(2r_n-t)_++(2r_n+t-1)_+
\]
(see also~\cite[Lemma~6]{Yuan}), and
\[
\Vol\big(B(0,r_n)\cap B(u,r_n)\big)=\prod_{l=1}^mg(|u_l|).
\]
Since $[-1/2,1/2)^m$ is a fundamental domain, the integral over $\T^m$ factorizes:
\[
v_{r_n}(j)=\prod_{l=1}^m\int_{-\frac12}^{\frac12}\Big(\frac{g(|t|)}{2r_n}\Big)^jdt=\Big(2\int_0^{\frac12}\Big(\frac{g(t)}{2r_n}\Big)^jdt\Big)^m.
\]

\emph{Step 3: the case $r_n\le1/4$.} For $t\in[0,1/2]$ we have $2r_n+t-1\le0$, so $g(t)=(2r_n-t)_+$. Hence
\[
2\int_0^{\frac12}\Big(\frac{g(t)}{2r_n}\Big)^jdt=2\int_0^{2r_n}\Big(\frac{2r_n-t}{2r_n}\Big)^jdt=2\cdot\frac{2r_n}{j+1}=\frac{4r_n}{j+1},
\]
and $q=0$, so this agrees with the formula in the statement.

\emph{Step 4: the case $1/4<r_n<1/2$.} Now $2r_n>1/2$, so $2r_n-t>0$ for all $t\in[0,1/2]$, while $(2r_n+t-1)_+>0$ if and only if $t>1-2r_n$, where $1-2r_n\in(0,1/2)$. So $g(t)=2r_n-t$ on $[0,1-2r_n]$, and $g(t)=(2r_n-t)+(2r_n+t-1)=4r_n-1$ on $[1-2r_n,1/2]$. On the second interval $g/(2r_n)=(4r_n-1)/(2r_n)=q$, which also equals $(2r_n-t)/(2r_n)$ at $t=1-2r_n$, and $q<1$ because $r_n<1/2$. For the first piece, substituting $s=(2r_n-t)/(2r_n)$,
\[
\int_0^{1-2r_n}\Big(\frac{2r_n-t}{2r_n}\Big)^jdt=2r_n\int_q^1s^j\,ds=\frac{2r_n}{j+1}\big(1-q^{j+1}\big).
\]
The second piece has length $1/2-(1-2r_n)=(4r_n-1)/2$ and the integrand is $q^j$, so it contributes $\frac{4r_n-1}2q^j$. Multiplying the sum by $2$ gives $\frac{4r_n}{j+1}(1-q^{j+1})+(4r_n-1)q^j$. Raising to the power $m$ proves the lemma.
\end{proof}

\begin{corollary}[Volume decay]\label{cor:decay}
For every $r_n<1/2$ and $j\ge1$,
\[
v_{r_n}(j)\le K_{m,r_n}\,j^{-m},\qquad K_{m,r_n}\eqdef\Big(4r_n+\sup_{i\ge1}(i+1)(4r_n-1)_+q^i\Big)^m<\infty .
\]
If $r_n\le1/4$, then
\begin{equation}\label{eq:RS}
v_{r_n}(j)\le K_0\,r_n^mj^{-m},\qquad K_0\eqdef4^m .
\end{equation}
\end{corollary}

\begin{proof}
Fix $j\ge1$. By Lemma~\ref{lem:exact}, $v_{r_n}(j)$ is the $m$-th power of
\[
a_j\eqdef\frac{4r_n}{j+1}(1-q^{j+1})+(4r_n-1)_+q^j.
\]
Since $0\le1-q^{j+1}\le1$,
\begin{align*}
a_j&\le\frac{4r_n}{j+1}+(4r_n-1)_+q^j=\frac1{j+1}\Big(4r_n+(j+1)(4r_n-1)_+q^j\Big)\\
&\le\frac1{j+1}\Big(4r_n+\sup_{i\ge1}(i+1)(4r_n-1)_+q^i\Big).
\end{align*}
The supremum is finite because $q<1$ and therefore $(i+1)q^i\to0$ as $i\to\infty$. Since $j+1\ge j$, we get
\[
v_{r_n}(j)=a_j^m\le K_{m,r_n}\,j^{-m}.
\]
If $r_n\le1/4$, then $(4r_n-1)_+=0$ and $q=0$, so $a_j=4r_n/(j+1)\le4r_n/j$, and
\[
v_{r_n}(j)\le\Big(\frac{4r_n}j\Big)^m=4^mr_n^mj^{-m}.
\]
\end{proof}

We also use the Chernoff bound for the lower tail of a binomial random variable, to show that the number of earlier neighbors of a vertex is rarely much smaller than its mean.

\begin{theorem}[Chernoff bound~{\cite[Thm.~2.1]{JLR}}]\label{thm:chernoff}
Let $X$ have the binomial distribution $\Bin(N,p)$. Then, for $0\le\delta\le1$, 
\[
\Pr\big(X\le(1-\delta)Np\big)\le\exp\Big(-\frac{\delta^2Np}2\Big).
\]

\end{theorem}

\begin{lemma}\label{lem:EVol}
Let $r_n<1/2$. For $k\ge2$,
\[
\E\,\Vol(I_k)\le\exp\Big(-\frac{(k-1)(2r_n)^m}{8}\Big)+K_{m,r_n}\Big(\frac{2}{(k-1)(2r_n)^m}\Big)^m,
\]
and for $r_n\le1/4$ one may take $K_{m,r_n}=K_0r_n^m$.
\end{lemma}

\begin{proof}
\emph{Step 1: the conditional law of $I_k$.} By translation invariance of the torus, the conditional distribution of the pair $(L_k,(X_i)_{i\in L_k})$ given $X_k=x$ does not depend on $x$, so we may condition on $X_k=x$. Given $X_k=x$, the points $X_1,\dots,X_{k-1}$ are independent and uniform. For each $i<k$, the event $\{i\in L_k\}=\{X_i\in B(x,r_n)\}$ has probability $(2r_n)^m$, and these events are independent, so $|L_k|\sim\Bin(k-1,(2r_n)^m)$ (a given vertex $i$ need not belong to $L_k$). Given $|L_k|=j$ and the identity of the set $L_k$, the points $X_i$, $i\in L_k$, are i.i.d.\ uniform on $B(x,r_n)$, being independent uniform points conditioned to lie in $B(x,r_n)$. Therefore
\[
\E[\Vol(I_k)\mid|L_k|=j]=v_{r_n}(j)\quad(j\ge1),\qquad\E[\Vol(I_k)\mid|L_k|=0]=1\eqdef v_{r_n}(0).
\]
So
\[
\E\,\Vol(I_k)=\E\,v_{r_n}(|L_k|).
\]

\emph{Step 2: splitting.} Let $\mathcal E=\{|L_k|<(k-1)(2r_n)^m/2\}$. By the Chernoff bound (Theorem~\ref{thm:chernoff}), 
\[
\Pr(\Bin(N,p)\le(1-\delta)Np)\le\exp\Big(-\frac{\delta^2Np}2\Big),
\]
with $p=(2r_n)^m$, $\delta=1/2$ and $N=k-1$,
\[
\Pr(\mathcal E)\le\exp\Big(-\frac{(k-1)(2r_n)^m}8\Big).
\]
On $\mathcal E$ we bound $v_{r_n}(|L_k|)\le1$. On the complement, $|L_k|\ge(k-1)(2r_n)^m/2>0$ because $k\ge2$, so $|L_k|\ge1$, and Corollary~\ref{cor:decay} gives
\[
v_{r_n}(|L_k|)\le K_{m,r_n}|L_k|^{-m}\le K_{m,r_n}\Big(\frac2{(k-1)(2r_n)^m}\Big)^m.
\]
Hence
\begin{align*}
\E\,\Vol(I_k)&\le\Pr(\mathcal E)+K_{m,r_n}\Big(\frac2{(k-1)(2r_n)^m}\Big)^m\\
&\le\exp\Big(-\frac{(k-1)(2r_n)^m}8\Big)+K_{m,r_n}\Big(\frac2{(k-1)(2r_n)^m}\Big)^m.
\end{align*}
For $r_n\le1/4$, Corollary~\ref{cor:decay} gives $K_{m,r_n}=K_0r_n^m$.
\end{proof}

\subsubsection{A local Warren bound}

The global count of Lemma~\ref{lem:count} uses polynomials for every pair of nodes. When $r_n$ is small, only pairs of nearby nodes can be adjacent, and it is enough to count sign patterns for those pairs. This gives the following local Warren bound, which may be of independent interest. Its proof uses only that, given the cells of the vertices, the adjacency of nearby pairs is decided by the signs of quadratic polynomials, so the same argument can be adapted to other geometric graphs whose adjacency is decided by polynomial inequalities.

\begin{lemma}[Local Warren bound]\label{thm:local}
For $r_n\le1/4$,
\[
H(G_n)\le mn\log_2\frac1{r_n}+mn\log_2\Big(8e\big(1+C'_m\,nr_n^m\big)\Big),\qquad C'_m=\frac{6^m}{2}.
\]
In particular,
\[
H(G_n)\le mn\log_2(nr_n^{m-1})+O(n),\qquad\text{if $nr_n^m\ge1$},
\]
and
\[
H(G_n)\le mn\log_2\frac1{r_n}+O(n),\qquad\text{if $nr_n^m=O(1)$.}
\]
\end{lemma}

\begin{proof}
\emph{Step 1: a cell partition.} Let $L=\lfloor1/r_n\rfloor\ge4$ and $s=1/L\in[r_n,2r_n]$. Partition $\T^m$ into $L^m$ congruent cubic cells of side $s$, and let $Q=(Q_1,\dots,Q_n)$ record the cell of each vertex. Then $Q$ takes at most $L^{mn}\le r_n^{-mn}$ values, so $H(Q)\le mn\log_2(1/r_n)$.

\emph{Step 2: given $Q$, adjacency is a sign condition.} Fix a coordinate $l$, and let $x,y$ be the $l$-th coordinates of two vertices, lying in cells with indices $a,b\in\{0,\dots,L-1\}$ (so $x\in[as,(a+1)s)$, $y\in[bs,(b+1)s)$). If $a$ and $b$ are not cyclically adjacent, that is, $a-b\not\equiv0,\pm1\pmod L$, meaning that the two cells are neither equal nor next to each other on the circle, then there is at least one full cell between them on each side, so the circular distance is greater than $s\ge r_n$, and the two vertices are not adjacent. If $a$ and $b$ are cyclically adjacent, put $z=0$ if $|a-b|\le1$, $z=1$ if $(a,b)=(0,L-1)$, and $z=-1$ if $(a,b)=(L-1,0)$. Since $r_n\le1/4$ we have $L\ge4$, so $s=1/L\le1/4$. In each case $|x-y+z|<2s\le1/2$, and therefore $|x-y+z|$ is the circular distance of $x$ and $y$ (it is the smallest of $|x-y+z'|$ over integers $z'$). Hence, for a pair of vertices in cyclically adjacent (or equal) cells in all coordinates, $d(X_u,X_v)\le r_n$ if and only if $(X_{u,l}-X_{v,l}+z_l)^2\le r_n^2$ for every $l\in[m]$, where the shifts $z_l\in\{-1,0,1\}$ are determined by $Q$. So, given $Q=q$, the graph $G_n$ is determined by the signs of $mu_q$ quadratic polynomials in the $mn$ coordinates of the points, where $u_q$ is the number of pairs of vertices whose cells are cyclically adjacent or equal in every coordinate (all other pairs are non-adjacent).

\emph{Step 3: counting graphs given $Q$.} Conditionally on $Q=q$, the points are independent and uniform on their cells, so the zero sets of these polynomials are null sets. As in the proof of Lemma~\ref{lem:count}, every graph with positive conditional probability corresponds to a realized sign vector, and Theorem~\ref{thm:warren} (in the form valid for any number of polynomials, with $k=2$, $u=mu_q$, $t=mn$) shows that there are at most $\big(8e(1+u_q/n)\big)^{mn}$ such graphs. Hence
\[
H(G_n\mid Q=q)\le mn\log_2\big(8e(1+\frac{u_q}n)\big),
\]
and averaging over $Q$ and applying Jensen's inequality for the concave function $\log_2$,
\[
H(G_n\mid Q)\le mn\,\E\log_2\big(8e(1+\frac{u_Q}n)\big)\le mn\log_2\big(8e(1+\frac{\E u_Q}n)\big).
\]

\emph{Step 4: the expected number of nearby pairs.} For a fixed pair of vertices, given the cell of the first one, the second one lies in one of the $3^m$ cells that are cyclically adjacent or equal to it in every coordinate, each with probability $s^m$. So the probability that the pair is counted is at most $(3s)^m\le(6r_n)^m$, and
\[
\E u_Q\le\binom n2(6r_n)^m\le\frac{n^2}2(6r_n)^m.
\]
Therefore, with $C'_m=6^m/2$,
\[
8e\Big(1+\frac{\E u_Q}n\Big)\le8e\big(1+C'_mnr_n^m\big).
\]

\emph{Step 5: conclusion.} Since $Q$ is a function of the positions but not of $G_n$, we use
\[
H(G_n)\le H(G_n,Q)=H(Q)+H(G_n\mid Q),
\]
which gives the claim. For the last statement, if $nr_n^m\ge1$ then 
\[1+C'_mnr_n^m\le(1+C'_m)nr_n^m,\qquad mn\log_2\frac1{r_n}+mn\log_2(nr_n^m)=mn\log_2(nr_n^{m-1}),
\]
so the bound is $mn\log_2(nr_n^{m-1})+O(n)$. If $nr_n^m=O(1)$ the second term is $O(n)$.
\end{proof}

We also use the elementary bound obtained by treating the edges as independent:
\begin{equation}\label{eq:edges}
H(G_n)\le\sum_{i<j}H(E_{ij})=\binom n2h_2((2r_n)^m),
\end{equation}
where $h_2$ is the binary entropy function.

\subsubsection{A conditional volume bound}

The lower bound in the dense regime rests on the following refinement of Lemma~\ref{lem:vcb}. Instead of applying Jensen's inequality to $\Vol(I_k)$ as a whole, we apply it only after conditioning on the number of earlier neighbors. This avoids the exponential term in Lemma~\ref{lem:EVol}.

\begin{lemma}[Conditional volume bound]\label{lem:cond}
Let $r_n\le1/4$, and recall that $|L_k|\sim\Bin(k-1,(2r_n)^m)$ (Step~1 of the proof of Lemma~\ref{lem:EVol}). Then
\[
\E\Big[\log_2\frac1{\Vol(I_k)}\Big]\ \ge\ \E\big[g(|L_k|)\big],
\]
where $g(0)=0$ and, for $j\ge1$,
\[
g(j)=\log_2\frac1{v_{r_n}(j)}\ \ge\ \Big(m\log_2 j+m\log_2\frac1{r_n}-\log_2 K_0\Big)_+ .
\]
\end{lemma}

\begin{proof}
Fix $j\ge1$. Given $|L_k|=j$ and $X_k=x$, the earlier neighbors are i.i.d.\ uniform on $B(x,r_n)$ (see the proof of Lemma~\ref{lem:EVol}), so
\[
\E[\Vol(I_k)\mid|L_k|=j]=v_{r_n}(j).
\]
Since $y\mapsto\log_2(1/y)$ is convex, Jensen's inequality applied conditionally on $|L_k|=j$ gives
\[
\E\Big[\log_2\frac1{\Vol(I_k)}\,\Big|\,|L_k|=j\Big]\ge\log_2\frac1{v_{r_n}(j)}=g(j).
\]
For $j=0$ we have $I_k=\T^m$, so the left-hand side is $0=g(0)$. Averaging over $|L_k|$ gives the first claim. For the bound on $g$, note that $v_{r_n}(j)\le1$, so $g(j)\ge0$, and by~\eqref{eq:RS}, $v_{r_n}(j)\le K_0r_n^mj^{-m}$, so
\[
g(j)\ge m\log_2 j+m\log_2\frac1{r_n}-\log_2K_0.
\]
Combining the two bounds gives
\[
g(j)\ge\big(m\log_2 j+m\log_2\frac1{r_n}-\log_2K_0\big)_+.
\]

\end{proof}

\subsubsection{Connected components}

In the thermodynamic regime, the leading term of the entropy is governed by the number of connected components. We bound $H(G_n)$ in terms of $\E K_n$ and then identify the limit of $\E K_n/n$. To count the possible spanning trees and forests of the components, we use Cayley's formula and its forest version.

Let $K_n$ denote the number of connected components of $G_n$.

\begin{theorem}[Cayley's formula~\cite{Cayley}, and its forest version~\cite{Moon}]\label{thm:cayley}
There are $t^{t-2}$ labeled trees on $t$ vertices. More generally, for every set $R$ of $k$ of the $t$ vertices there are $k\,t^{t-k-1}$ forests on these vertices with $k$ trees, each containing exactly one vertex of $R$.
\end{theorem}

\begin{lemma}[Component bounds]\label{thm:comp}
For every $r_n\le1/4$,
\begin{align*}
H(G_n)&\ge\big(n-\E K_n\big)\,m\log_2\frac1{2r_n},\\
H(G_n)&\le\big(n-\E K_n\big)\log_2 n+n\Big(5+m\log_2 3+m\log_2\big(8e(1+2C'_m\,nr_n^m)\big)\Big)+O(\sqrt n),
\end{align*}
with $C'_m$ as in Lemma~\ref{thm:local}.
\end{lemma}

\begin{proof}
\emph{Lower bound.} Recall that $\Pr(G_n=g)=\Vol(\mathscr X_g)$, because $X^n$ is uniform on a set of volume $1$ (Lemma~\ref{lem:vcb}). Hence
\[
H(G_n)=\E\Big[\log_2\frac1{\Pr(G_n)}\Big]=\E\Big[\log_2\frac1{\Vol(\mathscr X_{G_n})}\Big].
\]
Fix a graph $g$ with $K(g)$ components, and fix a spanning forest of $g$ with one root in each component. Every $x\in \mathscr X_g$ places each non-root vertex within distance $r_n$ of its parent in the forest. Integrate over the positions of the vertices one at a time, from the leaves towards the roots: for a leaf $v$ with parent $w$,
\[
\int\mathbf 1\{d(x_v,x_w)\le r_n\}\,dx_v=(2r_n)^m
\]
for every $x_w$, and after removing the leaf the same argument applies to the smaller forest. After all non-root vertices have been integrated out, the roots are integrated over $\T^m$, which contributes a factor at most $1$. Hence
\[
\Vol(\mathscr X_g)\le(2r_n)^{m(n-K(g))},
\]
and
\[
H(G_n)\ge\E\big[m\,(n-K_n)\log_2\frac1{2r_n}\big]=(n-\E K_n)\,m\log_2\frac1{2r_n}.
\]

\emph{Upper bound, outline.} Let $\Pi$ be the partition of $[n]$ into the vertex sets of the components, let $N_s$ be the number of components of size $s$, and let $K=\sum_sN_s$. Since $\Pi$ is a function of $G_n$,
\[
H(G_n)=H(\Pi)+H(G_n\mid\Pi).
\]
We bound the two terms separately and then combine them.

\smallskip\noindent\emph{Step 1: the partition.} The size profile $(N_s)_s$ is an integer partition of $n$, so its entropy is at most $\log_2p(n)=O(\sqrt n)$, where $p(n)$ is the number of integer partitions of $n$ (Hardy--Ramanujan). Here and below, $C$ denotes a connected component of $G_n$, identified with its vertex set, so that the blocks of $\Pi$ are the sets $C$. Given the profile, the number of set partitions of $[n]$ with $N_s$ blocks of size $s$ for every $s$ is
\[
\frac{n!}{\prod_s(s!)^{N_s}\prod_sN_s!}=\frac{n!}{\prod_C|C|!\prod_sN_s!}.
\]
To see this, fill a fixed template of consecutive slots (first the $N_1$ slots of size $1$, then the $N_2$ slots of size $2$, and so on) with a permutation of $[n]$; each of the $n!$ permutations yields a set partition with the prescribed block sizes. A given set partition arises from exactly $\prod_s(s!)^{N_s}\prod_sN_s!$ permutations: the elements inside each block can be listed in any order ($s!$ ways for a block of size $s$), and the $N_s$ blocks of size $s$ can be assigned to the $N_s$ slots of size $s$ in any order ($N_s!$ ways). The two expressions agree because there are $N_s$ components with $|C|=s$, so $\prod_C|C|!=\prod_s(s!)^{N_s}$. Since entropy is at most the logarithm of the number of possible values,
\[
H(\Pi)\le\E\Big[\log_2 n!-\sum_C\log_2|C|!-\sum_s\log_2 N_s!\Big]+O(\sqrt n).
\]

\smallskip\noindent\emph{Step 2: the graph given the partition.} Given $\Pi$ and $G_n$, choose by a fixed rule a spanning tree $T_C$ of each component $C$. By Cayley's formula (Theorem~\ref{thm:cayley}) there are $|C|^{|C|-2}$ labeled trees on $C$, so, given $\Pi$, the collection $(T_C)_C$ takes at most $\prod_C|C|^{|C|-2}$ values. Since a random variable taking at most $N$ values has entropy at most $\log_2N$, and
\[
\log_2\prod_C|C|^{|C|-2}=\sum_C(|C|-2)\log_2|C|,
\]
we get
\[
H\big((T_C)_C\mid\Pi\big)\le\sum_C(|C|-2)_+\log_2|C|.
\]
(For $|C|=1$ and $|C|=2$ the term vanishes, because $\log_21=0$ in the first case and the exponent is $0$ in the second, and the positive part $(|C|-2)_+$ writes the bound without negative terms.)

\smallskip\noindent\emph{Cell partition and offsets.} Let $L=\lfloor1/r_n\rfloor\ge4$ and $\sigma=1/L\in[r_n,2r_n]$ (we write $\sigma$ because $s$ denotes component sizes). Partition $\T^m$ into $L^m$ congruent cubic cells of side $\sigma$, as in Step~1 of the proof of Lemma~\ref{thm:local}, and for a vertex $v$ let $c_l(v)\in\{0,\dots,L-1\}$ be the index of its cell in coordinate $l$, so that $X_{v,l}\in[c_l(v)\sigma,(c_l(v)+1)\sigma)$. Consider a tree edge $\{u,v\}$ of $T_C$ and a coordinate $l\in[m]$. Since $u\sim v$, the circular distance of $X_{u,l}$ and $X_{v,l}$ is at most $r_n\le\sigma$, so $c_l(u)$ and $c_l(v)$ are cyclically adjacent or equal, that is, $c_l(v)-c_l(u)\equiv0,\pm1\pmod L$. Define the \emph{offset} $\omega_{uv,l}\in\{-1,0,1\}$ as the representative of $c_l(v)-c_l(u)\bmod L$. Let $\Omega=(\omega_{uv,l})$ be the collection of all offsets, over all tree edges of all components and all $l\in[m]$. There are $\sum_C(|C|-1)=n-K$ tree edges, so $\Omega$ has $m(n-K)$ entries, each taking at most $3$ values, and hence takes at most $3^{m(n-K)}$ values. Therefore
\[
H\big(\Omega\mid\Pi,(T_C)_C\big)\le\log_23^{m(n-K)}=m(n-K)\log_23\le mn\log_23.
\]

\smallskip\noindent\emph{Which pairs can be adjacent.} Fix a component $C$, two vertices $u,v\in C$ and a coordinate $l$, and write $x=X_{u,l}$, $y=X_{v,l}$, $a=c_l(u)$, $b=c_l(v)$. Let $u=w_0,w_1,\dots,w_k=v$ be the path from $u$ to $v$ in $T_C$. Then
\[
c_l(v)-c_l(u)=\sum_{i=1}^k\big(c_l(w_i)-c_l(w_{i-1})\big)\equiv\sum_{i=1}^k\omega_{w_{i-1}w_i,l}\pmod L,
\]
where $\omega_{vu,l}=-\omega_{uv,l}$ if a tree edge is traversed against its orientation. Hence $\Omega$ determines $b-a\bmod L$, for every $l$. Let $u_C$ be the number of pairs $\{u,v\}\subseteq C$ for which $b-a\equiv0,\pm1\pmod L$ holds in every coordinate $l\in[m]$; by the previous sentence, $u_C$ is a function of $\Pi$, $(T_C)_C$ and $\Omega$. Note that if $b-a\not\equiv0,\pm1\pmod L$ in some coordinate $l$, then there is at least one full cell between $a$ and $b$ on each side, so the circular distance of $x$ and $y$ is greater than $\sigma\ge r_n$, and $u,v$ are not adjacent. Hence only the $u_C$ pairs can be adjacent.

\smallskip\noindent\emph{Adjacency as a sign condition.} Consider a pair of vertices of $C$ that can be adjacent. As in Step~2 of the proof of Lemma~\ref{thm:local}, the circular distance of $x$ and $y$ equals $|x-y+z|$ for the shift $z\in\{-1,0,1\}$ with $z=0$ if $|a-b|\le1$, $z=1$ if $(a,b)=(0,L-1)$ and $z=-1$ if $(a,b)=(L-1,0)$. This shift depends on the absolute cell indices, which are not determined by the offsets (only differences of cell indices are). We therefore use, as in the proof of Lemma~\ref{lem:count}, that for $x,y\in[0,1)$ the circular distance of $x$ and $y$ is at most $r_n$ if and only if $(x-y)^2-r_n^2\le0$ or $(x-y)^2-(1-r_n)^2\ge0$. So, given $\Pi$, $(T_C)_C$ and $\Omega$, the induced graph on $C$ is determined by the signs of the $2mu_C$ quadratic polynomials $(X_{u,l}-X_{v,l})^2-r_n^2$ and $(X_{u,l}-X_{v,l})^2-(1-r_n)^2$ in the $m|C|$ coordinates of the points of $C$.

\smallskip\noindent\emph{Counting the graphs.} Fix values $\pi,(\tau_C)_C,\omega$ of $\Pi,(T_C)_C,\Omega$, and let $R$ be the set of $x\in(\T^m)^n$ whose cells give these offsets. On $R$ the pairs counted by $u_C$ are the same for every $x$, so the graph $G(x)$ is a function of the signs of the above polynomials. (We do not condition the points: $\Pi$ and $(T_C)_C$ are functions of $G_n$, so the conditional law of the points is not uniform, and we only use that $R$ is a fixed set.) The zero set of each polynomial is a null set. If 
\[
\Pr(G_n=g,\ \Pi=\pi,\ (T_C)_C=(\tau_C)_C,\ \Omega=\omega)>0,
\]
then $\{x\in R:\ G(x)=g\}$ has positive measure, hence contains a point outside the zero sets, and its sign vector determines $g$; so distinct such graphs $g$ give distinct realized sign vectors, as in Step~2 of the proof of Lemma~\ref{lem:count}. By Theorem~\ref{thm:warren} in the form $(8e(1+u/t))^t$, with $k=2$, $t=m|C|$ and $u=2mu_C$, the number of possible graphs on $C$ is at most $\big(8e(1+2u_C/|C|)\big)^{m|C|}$. 

\smallskip\noindent\emph{Summing over the components.} Given the fixed values of $\Pi$, $(T_C)_C$ and $\Omega$, the graph $G_n$ is the union of its induced graphs on the components $C$, because pairs in different components are non-edges. Hence $G_n$ is determined by the family of these induced graphs. By the previous step, the number of possible induced graphs on $C$ is at most $N_C\eqdef\big(8e(1+2u_C/|C|)\big)^{m|C|}$, so the number of possible graphs $G_n$ is at most $\prod_CN_C$. Since a random variable taking at most $N$ values has entropy at most $\log_2N$,
\[
H\big(G_n\mid\Pi=\pi,\,(T_C)_C=(\tau_C)_C,\,\Omega=\omega\big)\le\sum_C\log_2N_C=\sum_Cm|C|\log_2\Big(8e\Big(1+\frac{2u_C}{|C|}\Big)\Big).
\]
The weights $|C|/n$ sum to $1$, so concavity of $\log_2$ gives
\begin{align*}
\sum_C|C|\log_2\Big(8e\Big(1+\frac{2u_C}{|C|}\Big)\Big)&=n\sum_C\frac{|C|}n\log_2\Big(8e\Big(1+\frac{2u_C}{|C|}\Big)\Big)\\
&\le n\log_2\Big(\sum_C\frac{|C|}n\,8e\Big(1+\frac{2u_C}{|C|}\Big)\Big)\\
&=n\log_2\Big(8e\Big(1+\frac{2\sum_Cu_C}n\Big)\Big).
\end{align*}
Let $u$ be the number of pairs of vertices of $G_n$ whose cells are equal or cyclically adjacent in every coordinate. Then $\sum_Cu_C\le u$, since $u$ also counts pairs in different components. Averaging over the values of $\Pi$, $(T_C)_C$ and $\Omega$ and applying Jensen's inequality to the concave function $\log_2$, we obtain
\[
H(G_n\mid\Pi,(T_C)_C,\Omega)\le mn\log_2\big(8e(1+\frac{2\E u}n)\big).
\]
By Step~4 of the proof of Lemma~\ref{thm:local}, $\E u\le(n^2/2)(6r_n)^m$, so $2\E u/n\le2C'_m\,nr_n^m$. Together with the bounds on the entropies of $(T_C)_C$ and $\Omega$, we obtain
\begin{align*}
H(G_n\mid\Pi)&\le H\big((T_C)_C,\Omega\mid\Pi\big)+H\big(G_n\mid\Pi,(T_C)_C,\Omega\big)\\
&=H\big((T_C)_C\mid\Pi\big)+H\big(\Omega\mid\Pi,(T_C)_C\big)+H\big(G_n\mid\Pi,(T_C)_C,\Omega\big)\\
&\le\E\sum_C(|C|-2)_+\log_2|C|+mn\log_23+mn\log_2\big(8e(1+2C'_m\,nr_n^m)\big).
\end{align*}
Here the first line holds because
\[
H(G_n\mid\Pi)\le H\big(G_n,(T_C)_C,\Omega\mid\Pi\big)=H\big((T_C)_C,\Omega\mid\Pi\big)+H\big(G_n\mid\Pi,(T_C)_C,\Omega\big)
\]
by the chain rule; the second line is the chain rule applied to $H\big((T_C)_C,\Omega\mid\Pi\big)$, and the last line combines the three bounds above.

\smallskip\noindent\emph{Step 3: combining.} Since $\log_2|C|!\ge|C|\log_2(|C|/e)$ and $\log_2N_s!\ge N_s\log_2(N_s/e)$, and $\log_2 n!\le n\log_2 n$,
\begin{align*}
&\log_2n!-\sum_C\log_2|C|!+\sum_C(|C|-2)_+\log_2|C|\\
&\qquad\le n\log_2 n+\sum_C\big(-2\log_2|C|+|C|\log_2e\big)\le n\log_2 n+n\log_2e,
\end{align*}
and
\[
-\sum_s\log_2N_s!\le-\sum_sN_s\log_2N_s+K\log_2e\le-\sum_sN_s\log_2N_s+n\log_2e.
\]
Therefore
\begin{align*}
H(G_n)\le{}& n\log_2 n-\E\sum_sN_s\log_2 N_s+2n\log_2 e\\
&+mn\log_23+mn\log_2\big(8e(1+2C'_mnr_n^m)\big)+O(\sqrt n).
\end{align*}

\smallskip\noindent\emph{Step 4: the entropy of the profile.} Write $q_s=N_s/n$ and $Q=\sum_sq_s=K/n\le1$, so that $\sum_ss\,q_s=1$. Then
\[
\sum_sN_s\log_2N_s=K\log_2 n-n\sum_sq_s\log_2\frac1{q_s}.
\]
By the log-sum inequality with the weights $w_s=2^{-s}$, which satisfy $\sum_sw_s\le1$,
\begin{align*}
&\sum_sq_s\log_2\frac{q_s}{w_s}\ge Q\log_2 Q,\quad\text{so}\\
&\sum_sq_s\log_2\frac1{q_s}\le\sum_sq_s\log_2\frac1{w_s}+Q\log_2\frac1Q=1+Q\log_2\frac1Q\le1+\frac{\log_2e}e<2.
\end{align*}
Hence
\[
-\E\sum_sN_s\log_2N_s\le-\E K\log_2 n+2n.
\]
Substituting into Step 3 gives
\begin{multline*}
H(G_n)\le(n-\E K)\log_2 n+n\big(2+2\log_2e+m\log_23\big)\\
+mn\log_2\big(8e(1+2C'_mnr_n^m)\big)+O(\sqrt n),
\end{multline*}
and $2+2\log_2e<5$. This proves the claim.
\end{proof}

\begin{lemma}\label{lem:kappa}
If $nr_n^m\to\lambda\in(0,\infty)$, then $\E K_n/n\to\kappa(2^m\lambda)$.
\end{lemma}

\begin{proof}
\emph{Step 1: reduction to one vertex.} Let $C(v)$ be the component of vertex $v$. Each component $C$ contributes $|C|$ vertices, each with $1/|C(v)|=1/|C|$, so $K_n=\sum_{v=1}^n1/|C(v)|$. By exchangeability of the vertices, 
\[
\frac{\E K_n}n=\E\Big[\frac1{|C(1)|}\Big]=\sum_{s\ge1}\frac{\Pr(|C(1)|=s)}s.
\]

\emph{Step 2: local limit.} Condition on $X_1=x$ and rescale distances by $r_n$. The other $n-1$ points are i.i.d.\ uniform, so in any fixed rescaled ball $B(x,Rr_n)$ their number is $\Bin(n-1,(2Rr_n)^m)$, which converges to a Poisson variable with mean $(2R)^m\lambda$ because $nr_n^m\to\lambda$, and, given the number, they are i.i.d.\ uniform in the ball. So, in the rescaled picture, the points near $X_1$ converge in distribution (in total variation, uniformly over balls of fixed radius) to a Poisson process $\mathcal P_\lambda$ of intensity $\lambda$ together with a point at the origin. The expected number of neighbors of the origin is $\lambda2^m=\mu$ (each ball has volume $2^m$ in the rescaled picture), and the component $C_0$ of the origin in the resulting graph is the limit object in the definition of $\kappa(\mu)$.

\emph{Step 3: convergence of the component sizes.} For a fixed $s$, the event $\{|C(1)|=s\}$ is determined by the points within graph distance $s$ of vertex $1$, hence within rescaled distance $s+1$ of $X_1$, so it depends only on the configuration in a fixed rescaled ball. By Step 2 and the fact that the event has a boundary of probability zero in the limit,
\[
\Pr(|C(1)|=s)\to\Pr(|C_0|=s)
\]
(see~\cite[Chs.~9--13]{Penrose}).

\emph{Step 4: tail bound.} For every $S$,
\[
\sum_{s>S}\frac{\Pr(|C(1)|=s)}s\le\frac1S
\]
uniformly in $n$, and the same bound holds for $|C_0|$. Hence
\[
\Big|\E\frac1{|C(1)|}-\kappa(\mu)\Big|\le\sum_{s\le S}\frac1s\big|\Pr(|C(1)|=s)-\Pr(|C_0|=s)\big|+\frac2S,
\]
and the first term tends to $0$ as $n\to\infty$ by Step 3. Letting $n\to\infty$ and then $S\to\infty$ gives
\[
\frac{\E K_n}n\to\kappa(\mu)=\kappa(2^m\lambda).
\]

\end{proof}

\subsection{Proofs for the Shannon entropy}\label{sec:proofs-shannon}

We prove the four theorems of Section~\ref{sec:shannon} in the order in which they are stated: the fixed radius, the dense regime, the thermodynamic regime and the sparse regime. The proofs combine the counting bounds with the volume and component bounds of Section~\ref{sec:prelim}.

\begin{proof}[Proof of Theorem~\ref{thm:fixed}]
\emph{Upper bound.} This is Lemma~\ref{lem:count}.

\emph{Lower bound.} We use Lemma~\ref{lem:vcb}, which reduces the lower bound to an upper bound on $\E\,\Vol(I_k)$, $k\in[n]$. Fix $k\ge2$, so that $k-1\ge k/2$. Lemma~\ref{lem:EVol} gives
\[
\E\,\Vol(I_k)\le\exp\Big(-\frac{(k-1)(2r)^m}8\Big)+K_{m,r}\Big(\frac2{(k-1)(2r)^m}\Big)^m.
\]
Since $\sup_{t>0}t^me^{-t}=(m/e)^m$, we have $e^{-t}\le(m/e)^mt^{-m}$ for $t>0$. With
\[
t=\frac{(k-1)(2r)^m}8\ge\frac{k(2r)^m}{16},
\]
the first term is at most $(m/e)^m\big(16/(k(2r)^m)\big)^m$, and in the second term $(k-1)^{-m}\le(2/k)^m$. So there is a constant $K=K(m,r)\ge1$ with $\E\,\Vol(I_k)\le Kk^{-m}$ for all $k\ge2$. Also $\E\,\Vol(I_k)\le1$, and $\E\Vol(I_1)=1$. Hence
\[
\E\,\Vol(I_k)\le\min\{1,Kk^{-m}\}
\]
for all $k\ge1$. By Lemma~\ref{lem:vcb},
\begin{align*}
H(G_n)&\ge\sum_{k=1}^n\log_2\frac1{\min\{1,Kk^{-m}\}}=\sum_{k=1}^n\big(m\log_2k-\log_2K\big)_+\\
&\ge\sum_{k=1}^n\big(m\log_2k-\log_2K\big)=m\log_2n!-n\log_2K\ge mn\log_2\frac ne-n\log_2K,
\end{align*}
where we used $n!\ge(n/e)^n$.
\end{proof}

\begin{proof}[Proof of Theorem~\ref{thm:dense}]
\emph{Upper bound.} This is Lemma~\ref{thm:local}: since $nr_n^m\to\infty$, we have $nr_n^m\ge1$ for large $n$, so
\[
H(G_n)\le mn\log_2(nr_n^{m-1})+O(n).
\]

\emph{Lower bound.} Let
\[
t_k=(k-1)(2r_n)^m=\E|L_k|,\qquad h(x)=\Big(m\log_2x+m\log_2\frac1{r_n}-\log_2K_0\Big)_+
\]
for $x>0$; $h$ is nondecreasing. By Lemma~\ref{lem:cond},
\[
\E\Big[\log_2\frac1{\Vol(I_k)}\Big]\ge\E\,g(|L_k|)
\]
with $g\ge0$ and $g(j)\ge h(j)$ for $j\ge1$. On the event $\{|L_k|\ge t_k/2\}$ we have $|L_k|>0$, hence $|L_k|\ge1$, and $g(|L_k|)\ge h(|L_k|)\ge h(t_k/2)$. The Chernoff bound gives
\[
\Pr\big(|L_k|\ge t_k/2\big)\ge1-e^{-t_k/8}.
\]
Therefore, for $k\ge2$,
\[
\E\Big[\log_2\frac1{\Vol(I_k)}\Big]\ \ge\ \big(1-e^{-\frac{t_k}8}\big)\Big(m\log_2\frac{t_k}{2}+m\log_2\frac1{r_n}-\log_2 K_0\Big)_+ .
\]
Write
\[
B_k=m\log_2\frac{t_k}2+m\log_2\frac1{r_n}-\log_2K_0.
\]
Then
\begin{align*}
B_k&=m\log_2\frac{(k-1)(2r_n)^m}{2r_n}-\log_2K_0\\
&=m\log_2(k-1)+m(m-1)\log_2r_n+m^2-m-\log_2K_0 ,
\end{align*}
that is,
\[
B_k=m\log_2(k-1)+m(m-1)\log_2r_n+O(1).
\]
Moreover,
\[
\frac{t_k}{2r_n}\le n2^{m-1}r_n^{m-1}\le2^{m-1}n,
\]
so $B_k\le m\log_2n+O(1)$. Using
\[
(1-\varepsilon)(B)_+\ge(1-\varepsilon)B\ge B-\varepsilon B_+
\]
with $\varepsilon=e^{-t_k/8}$,
\[
\E\Big[\log_2\frac1{\Vol(I_k)}\Big]\ge m\log_2(k-1)+m(m-1)\log_2r_n-O(1)-e^{-\frac{t_k}8}\big(m\log_2n+O(1)\big).
\]
Sum over $2\le k\le n$ and use Lemma~\ref{lem:vcb} (the term $k=1$ is nonnegative). We have
\[
\sum_{k=2}^nm\log_2(k-1)=m\log_2(n-1)!\ge m(n-1)\log_2\frac{n-1}e,
\]
which is $mn\log_2n-O(n)$ for $n\ge2$. Also $nr_n^m\to\infty$ gives $r_n^{-m}\le n$ eventually, so
\[
(n-1)m(m-1)\log_2r_n=mn(m-1)\log_2r_n-O(\log_2n),
\]
and the $O(\log_2 n)$ is absorbed in $O(n)$. Finally
\[
\sum_{k\ge2}e^{-\frac{t_k}8}\le\sum_{j\ge1}e^{-\frac{j(2r_n)^m}8}\le\frac8{(2r_n)^m}.
\]
Altogether,
\[
H(G_n)\ge mn\log_2\big(nr_n^{m-1}\big)-O(n)-O\Big(\frac{\log_2n}{r_n^m}\Big).
\]
\end{proof}

\begin{proof}[Proof of Theorem~\ref{thm:thermo}]
\emph{Step 1: the leading term.} Here $nr_n^m\to\lambda$, so $nr_n^m=O(1)$ and $\log_2\big(8e(1+C'_mnr_n^m)\big)=O(1)$. Also
\[
m\log_2\frac1{2r_n}=\log_2\frac{1}{(2r_n)^m}=\log_2\frac{n}{2^mnr_n^m}=\log_2n-\log_2(2^m\lambda)+o(1)=\log_2n-O(1).
\]
Lemma~\ref{thm:comp} gives the lower bound
\[
H(G_n)\ge(n-\E K_n)(\log_2n-O(1))
\]
and the upper bound
\[
H(G_n)\le(n-\E K_n)\log_2n+O(n).
\]
By Lemma~\ref{lem:kappa}, $\E K_n=n\kappa(\mu)+o(n)$, with $\kappa$ and $c_{m,\lambda}$ as in~\eqref{eq:kappa}, so $n-\E K_n=n\,c_{m,\lambda}+o(n)$ and both bounds equal $c_{m,\lambda}\,n\log_2n+O(n)+o(n\log_2n)$. Hence
\[
H(G_n)=c_{m,\lambda}\,n\log_2n\,(1+o(1))
\]
provided $c_{m,\lambda}>0$, which follows from the lower bound in the displayed inequality below (note $(1-e^{-\mu})/2>0$ for $\mu>0$).

\medskip\noindent\emph{Part~1: bounds on $c_{m,\lambda}=1-\kappa(\mu)$.} Recall from~\eqref{eq:kappa} that $\kappa(\mu)=\E[1/|C_0|]$, where $C_0$ is the component of the origin in the limiting graph; the origin has a Poisson number of neighbors with mean $\mu$. We prove the two-sided bound on $c_{m,\lambda}$ in Theorem~\ref{thm:thermo} by four elementary estimates. Parts (a) and (b) bound $\kappa(\mu)$ through the local structure at the origin, namely whether it is isolated; they give the upper bound $1-e^{-\mu}$ and the lower bound $(1-e^{-\mu})/2$ for $c_{m,\lambda}$. Parts (c) and (d) bound $\E K_n$ through global counts, namely the number of edges and the number of vertices with no earlier neighbor; they give the upper bound $\mu/2$ and the lower bound $1-(1-e^{-\mu})/\mu$. Together they give the displayed inequality in the theorem.

(a) \emph{$\kappa\ge e^{-\mu}$, i.e.\ $c\le1-e^{-\mu}$.} The origin is isolated with probability $e^{-\mu}$, and then $1/|C_0|=1$; on the complement $1/|C_0|\ge0$.

(b) \emph{$\kappa\le e^{-\mu}+\frac12(1-e^{-\mu})$, i.e.\ $c\ge(1-e^{-\mu})/2$.} On the event that the origin is not isolated, $|C_0|\ge2$, so $1/|C_0|\le1/2$. Hence
\[
\kappa\le e^{-\mu}\cdot1+(1-e^{-\mu})\cdot\frac12,
\]
and 
\[
1-\kappa\ge1-e^{-\mu}-\frac12(1-e^{-\mu})=\frac12(1-e^{-\mu}).
\]

(c) \emph{$c\le\mu/2$.} Let $s_1,\dots,s_{K_n}$ be the sizes of the components of $G_n$, so that $\sum_js_j=n$. A connected graph on $s$ vertices contains a spanning tree, hence has at least $s-1$ edges, and different components have disjoint edge sets. Therefore
\[
\#\text{edges}\ \ge\ \sum_j(s_j-1)=\sum_js_j-K_n=n-K_n.
\]
The expected number of edges is $\binom n2(2r_n)^m$, hence
\[
\frac{n-\E K_n}n\le\frac{(n-1)(2r_n)^m}2\to\frac\mu2.
\]
Dividing by $n$ and using $\E K_n/n\to\kappa$ gives $c\le\mu/2$.

(d) \emph{$c\ge1-(1-e^{-\mu})/\mu$.} In the ordering used in Lemma~\ref{lem:vcb}, call vertex $k$ \emph{early-free} if it has no neighbor among $1,\dots,k-1$. The smallest label of every component is early-free, so the number $F_n$ of early-free vertices satisfies $F_n\ge K_n$. Vertex $k$ is early-free with probability $(1-(2r_n)^m)^{k-1}$, so
\[
\E K_n\le\E F_n=\sum_{k=1}^n\big(1-(2r_n)^m\big)^{k-1}=\frac{1-(1-(2r_n)^m)^n}{(2r_n)^m}.
\]
Since $n(2r_n)^m\to\mu$ and $(1-(2r_n)^m)^n\to e^{-\mu}$, the right-hand side divided by $n$ tends to $(1-e^{-\mu})/\mu$. Hence $\kappa(\mu)\le(1-e^{-\mu})/\mu$, that is, $c\ge1-(1-e^{-\mu})/\mu$.

\medskip\noindent\emph{Part~2: $m=1$.} The $n$ points cut the circle $\T^1$ into $n$ arcs (gaps). Two points are adjacent exactly when one of the two arcs between them has length at most $r_n$, and then every gap on that arc is at most $r_n$. Hence two points lie in the same component exactly when they are joined by a chain of consecutive gaps of length at most $r_n$, so the components are separated precisely by the gaps longer than $r_n$. If at least one gap exceeds $r_n$, the number of components equals the number of gaps exceeding $r_n$; if none does, the graph is connected and $K_n=1$. So $K_n=\max\{1,N\}$ with $N=\#\{\text{gaps}>r_n\}$, and $|K_n-N|\le1$. Fix $i$ and call the arc from $X_i$ clockwise to the next point the gap at $X_i$. This gap is longer than $r_n$ exactly when none of the other $n-1$ points lies in the clockwise arc of length $r_n$ starting at $X_i$. Given $X_i$, these $n-1$ points are independent and uniform, so
\[
\Pr(\text{gap at }X_i>r_n)=(1-r_n)^{n-1}.
\]
Since
\[
N=\sum_{i=1}^n\mathbf 1\{\text{gap at }X_i>r_n\},
\]
we get $\E N=n(1-r_n)^{n-1}$. Since $nr_n\to\lambda$, $(1-r_n)^{n-1}\to e^{-\lambda}$, so
\[
\E K_n=n(1-r_n)^{n-1}+O(1)\sim ne^{-\lambda}.
\]
Comparing with $\E K_n/n\to\kappa(\mu)$ gives $\kappa(\mu)=e^{-\lambda}$, i.e.\ $c_{1,\lambda}=1-e^{-\lambda}$ (note $\mu=2\lambda$ in dimension one).
\end{proof}

\begin{proof}[Proof of Theorem~\ref{thm:sparse}]
Since $nr_n^m\to0$, we have $n(2r_n)^m\to0$.

\emph{Upper bound.} By~\eqref{eq:edges},
\[
H(G_n)\le\binom n2h_2\big((2r_n)^m\big),
\]
where
\[
h_2(x)=x\log_2\frac1x+(1-x)\log_2\frac1{1-x}.
\]
For $0<x\le1/2$, $(1-x)\log_2\frac1{1-x}\le x\log_2e$ because $\ln\frac1{1-x}\le\frac x{1-x}$, so $(1-x)\ln\frac1{1-x}\le x$. Thus
\[
h_2\big((2r_n)^m\big)\le(2r_n)^m\big(\log_2\frac1{(2r_n)^m}+\log_2e\big)=(2r_n)^m\big(m\log_2\frac1{2r_n}+\log_2e\big),
\]
which is the claimed upper bound with the $O(1)$ equal to $\log_2e$.

\emph{Lower bound.} By Lemma~\ref{lem:vcb}, 
\[
H(G_n)\ge\sum_{k=1}^n\E\log_2\frac1{\Vol(I_k)}.
\]
If $L_k\neq\emptyset$ then $I_k\subset B(X_i,r_n)$ for some $i$, so 
\[\Vol(I_k)\le(2r_n)^m,\qquad \log_2\frac1{\Vol(I_k)}\ge m\log_2\frac1{2r_n}.
\]
Hence
\[
\E\log_2\frac1{\Vol(I_k)}\ge P_k\,m\log_2\frac1{2r_n},\qquad P_k=\Pr(L_k\ne\emptyset)=1-\big(1-(2r_n)^m\big)^{k-1}.
\]
By the Bonferroni inequality $(1-q)^{j}\le1-jq+\binom j2q^2$ with $q=(2r_n)^m$,
\begin{align*}
P_k&\ge(k-1)(2r_n)^m-\binom{k-1}2(2r_n)^{2m}\\
&\ge(k-1)(2r_n)^m\Big(1-\frac{(k-1)(2r_n)^m}2\Big)\ge(k-1)(2r_n)^m\big(1-n(2r_n)^m\big).
\end{align*}
Summing over $k\le n$ gives
\[
\sum_kP_k\ge\binom n2(2r_n)^m\big(1-n(2r_n)^m\big),
\]
and the lower bound follows. (Both sides of the theorem are nonnegative, since $n(2r_n)^m\to0$.)
\end{proof}

\subsection{Tools for the R\'enyi entropies}\label{sec:renyi-tools}

This subsection collects the tools for the collision entropy and the min-entropy. We begin with general bounds based on the Cauchy--Schwarz inequality and on covers of graphs by cliques. We then treat a fixed radius. There, the portmanteau theorem, the Kneser--Macbeath theorem and Sanov's theorem give the exponential rate of the clique probabilities, and the portmanteau theorem and Sanov's theorem identify the collision constant. The remaining lemmas relate collisions to connected components and to packings of hard cubes, and are used in the thermodynamic and critical regimes.

\begin{lemma}[Cauchy--Schwarz bound]\label{lem:cs}
For every finite set $\mathcal F$ of graphs,
\[
H_2(G_n)\le2\log_2\frac1{\Pr(G_n\in\mathcal F)}+\log_2|\mathcal F|.
\]
\end{lemma}

\begin{proof}
Write $p(g)=\Pr(G_n=g)$. By definition of the collision entropy,
\[
\sum_gp(g)^2=2^{-H_2(G_n)}.
\]
By the Cauchy--Schwarz inequality applied to the vectors $(1)_{g\in\mathcal F}$ and $(p(g))_{g\in\mathcal F}$,
\[
\Pr(G_n\in\mathcal F)^2=\Big(\sum_{g\in\mathcal F}1\cdot p(g)\Big)^2\le|\mathcal F|\sum_{g\in\mathcal F}p(g)^2\le|\mathcal F|\sum_gp(g)^2=|\mathcal F|\,2^{-H_2(G_n)}.
\]
Taking $\log_2$ of both sides gives
\[
2\log_2\Pr(G_n\in\mathcal F)\le\log_2|\mathcal F|-H_2(G_n),
\]
that is,
\[
H_2(G_n)\le\log_2|\mathcal F|+2\log_2\frac1{\Pr(G_n\in\mathcal F)}.
\]

\end{proof}

\begin{lemma}[Packed cliques]\label{lem:packed}
Let $k\ge1$ be an integer with $kr_n<1$, and let $s=\min\{r_n,\,1/k-r_n\}$. Then
\[
H_2(G_n)\le mn\,\varphi_{r_n}(k),\qquad\varphi_{r_n}(k)\eqdef2\log_2\frac1s-\log_2 k.
\]
\end{lemma}

\begin{proof}
\emph{Step 1: the arcs.} For $0\le i<k$ let $J_i=[i/k,\,i/k+s)\subset\T^1$. Since $s\le1/k-r_n$, consecutive arcs (including $J_{k-1}$ and $J_0$) are separated by a gap of length $1/k-s\ge r_n$, and since $s\le r_n$ each arc has length at most $r_n$. The $k$ arcs have total length $ks<1$ (because $s\le1/k-r_n<1/k$).

\emph{Step 2: the boxes.} The $k^m$ boxes $J_{i_1}\times\dots\times J_{i_m}$ are pairwise disjoint and have total volume $(ks)^m$. Call a configuration $(X_1,X_2,\dots,X_n)$ \emph{good} if every point $X_v$ lies in one of these boxes. Each point lies in the union of the boxes with probability $(ks)^m$, and the points are independent and uniform, so 
\[
\Pr(\text{good})=\big((ks)^m\big)^n=(ks)^{mn}.
\]

\emph{Step 3: the graph on a good configuration.} Let $x,y$ be points in the same box. In every coordinate their distance is less than $s\le r_n$, so $d(x,y)<r_n$ and they are adjacent. Let $x,y$ lie in different boxes. Then in some coordinate they lie in different arcs, and the circular distance in that coordinate is at least $1/k-s\ge r_n$, so $d(x,y)\ge r_n$. Equality $d(x,y)=r_n$ has probability $0$ (the set of pairs at distance exactly $r_n$ is a null set). So, with probability one on the good event, $x\sim y$ if and only if $x,y$ are in the same box. Hence $G_n$ is determined by the assignment of the $n$ vertices to the $k^m$ boxes, and so lies in a family $\mathcal F$ with $|\mathcal F|\le(k^m)^n=k^{mn}$.

\emph{Step 4: conclusion.} We have 
\[
\Pr(G_n\in\mathcal F)\ge\Pr(\text{good})=(ks)^{mn}.
\]
Lemma~\ref{lem:cs} gives
\begin{align*}
H_2(G_n)&\le2mn\log_2\frac1{ks}+mn\log_2k\\
&=mn\Big(2\log_2\frac1s-2\log_2k+\log_2k\Big)=mn\Big(2\log_2\frac1s-\log_2k\Big).\qedhere
\end{align*}
\end{proof}

The next lemma is the key to the lower bounds. A realizable graph can always be covered by at most $\lceil1/r_n\rceil^m$ cliques, and the $\ell_\infty$ distance makes the probability that a fixed vertex set is a clique factorize over coordinates.

\begin{lemma}[Clique cover]\label{lem:cover}
Let $r_n<1/3$ and $N_{r_n}\eqdef\lceil1/r_n\rceil^m$. Then $k$ independent uniform points on $\T^1$ are pairwise within distance $r_n$ with probability exactly $kr_n^{k-1}$. Moreover, if $N_{r_n}\le n$, then for every graph $g$ on $[n]$,
\[
\log_2\frac1{\Pr(G_n=g)}\ \ge\ m\,(n-N_{r_n})\log_2\frac1{r_n}-m\,N_{r_n}\log_2\frac{en}{N_{r_n}}.
\]
\end{lemma}

\begin{proof}
\emph{One dimension.} Let $y_1,\dots,y_k\in\T^1$ be pairwise within circular distance $r_n<1/3$. All of them lie in the arc of length $2r_n$ centered at $y_1$. For two points of this arc, the linear distance $d$ along the arc is at most $2r_n$. If $d>1/2$, the circular distance would be $1-d\ge1-2r_n>r_n$, which is impossible. So $d\le1/2$, the circular distance equals $d$, and hence $d\le r_n$. The points therefore lie in an arc of length $r_n$. Conversely, points in an arc of length $r_n$ are pairwise within distance $r_n$. For an arc length $a\le1/2$, the probability that $k$ uniform points lie in a common arc of length $a$ is $ka^{k-1}$. Indeed, for the point $X_i$, the event $E_i=\{$all other $k-1$ points lie in the arc $[X_i,X_i+a]\}$ has probability $a^{k-1}$, since the other points are independent and uniform. The $k$ points lie in a common arc of length $a$ if and only if one of them is the left end of such an arc, that is, if some $E_i$ holds. For $a\le1/2$ the events $E_1,\dots,E_k$ are disjoint up to a null set (two of them can hold simultaneously only if the points are at distance exactly $1/2$ and $a=1/2$), so the required probability is $\sum_i\Pr(E_i)=ka^{k-1}$.

\emph{Covering.} Let $\Pr(G_n=g)>0$ and fix a configuration $x$ with $G(x)=g$. Partition $\T^m$ into $N_{r_n}$ half-open cubes of side $1/\lceil1/r_n\rceil\le r_n$. Vertices whose points lie in the same cube are pairwise adjacent. This gives a partition of $[n]$ into $N\le N_{r_n}$ sets $C_1,\dots,C_N$, each a clique of $g$. On the event $\{G_n=g\}$ every $C_j$ is a clique of $G_n$. These events are independent, because they involve disjoint sets of points. With the $\ell_\infty$ distance, a set is a clique if and only if its projections to every coordinate are pairwise within distance $r_n$, and the coordinates are independent. Hence
\[
\Pr(G_n=g)\le\prod_{j=1}^N\big(|C_j|\,r_n^{|C_j|-1}\big)^m.
\]
By concavity, 
\[
\sum_j\log_2|C_j|\le N\log_2\frac nN\le N\log_2\frac{en}N.
\]
The function $x\mapsto x\log_2(en/x)$ is increasing on $(0,n]$, so this is at most $N_{r_n}\log_2(en/N_{r_n})$. Together with
\[
\sum_j(|C_j|-1)=n-N\ge n-N_{r_n},
\]
this proves the claim.
\end{proof}

We use three standard results, all in the proof of Lemma~\ref{lem:sanov}. The first is the portmanteau theorem, which characterizes weak convergence through open sets; we use it to show that a set of measures is closed under convergence in distribution.

\begin{theorem}[Portmanteau~{\cite[Thm.~2.1]{Billingsley}}]\label{thm:portmanteau}
Let $\nu_j$ and $\nu$ be probability measures on a metric space. Then $\nu_j\to\nu$ weakly, that is, in distribution, if and only if $\liminf_j\nu_j(U)\ge\nu(U)$ for every open set $U$.
\end{theorem}

The second is a lower bound for the measure of a sum set on the circle, which we use to show that a closed subset of the circle of diameter at most $r$ has measure at most $r$.

\begin{theorem}[Kneser--Macbeath~\cite{Macbeath}]\label{thm:km}
If $\Upsilon_1,\Upsilon_2\subseteq\T^1$ are nonempty closed sets, then
\[
\Vol(\Upsilon_1+\Upsilon_2)\ge\min\{1,\Vol(\Upsilon_1)+\Vol(\Upsilon_2)\}.
\]

\end{theorem}

The third is the upper bound in Sanov's theorem, which gives the exponential rate of the probability that the empirical measure of i.i.d.\ points lies in a closed set of measures; we also use it in the proof of Lemma~\ref{lem:collfixed}. Let $\Sigma$ be a compact metric space and $\vartheta$ a probability measure on $\Sigma$. For a probability measure $\nu$ on $\Sigma$, the Kullback--Leibler divergence of $\nu$ from $\vartheta$, measured in bits, is
\[
D(\nu\,\|\,\vartheta)=\int\log_2\frac{d\nu}{d\vartheta}\,d\nu
\]
if $\nu$ is absolutely continuous with respect to $\vartheta$, and $D(\nu\,\|\,\vartheta)=+\infty$ otherwise.

\begin{theorem}[Sanov~{\cite[Thm.~6.2.10]{DZ}}]\label{thm:sanov}
Let $Z_1,Z_2,\dots$ be i.i.d.\ with law $\vartheta$, and let $\hat\nu_n=\frac1n\sum_{i=1}^n\delta_{Z_i}$ be their empirical measure. If $\Gamma$ is a set of probability measures on $\Sigma$ that is closed under convergence in distribution, then
\[
\limsup_{n\to\infty}\frac1n\log_2\Pr(\hat\nu_n\in\Gamma)\le-\inf_{\nu\in\Gamma}D(\nu\,\|\,\vartheta).
\]
\end{theorem}

Dembo and Zeitouni~\cite{DZ} state this with natural logarithms; dividing both sides by $\ln2$ gives the form above.

For $1/3\le r_n<1/2$, $k$ points on the circle can be pairwise within distance $r_n$ without lying in an arc of length $r_n$. The following lemma shows that the exponential rate is still $r_n$.

\begin{lemma}\label{lem:sanov}
Fix $r\in(0,1/2)$, and let $P_1(k)$ be the probability that $k$ independent uniform points on $\T^1$ are pairwise within distance $r$. Then
\[
\log_2 P_1(k)=-k\log_2(1/r)+o(k)
\]
as $k\to\infty$, where the $o(k)$ term may depend on $r$.
\end{lemma}

\begin{proof}
The lower bound $P_1(k)\ge kr^{k-1}$ holds because points in an arc of length $r$ are pairwise within distance $r$.

For the upper bound, we first show that a closed set $S\subseteq\T^1$ of diameter at most $r$ has Lebesgue measure $\Vol(S)\le r$. On the circle, for $r\ge1/3$ such a set need not lie in an arc of length $r$ (for instance, for $r=0.4$ the points $0$, $0.4$ and $0.8$ are pairwise within distance $r$, but no arc of length $r$ contains all three), so we bound its measure directly. Let $\delta=1/2-r$. If $y,z\in S$ and $y=z+1/2+u$ with $|u|<\delta$, then the circular distance between $y$ and $z$ is $1/2-|u|>r$, which is impossible. Hence $S$ is disjoint from $S'\eqdef S+1/2+[-\delta',\delta']$ for every $\delta'<\delta$, so
\[
\Vol(S)+\Vol(S')\le1.
\]
Translation preserves Lebesgue measure, so $\Vol(S')=\Vol(S+[-\delta',\delta'])$, and by the Kneser--Macbeath theorem (Theorem~\ref{thm:km}) applied to the closed sets $S$ and $[-\delta',\delta']$,
\[
\Vol(S')\ge\min\{1,\Vol(S)+2\delta'\}.
\]
We show
\[
2\Vol(S)+2\delta'\le1
\]
in both cases.
\begin{itemize}
\item Case $\Vol(S)+2\delta'\le1$. Then $\Vol(S')\ge\Vol(S)+2\delta'$, so 
\[
\Vol(S)+\Vol(S)+2\delta'\le\Vol(S)+\Vol(S')\le1.
\]
That is,
\[
2\Vol(S)+2\delta'\le1.
\]
\item Case $\Vol(S)+2\delta'>1$. Then $\Vol(S')\ge1$, so $\Vol(S)+\Vol(S')\le1$ forces $\Vol(S)=0$. In this case
\[
2\Vol(S)+2\delta'=2\delta'\le1
\]
holds directly, because $\delta'<\delta=1/2-r<1/2$.
\end{itemize}
Letting $\delta'\uparrow\delta$ in $2\Vol(S)+2\delta'\le1$ gives $\Vol(S)\le r$.

Next, let $\Gamma$ be the set of probability measures on $\T^1$ whose support has diameter at most $r$. This set is closed under convergence in distribution. Indeed, let $\nu_j\in\Gamma$ with $\nu_j\to\nu$ in distribution. Suppose $\nu\notin\Gamma$. Then there exist $x,y\in\operatorname{supp}\nu$ at distance greater than $r$. By continuity of the distance, there are open neighborhoods $U\ni x$ and $V\ni y$ such that every point of $U$ is at distance greater than $r$ from every point of $V$. Then $\nu(U),\nu(V)>0$, so, by the portmanteau theorem (Theorem~\ref{thm:portmanteau}), $\liminf_j\nu_j(U)\ge\nu(U)>0$ and likewise for $V$. Hence $\operatorname{supp}\nu_j$ meets both $U$ and $V$ for large $j$, contradicting $\nu_j\in\Gamma$. Let $\hat\nu_k=\frac1k\sum_{i=1}^k\delta_{X_i}$ be the empirical measure of $X_1,\dots,X_k$; its support is the finite set $\{X_1,\dots,X_k\}$. Hence $X_1,\dots,X_k$ are pairwise within distance $r$ exactly when $\hat\nu_k\in\Gamma$, and $P_1(k)=\Pr(\hat\nu_k\in\Gamma)$. By Sanov's theorem (Theorem~\ref{thm:sanov}) with $\Sigma=\T^1$ and $\vartheta=\mathrm{Unif}$, applied to $X_1,\dots,X_k$ and the closed set $\Gamma$,
\[
\limsup_k\frac1k\log_2 P_1(k)\le-\inf_{\nu\in\Gamma}D(\nu\,\|\,\mathrm{Unif}),
\]
where $D(\nu\,\|\,\mathrm{Unif})$ is the Kullback--Leibler divergence between $\nu$ and the uniform distribution $\mathrm{Unif}$ on $\T^1$ (defined before Theorem~\ref{thm:sanov}); it equals $\int f\log_2f\,dx$ if $\nu$ has a density $f$, and $+\infty$ otherwise. If $D(\nu\|\mathrm{Unif})<\infty$, then $\nu$ has a density $f$. Let $S=\operatorname{supp}\nu$. It is closed by the definition
\[
\operatorname{supp}\nu=\{x:\ \nu(U)>0\ \text{for every open } U\ni x\},
\]
since $S^c$ is then the union of all open $\nu$-null sets. By second countability, $S^c$ is a countable union of such sets, so $\nu(S^c)=0$. Then $f=0$ off $S$, $\int_Sf\,dx=1$ (so $\Vol(S)>0$), and $\Vol(S)\le r$ by the first step. With the convention $0\log_20=0$,
\[
D(\nu\|\mathrm{Unif})=\int_Sf\log_2f\,dx.
\]
Apply Jensen's inequality to the convex function $\varphi(t)=t\log_2t$ and the uniform probability measure on $S$:
\[
\frac1{\Vol(S)}\int_S\varphi(f)\,dx\ge\varphi\Big(\frac1{\Vol(S)}\int_Sf\,dx\Big)=\varphi\Big(\frac1{\Vol(S)}\Big)=\frac1{\Vol(S)}\log_2\frac1{\Vol(S)}.
\]
Multiplying by $\Vol(S)$ gives
\[
D(\nu\|\mathrm{Unif})\ge\log_2\frac1{\Vol(S)}\ge\log_2\frac1r.
\]

\end{proof}

\begin{lemma}[Collisions at a fixed radius]\label{lem:collfixed}
Fix $r\in(0,1/2)$, so that $r$ does not depend on $n$, and let $G'_n$ be an independent copy of $G_n$. Then
\[
\lim_{n\to\infty}\frac1n\log_2\Pr(G_n=G'_n)=\log_2\gamma_{m,r},
\]
so that
\[
H_2(G_n)=n\log_2(1/\gamma_{m,r})+o(n),
\]
where $\gamma_{m,r}$ is the constant defined in~\eqref{eq:gamma} and the $o(n)$ term may depend on $m$ and $r$.
\end{lemma}

\begin{proof}
Let $G_n$ and $G'_n$ be generated by independent configurations $X=(X_1,\dots,X_n)$ and $X'=(X'_1,\dots,X'_n)$, and put $Z_i=(X_i,X'_i)$. The $Z_i$ are i.i.d.\ uniform on $\T^{2m}$, and
\[
\sum_g\Pr(G_n=g)^2=\Pr(G_n=G'_n).
\]

\emph{Lower bound.} Let $\mathcal K$ be measurable and consistent (see Section~\ref{sec:regimes} for the definition). Almost surely, no two points of $X$, and no two points of $X'$, are at distance exactly $r$. On the event that $Z_i\in \mathcal K$ for every $i$, consistency then gives $d(X_i,X_j)\le r$ if and only if $d(X'_i,X'_j)\le r$, for all $i\ne j$. Hence
\[
\Pr(G_n=G'_n)\ge\Vol(\mathcal K)^n.
\]
Taking the supremum over $\mathcal K$ in the definition~\eqref{eq:gamma} of $\gamma_{m,r}$ gives $\Pr(G_n=G'_n)\ge\gamma_{m,r}^n$, that is,
\[
\frac1n\log_2\Pr(G_n=G'_n)\ge\log_2\gamma_{m,r}.
\]

\emph{Upper bound.} On the event $\{G_n=G'_n\}$, the support $\{Z_1,\dots,Z_n\}$ of the empirical measure $\hat\nu_n=(1/n)\sum_i\delta_{Z_i}$ is consistent. Indeed, let $i\ne j$ and suppose $d(X_i,X_j)<r$. Then $i\sim j$ in $G_n$, hence in $G'_n$, so $d(X'_i,X'_j)\le r$ and the pair $Z_i,Z_j$ is not of the forbidden form $d(X_i,X_j)<r<d(X'_i,X'_j)$. The other forbidden form is excluded in the same way with the two graphs exchanged. Let $\Gamma$ be the set of probability measures on $\T^{2m}$ whose support is consistent. This set is closed under convergence in distribution. Indeed, let $\nu_j\in\Gamma$ with $\nu_j\to\nu$ in distribution, and suppose $\nu\notin\Gamma$. Then $\operatorname{supp}\nu$ is not consistent, so it contains two points $z=(x,x')$ and $w=(y,y')$ with, say, $d(x,y)<r<d(x',y')$. The other forbidden pattern, $d(x',y')<r<d(x,y)$, is handled in the same way with the two coordinates exchanged. The distances are continuous functions of the points, so there are open neighborhoods $U\ni z$ and $V\ni w$ in $\T^{2m}$ such that every $(u,u')\in U$ and $(v,v')\in V$ satisfy $d(u,v)<r<d(u',v')$. Since $z,w\in\operatorname{supp}\nu$, we have $\nu(U),\nu(V)>0$. By the portmanteau theorem (Theorem~\ref{thm:portmanteau}), $\liminf_j\nu_j(U)\ge\nu(U)>0$ and likewise for $V$. Hence, for large $j$, $\nu_j(U)>0$ and $\nu_j(V)>0$, so $\operatorname{supp}\nu_j$ meets both $U$ and $V$. Two points of $\operatorname{supp}\nu_j$, one in $U$ and one in $V$, form a forbidden pair, which contradicts $\nu_j\in\Gamma$. Sanov's theorem (Theorem~\ref{thm:sanov}) with $\Sigma=\T^{2m}$ and $\vartheta=\mathrm{Unif}$, applied to $Z_1,\dots,Z_n$ and the closed set $\Gamma$, gives
\[
\limsup_n\frac1n\log_2\Pr(G_n=G'_n)\le-\inf_{\nu\in\Gamma}D(\nu\,\|\,\mathrm{Unif}).
\]
If $D(\nu\|\mathrm{Unif})<\infty$, then $\nu$ has a density $f$. Let $S=\operatorname{supp}\nu$. It is closed by the definition
\[
\operatorname{supp}\nu=\{x:\ \nu(U)>0\ \text{for every open } U\ni x\},
\]
since $S^c$ is then the union of all open $\nu$-null sets. By second countability, $S^c$ is a countable union of such sets, so $\nu(S^c)=0$. Then $f=0$ outside $S$, $\int_Sf\,dx=1$ (so $\Vol(S)>0$), and $S$ is measurable (being closed) and consistent (because $\nu\in\Gamma$), so $\Vol(S)\le\gamma_{m,r}$ by~\eqref{eq:gamma}. As in the proof of Lemma~\ref{lem:sanov}, Jensen's inequality for the convex function $t\log_2t$ and the uniform probability measure on $S$ gives
\[
D(\nu\|\mathrm{Unif})=\int_Sf\log_2f\,dx\ge\log_2\frac1{\Vol(S)}\ge\log_2\frac1{\gamma_{m,r}}.
\]

\end{proof}

\begin{lemma}[The collision constant]\label{lem:translation}
For every $r\in(0,1/2)$, with $q=\lfloor1/(2r)\rfloor$,
\[
\big(qr^2+(1-(2q+1)r)_+^2\big)^m\ \le\ \gamma_{m,r}\ \le\ 2^{-m},
\]
and $qr^2+(1-(2q+1)r)_+^2\le r(1-r)$.
\end{lemma}

\begin{proof}
\emph{Lower bound.} On the circle, take $q$ arcs of length $r$ starting at $0,2r,\dots,2(q-1)r$, and, if $t\eqdef1-(2q+1)r>0$, one more arc of length $t$ starting at $2qr$ (it ends at $2qr+t=1-r$). Consecutive arcs, including the last and the first, are separated by gaps of length at least $r$. Let $\mathcal K_1\subseteq\T\times\T$ be the union of the squares $J\times J$ over these arcs $J$, so that
\[
\Vol(\mathcal K_1)=qr^2+t_+^2.
\]
Two points of $\mathcal K_1$ in the same square are within distance $r$ in both coordinates, and two points in different squares are at distance at least $r$ in both, so $\mathcal K_1$ is consistent when $m=1$. Let $\mathcal K$ be the set of $(x,x')\in\T^m\times\T^m$ with $(x_l,x'_l)\in \mathcal K_1$ for every $l$, so that
\[
\Vol(\mathcal K)=\Vol(\mathcal K_1)^m.
\]
Let $(x,x'),(y,y')\in \mathcal K$. If $d(x,y)<r$, then $\rho(x_l,y_l)<r$ for every $l$, hence $\rho(x'_l,y'_l)\le r$ for every $l$, and $d(x',y')\le r$. If $d(x,y)>r$, then $\rho(x_l,y_l)>r$ for some $l$, hence $\rho(x'_l,y'_l)\ge r$ and $d(x',y')\ge r$. The first case excludes the pattern $d(x,y)<r<d(x',y')$ and the second excludes $d(x',y')<r<d(x,y)$, so $\mathcal K$ is consistent. By the definition~\eqref{eq:gamma} of $\gamma_{m,r}$, 
\[
\gamma_{m,r}\ge\Vol(\mathcal K)=\big(qr^2+t_+^2\big)^m.
\]
We also show that
\[
qr^2+t_+^2\le r(1-r).
\]
Since $q+1>\frac1{2r}$, we have $(2q+2)r>1$, so $t<r$, and hence $qr^2+t_+^2\le r\,(qr+t_+)$. Moreover, $qr+t_+\le1-r$: if $t>0$, then $qr+t=1-(q+1)r\le1-r$, and if $t\le0$, then $qr\le\frac12<1-r$, because $2qr\le1$ and $r<\frac12$. Therefore $qr^2+t_+^2\le r\,(qr+t_+)\le r(1-r)$.

\emph{Upper bound.} Let $\mathcal K$ be measurable and consistent, and for $x'\in\T^m$ let $\mathcal K^{x'}=\{x:(x,x')\in\mathcal K\}$. Two points $x,y\in\mathcal K^{x'}$ satisfy $d(x,y)\le r$, by consistency, because their partners coincide. Fix a coordinate $l$ and let $S_l\subseteq\T^1$ be the closure of the set of $l$-th coordinates of points of $\mathcal K^{x'}$. Any two points of $S_l$ are within distance $r<1/2$, so $S_l$ and $S_l+1/2$ are disjoint, and hence $\Vol(S_l)\le1/2$. Since $\mathcal K^{x'}\subseteq S_1\times\dots\times S_m$, we get $\Vol(\mathcal K^{x'})\le2^{-m}$. By Fubini's theorem, 
\[
\Vol(\mathcal K)=\int_{\T^m}\Vol(\mathcal K^{x'})\,dx'\le2^{-m}.
\]
Taking the supremum over $\mathcal K$ gives $\gamma_{m,r}\le2^{-m}$.
\end{proof}

\begin{lemma}[Collisions and components]\label{lem:collide}
Let $a=n(2r_n)^m$, and for $0\le K\le n$ let $Z_K(r_n)$ be the probability that $K$ independent uniform points on $\T^m$ are pairwise at $\ell_\infty$ distance greater than $r_n$. Every graph $g$ with $n-j$ components satisfies
\[
\Pr(G_n=g)\le Z_{n-j}(r_n)\,(2r_n)^{mj},
\]
and
\[
\sum_g\Pr(G_n=g)^2\ \le\ (n+1)\sum_{j=0}^{n}\Big(\frac{4e^2a^2}{j}\Big)^j\,Z_{n-j}(r_n)^2.
\]
\end{lemma}

\begin{proof}
Fix a graph $g$ with $n-j$ components, let $V$ be its set of non-isolated vertices, $t=|V|$, and let $k$ be the number of components of $g[V]$, so that $j=t-k$ (the $n-t$ isolated vertices and the $k$ components of $g[V]$ give $n-t+k=n-j$ components). Every component of $g[V]$ has at least two vertices, so $k\le t/2\le j$ and $t\le2j$. Fix a rule that assigns to $g$ a spanning forest $F$ of $g[V]$ with $k$ trees, each rooted at its smallest vertex, and the forest has $t-k=j$ edges. For a rooted forest $F$ on $V$ with $k$ trees, let $R(F)$ be the set consisting of the $k$ roots of $F$ and the $n-t$ vertices outside $V$, so that $|R(F)|=n-j$, and let $E_F$ be the event, in terms of the points $X_1,\dots,X_n$, that
\begin{itemize}
\item $d(X_u,X_v)\le r_n$ for every edge $\{u,v\}$ of $F$, and
\item $d(X_u,X_v)>r_n$ for all distinct $u,v\in R(F)$.
\end{itemize}
Recall that $\{G_n=g\}$ is the event, in terms of the points $X_1,\dots,X_n$, that $d(X_i,X_j)\le r_n$ for the pairs $\{i,j\}$ that are edges of $g$ and $d(X_i,X_j)>r_n$ for all other pairs. If $G_n=g$ and $F=F(g)$, then the first condition holds because $F$ is a subgraph of $g$, and the second holds because roots of different trees lie in different components of $g[V]$ and the vertices outside $V$ are isolated in $g$. Hence $\{G_n=g\}\subseteq E_{F(g)}$. The second condition involves only the $n-j$ independent uniform points indexed by $R(F)$, and has probability $Z_{n-j}(r_n)$. Condition on their positions. Integrating out the $j$ non-roots from the leaves towards the roots, each contributing a factor at most $(2r_n)^m$, gives
\[
\Pr(E_F)\le Z_{n-j}(r_n)(2r_n)^{mj},
\]
which proves the first claim. Let $\mathcal G_{V,k}$ be the class of all graphs whose set of non-isolated vertices is exactly $V$ and for which $g[V]$ has $k$ components. Every graph in $\mathcal G_{V,k}$ has $n-j$ components with $j=t-k$, and the classes $\mathcal G_{V,k}$ partition the set of all graphs. Write $p(g)=\Pr(G_n=g)$ and $F(g)$ for the forest assigned to $g$. We bound $\sum_{g\in\mathcal G_{V,k}}p(g)^2$ in three steps.
\begin{enumerate}[label=\emph{Step \arabic*.},leftmargin=*]
\item Since
\[
\sum_{g\in\mathcal G_{V,k}}p(g)^2\le\max_{g\in\mathcal G_{V,k}}p(g)\cdot\sum_{g\in\mathcal G_{V,k}}p(g),
\]
and by the first claim
\[
\max_{g\in\mathcal G_{V,k}}p(g)\le Z_{n-j}(r_n)(2r_n)^{mj},
\]
it remains to bound $\sum_{g\in\mathcal G_{V,k}}p(g)$.
\item We show
\[
\sum_{g\in\mathcal G_{V,k}}p(g)\le\sum_F\Pr(E_F),
\]
where $F$ ranges over the possible forests. On $\{G_n=g\}$ the forest $F(g)$ is present and its roots are pairwise non-adjacent, so $\{G_n=g\}\subseteq E_{F(g)}$. Different graphs may be assigned the same forest, but the events $\{G_n=g\}$ are disjoint for different $g$, and each of those with $F(g)=F$ is contained in $E_F$, so their union is contained in $E_F$. Hence, for every forest $F$,
\[
\sum_{g\in\mathcal G_{V,k}:\,F(g)=F}p(g)=\Pr\big(\bigcup_{g\in\mathcal G_{V,k}:\,F(g)=F}\{G_n=g\}\big)\le\Pr(E_F).
\]
Summing over $F$ gives the claim.
\item Each forest satisfies $\Pr(E_F)\le Z_{n-j}(r_n)(2r_n)^{mj}$, as shown above. Each forest $F$ is a rooted forest on $V$ with $k$ trees, so the number of forests is at most the number $N_{t,k}$ of such rooted forests. Hence
\[
\sum_F\Pr(E_F)\le N_{t,k}\,Z_{n-j}(r_n)(2r_n)^{mj}.
\]

\end{enumerate}
Combining the three steps,
\[
\sum_{g\in\mathcal G_{V,k}}p(g)^2\le Z_{n-j}(r_n)(2r_n)^{mj}\cdot N_{t,k}\,Z_{n-j}(r_n)(2r_n)^{mj}=N_{t,k}\,Z_{n-j}(r_n)^2(2r_n)^{2mj},
\]
where $N_{t,k}\le\binom tk\,k\,t^{t-k-1}\le2^tt^j$ is the number of rooted forests on $V$ with $k$ trees (Theorem~\ref{thm:cayley}, with the $k$ roots chosen in $\binom tk$ ways). It remains to add these bounds over all classes. Since the classes $\mathcal G_{V,k}$ partition the set of all graphs,
\[
\sum_gp(g)^2=\sum_t\ \sum_{|V|=t}\ \sum_j\ \sum_{g\in\mathcal G_{V,k}}p(g)^2,\qquad k=t-j.
\]
The bound just obtained depends on $V$ only through $t=|V|$, and there are $\binom nt\le(en/t)^t$ sets $V$ of size $t$ (for $t=0$ there is one). With $(2r_n)^m=a/n$, $k\le j$ and $t\le2j$,
\[
\binom nt N_{t,k}(2r_n)^{2mj}\le(2e)^ta^{2j}n^{t-2j}t^{j-t}=(2e)^ta^{2j}n^{-j}\Big(\frac nt\Big)^k\le(2e)^ta^{2j}t^{-j}\le\Big(\frac{4e^2a^2}j\Big)^j,
\]
using $(n/t)^k\le(n/t)^j$ and $j\le t$. Hence, for fixed $j$ and $t$, all sets $V$ of size $t$ together contribute at most $\big(4e^2a^2/j\big)^jZ_{n-j}(r_n)^2$. For each $j$ there are at most $n+1$ values of $t$, and $0\le j\le n$. Summing over $t$ and then over $j$ gives
\[
\sum_g\Pr(G_n=g)^2\le(n+1)\sum_{j=0}^n\Big(\frac{4e^2a^2}j\Big)^jZ_{n-j}(r_n)^2.
\]
For $j=0$ the only graph is the empty graph, whose contribution is $Z_n(r_n)^2$, so the factor $(\cdot)^0$ is read as $1$.
\end{proof}

\begin{lemma}[Two lower bounds for $Z_n$]\label{lem:zlower}
Let $Z_n(\rho)$ be the probability that $n$ independent uniform points on $\T^m$ are pairwise at $\ell_\infty$ distance greater than $\rho$. Then
\begin{enumerate}[label=(\alph*)]
\item 
\[
Z_n(\rho)\ge\prod_{k=1}^n\big(1-(k-1)(2\rho)^m\big)_+;
\]

\item if $a\eqdef1/\lceil n^{1/m}\rceil>\rho$, then
\[
Z_n(\rho)\ge n!\,(a-\rho)^{mn}.
\]
\end{enumerate}
\end{lemma}

\begin{proof}
(a) Add the points one at a time. Let $E_k$ be the event that $X_1,\dots,X_k$ are pairwise at distance greater than $\rho$. Then
\[
Z_n(\rho)=\Pr(E_n)=\prod_{k=1}^n\Pr(E_k\mid E_{k-1}),
\]
where $E_0$ is the sure event, that is, the whole probability space, so that $\Pr(E_1\mid E_0)=\Pr(E_1)=1$. Given that the first $k-1$ points are pairwise more than $\rho$ apart, that is, given $E_{k-1}$, the $k$-th point is uniform and independent of them, and it must avoid the cubes $B(X_i,\rho)$, $i<k$, each of volume $(2\rho)^m$. These cubes have total volume at most $(k-1)(2\rho)^m$, so the conditional probability is at least $(1-(k-1)(2\rho)^m)_+$. Multiplying over $k$ gives (a).

(b) Let $L=\lceil n^{1/m}\rceil$, so $a=1/L$, and split $\T^m$ into $M=L^m\ge n$ cells of side $a$. In each cell take the half-open sub-cube of side $a-\rho$ at the lower corner. Suppose each point lies in the sub-cube of its own cell, with distinct points in distinct cells. Two such points differ in the index of their cell in some coordinate, and in that coordinate their positions are more than $\rho$ apart along the circle in both directions, because each sub-cube leaves a gap of length $\rho$ to the next cell. So they are more than $\rho$ apart in $d$. Point $1$ can be assigned to any of the $M$ cells, point $2$ to any of the remaining $M-1$ cells, and so on, so there are
\[
M(M-1)\cdots(M-n+1)=\frac{M!}{(M-n)!}=n!\binom Mn\ge n!
\]
ways to assign the $n$ points to distinct cells, because $M\ge n$. Each assignment has probability $(a-\rho)^{mn}$. This gives (b).
\end{proof}

The following lattice bound gives an upper bound on $Z_K(r_n)$, the probability that $K$ independent uniform points are pairwise at distance greater than $r_n$. It is needed for the lower bounds on the R\'enyi entropies in the critical regime (Theorem~\ref{thm:renyi-critical}), where the packing fraction $nr_n^m$ tends to $1$. The lattice bound may be of independent interest. It is a statement about systems of hard cubes and does not involve graphs: it bounds the probability that $K$ cubes of side $r_n$ placed at random do not overlap, for finite $K$ and packing fractions that may approach $1$. The classical results on close-packed hard cubes concern infinite systems \cite{Hoover65}.

\begin{lemma}[Lattice bound]\label{lem:grid}
Let $0<r_n\le1/3$, $K\ge1$ and $L=\lceil1/r_n\rceil$, and let $Z_K(r_n)$ be as in Lemma~\ref{lem:collide}. Then $Z_K(r_n)=0$ if $K>L^m$, and otherwise
\[
Z_K(r_n)\le\Big(\frac{e\,(L^m-K)}K\Big)^{mK}.
\]
\end{lemma}

\begin{proof}
(i) \emph{Cells and offsets.} Split $\T^1$ into the $L$ arcs $[t/L,(t+1)/L)$, $t=0,1,\dots,L-1$, and $\T^m$ into the $L^m$ product cells. For $x\in\T^m$ let $v(x)=(t_1,\dots,t_m)\in\Lambda\eqdef\{0,1,\dots,L-1\}^m$ be the index of the cell containing $x$, that is, $x_l\in[t_l/L,(t_l+1)/L)$ for every $l$, and let $\xi(x)=x-v(x)/L\in[0,1/L)^m$ be the offset of $x$ in its cell. If $x$ is uniform on $\T^m$, then $v(x)$ is uniform on $\Lambda$, and, given $v(x)$, the offset $\xi(x)$ is uniform on $[0,1/L)^m$.

(ii) \emph{Distinct cells and ordered offsets.} Let $x_1,\dots,x_K$ be pairwise at distance greater than $r_n$. If $v(x_i)=v(x_j)$ for some $i\ne j$, then $x_i$ and $x_j$ lie in the same cell, so they differ by less than $1/L\le r_n$ in every coordinate, and hence $d(x_i,x_j)<r_n$, a contradiction. Hence the sites $v(x_i)$ are distinct elements of $\Lambda$, and $K\le L^m$. Suppose now that $v(x_k)=v(x_i)+e_l$ for some coordinate $l$, where $e_l$ is the $l$-th unit vector. In every coordinate $l'\ne l$, the points $x_i$ and $x_k$ lie in the same arc of length $1/L$, so their circular distance in that coordinate is less than $1/L\le r_n$. Since $d(x_k,x_i)>r_n$, the circular distance in coordinate $l$ must be greater than $r_n$. Let $\delta$ be the circular difference $x_k^{(l)}-x_i^{(l)}$, taken modulo $1$ in the positive direction. Then
\[
\delta=\frac1L+\xi^{(l)}(x_k)-\xi^{(l)}(x_i)\in\Big(0,\frac2L\Big),
\]
and the circular distance in coordinate $l$ is $\min(\delta,1-\delta)$. Since $2/L\le2r_n\le1-r_n$, we have $1-\delta>r_n$, so this circular distance exceeds $r_n$ if and only if $\delta>r_n$. Therefore $\delta>r_n\ge1/L$, that is,
\[
v(x_k)=v(x_i)+e_l\quad\Longrightarrow\quad\xi^{(l)}(x_k)\ge\xi^{(l)}(x_i).
\]

(iii) \emph{Conditioning on the cells; the ordering events.} Let $\mathcal E$ be the event that the points are pairwise more than $r_n$ apart. By (ii), on $\mathcal E$ the cells $v(x_1),\dots,v(x_K)$ are distinct. Fix $K$ distinct cells $R_1,\dots,R_K\in\Lambda$, let $S=\{R_1,\dots,R_K\}$, and let $A_R=\{v(x_i)=R_i\text{ for all }i\le K\}$. By (i),
\[
\Pr(A_R)=L^{-mK},
\]
and, given $A_R$, the offsets $\xi^{(l)}(x_i)$, for $i\le K$ and $l\le m$, are independent and uniform on $[0,1/L)$. Here we condition only on the cells of the points, not on $\mathcal E$. For $l=1,\dots,m$ let $B_l$ be the event that $\xi^{(l)}(x_k)\ge\xi^{(l)}(x_i)$ whenever $v(x_k)=v(x_i)+e_l$. By (ii),
\[
\mathcal E\cap A_R\subseteq A_R\cap B_1\cap\dots\cap B_m,\qquad\text{hence}\qquad\Pr(\mathcal E\mid A_R)\le\Pr(B_1\cap\dots\cap B_m\mid A_R).
\]
We bound the right side; given $A_R$, the events $B_l$ are events about the independent offsets.

(iv) \emph{Lines and runs in one direction.} We describe the direction $l=1$, in which only the first coordinate of the cell index $v(x)$ changes along a line; the other directions are identical after relabeling the coordinates. For fixed $t_2,\dots,t_m$, the cells
\[
(0,t_2,\dots,t_m),(1,t_2,\dots,t_m),\dots,(L-1,t_2,\dots,t_m)
\]
form a \emph{line}. There are $L^{m-1}$ choices of $t_2,\dots,t_m$, hence $L^{m-1}$ lines; they are disjoint, and together they contain $L^{m-1}\cdot L=L^m=|\Lambda|$ cells. Since the circle wraps around, $(L-1,t_2,\dots,t_m)$ is followed by $(0,t_2,\dots,t_m)$, so each line is a cycle. Call a cell \emph{occupied} if it belongs to $S$, that is, if it contains one of the points. Suppose all $L$ cells of a line are occupied, and let $y_t$ be the point in the cell $(t,t_2,\dots,t_m)$, $t=0,1,\dots,L-1$, and put $y_L=y_0$. Then $v(y_{t+1})=v(y_t)+e_1$ for $t=0,1,\dots,L-1$, where the first coordinate of $v(y_t)+e_1$ is read modulo $L$, so $B_1$ forces
\[
\xi^{(1)}(y_0)\le\xi^{(1)}(y_1)\le\dots\le\xi^{(1)}(y_{L-1})\le\xi^{(1)}(y_0).
\]
Hence these offsets are all equal, and $\Pr(B_1\mid A_R)=0$. Otherwise, no line is fully occupied, and we call a \emph{run} any maximal block of consecutive occupied cells on a line. Let $J$ be the total number of runs in direction $1$, counted over all $L^{m-1}$ lines, and let $s_1,\dots,s_J$ be their lengths. For example, a line whose occupied cells are $0,1,2$ and $5,6$ contributes two runs, of lengths $3$ and $2$. Then
\[
\sum_{j=1}^Js_j=K,\qquad J\le N\eqdef L^m-K,
\]
because every run is immediately followed, in direction $1$, by an empty cell, different runs are followed by different empty cells, and the number of empty cells is $|\Lambda|-|S|=L^m-K$.

The event $B_1$ says exactly that, along every run $c,c+e_1,\dots,c+(s_j-1)e_1$, the offsets $\xi_1,\dots,\xi_{s_j}$ in direction $1$ satisfy $\xi_1\le\xi_2\le\dots\le\xi_{s_j}$. Given $A_R$, these offsets are independent and uniform on $[0,1/L)$, so all $s_j!$ orderings are equally likely and this has probability $1/s_j!$; different runs involve different offsets. Using $s!\ge(s/e)^s$ and Jensen's inequality for the convex function $s\mapsto s\ln s$, namely $\sum_js_j\ln s_j\ge K\ln(K/J)$, we get
\begin{align*}
\Pr(B_1\mid A_R)&=\prod_{j=1}^J\frac1{s_j!}\le\prod_{j=1}^J\Big(\frac e{s_j}\Big)^{s_j}=e^K\exp\Big(-\sum_{j=1}^Js_j\ln s_j\Big)\\
&\le\Big(\frac{eJ}K\Big)^K\le\Big(\frac{eN}K\Big)^K.
\end{align*}

(v) \emph{All directions and conclusion.} The same bound holds for $\Pr(B_l\mid A_R)$ in each direction $l=1,\dots,m$, and the events $B_1,\dots,B_m$ involve different, independent offsets $\xi^{(1)},\dots,\xi^{(m)}$, so, for every $K$-tuple $R=(R_1,\dots,R_K)$ of distinct cells,
\[
\Pr(\mathcal E\mid A_R)\le\Pr(B_1\cap\dots\cap B_m\mid A_R)=\prod_{l=1}^m\Pr(B_l\mid A_R)\le\Big(\frac{eN}K\Big)^{mK}.
\]
By (ii), $\mathcal E$ is the disjoint union, over $K$-tuples $R$ of distinct cells, of the events $\mathcal E\cap A_R$. There are at most $L^{mK}$ such tuples, and $\Pr(A_R)=L^{-mK}$. Hence
\begin{align*}
Z_K(r_n)=\Pr(\mathcal E)&=\sum_{R}L^{-mK}\Pr\big(\mathcal E\mid A_R\big)\\
&\le L^{mK}\cdot L^{-mK}\Big(\frac{eN}K\Big)^{mK}=\Big(\frac{eN}K\Big)^{mK},
\end{align*}
which is the claim.
\end{proof}

\begin{lemma}[A hard-cube gas plus clusters]\label{lem:gasclusters}
Let $\lambda_n=nr_n^m$, and let $\eta,\alpha\in(0,1/4]$ satisfy
\[
(1-\eta)(1-\alpha)\le\lambda_n,\qquad 4r_n\le\alpha,\qquad (2m+8)\,r_n\le\eta.
\]
Then
\[
H_2(G_n)\le2n\Big(3+m\log_2\frac{4m}\eta\Big)+D\Big(\log_2 n+2m\log_24+2\log_2\frac1\alpha\Big),
\]
where
\[
D\eqdef\frac{(\lambda_n-1+\eta+\alpha)\,n}{\lambda_n}+1,
\]
and
\[
H_\infty(G_n)\le n\Big(3+m\log_2\frac{4m}\eta\Big)+D\,(\log_2 n+1).
\]
\end{lemma}

\begin{proof}
Let 
\[
N=\Big\lfloor\frac{(1-\eta)(1-\alpha)n}{\lambda_n}\Big\rfloor\le n,
\]
$S=[N]$ and $R=[n]\setminus S$, so that
\[
n-N\le\frac{(\lambda_n-1+\eta+\alpha)n}{\lambda_n}+1.
\]
Write $x=(x_1,x')$ and split the torus along the first coordinate into the slabs
\[
\Theta_{\mathrm{cl}}=[0,\alpha)\times\T^{m-1},\qquad \Theta_{\mathrm g}=[\alpha+r_n,\,1-r_n)\times\T^{m-1}.
\]
Every point of $\Theta_{\mathrm g}$ is at distance at least $r_n$ from every point of $\Theta_{\mathrm{cl}}$.
\begin{itemize}
\item \emph{Clusters in $\Theta_{\mathrm{cl}}$.} In the first coordinate take the arcs $[2ir_n,2ir_n+r_n)$, $0\le i<\lfloor\alpha/(2r_n)\rfloor$, and in each other coordinate the $k=\lfloor1/(2r_n)\rfloor$ arcs $[i/k,i/k+r_n)$ of Lemma~\ref{lem:packed}. The products of one arc per coordinate give
\[
K'=\Big\lfloor\frac\alpha{2r_n}\Big\rfloor\Big\lfloor\frac1{2r_n}\Big\rfloor^{m-1}\le(2r_n)^{-m}
\]
boxes of side $r_n$, separated by gaps of at least $r_n$, with total volume
\[
\nu=K'r_n^m\ge\Big(\frac\alpha2-r_n\Big)\Big(\frac12-r_n\Big)^{m-1}\ge\alpha4^{-m}.
\]
Indeed, $\lfloor x\rfloor\ge x-1$ gives
\[
K'\ge\big(\frac\alpha{2r_n}-1\big)\big(\frac1{2r_n}-1\big)^{m-1},
\]
where both factors are positive since $\alpha\ge4r_n$ and $r_n<1/2$, and multiplying by $r_n^m$ gives the first inequality. For the second, $r_n\le\alpha/4$ gives $\frac\alpha2-r_n\ge\frac\alpha4$, and $r_n\le\alpha/4\le1/16$ gives $\frac12-r_n\ge\frac14$.

\item \emph{Gas in $\Theta_{\mathrm g}$.} Cut $\Theta_{\mathrm g}$ into cubic cells of side $a=r_n(1+\eta/(4m))$, aligned with the axes, and discard the incomplete cells. We first record three inequalities. Since $\alpha\le1/4$, $3a\le4a(1-\alpha)$. Since $(1+x)^m\le e^{mx}$, $a^m\le r_n^me^{\eta/4}$. Since $\eta\le1/4$ and $m\ge1$, we have $\frac\eta{4m}\le\frac1{16}$ and hence $a\le\frac{17}{16}r_n$. Together with $(2m+8)r_n\le\eta$ this gives
\[
(m+3)a\le\frac{17}{16}(m+3)r_n\le\big(\frac32m+6\big)r_n=\frac34(2m+8)r_n\le\frac34\eta.
\]
In the first coordinate $\Theta_{\mathrm g}$ has length $1-\alpha-2r_n$, and in each other coordinate it has length $1$, so, using $\lfloor x\rfloor\ge x-1$, there are at least
\begin{align*}
\Big(\frac{1-\alpha-2r_n}a-1\Big)\Big(\frac1a-1\Big)^{m-1}&\ge(1-\alpha)\big(1-(m+3)a\big)e^{-\frac\eta4}r_n^{-m}\\
&\ge(1-\eta)(1-\alpha)r_n^{-m}\ge N
\end{align*}
cells. For the first inequality, write the product as $(1-\alpha-2r_n-a)(1-a)^{m-1}a^{-m}$. We have $a^{-m}\ge e^{-\eta/4}r_n^{-m}$ and, by Bernoulli's inequality, $(1-a)^{m-1}\ge1-(m-1)a>0$. Since $2r_n+a\le3a\le4a(1-\alpha)$,
\begin{align*}
(1-\alpha-2r_n-a)\big(1-(m-1)a\big)&\ge(1-\alpha)\big(1-(m-1)a\big)-(2r_n+a)\\
&\ge(1-\alpha)\big(1-(m+3)a\big).
\end{align*}
For the second inequality, $(m+3)a\le\frac34\eta$ and $e^{-\eta/4}\ge1-\frac\eta4$ give
\[
(1-(m+3)a)e^{-\frac\eta4}\ge(1-\frac34\eta)(1-\frac\eta4)\ge1-\eta.
\]
The last inequality holds because $r_n^m=\lambda_n/n$ gives
\[
N\le(1-\eta)(1-\alpha)\frac n{\lambda_n}=(1-\eta)(1-\alpha)r_n^{-m}.
\]
Place each point of $S$ in its own cell, in the sub-cube of side $a-r_n=\eta r_n/(4m)$ at the lower corner of the cell. Two points in different cells are then more than $r_n$ apart in a coordinate in which their cells differ. This event has probability
\[
P\ge N!\,(a-r_n)^{mN}.
\]
Since $a-r_n=\eta r_n/(4m)$, $r_n^m=\lambda_n/n$ and $N!\ge(N/e)^N$, we have
\[
-\log_2P\le N\Big(\log_2e+m\log_2\frac{4m}\eta+\log_2\frac n{\lambda_nN}\Big).
\]
Since $(1-\eta)(1-\alpha)\ge\frac9{16}$ and $n/\lambda_n=r_n^{-m}\ge16$ (because $r_n\le\alpha/4\le1/16$),
\[
N\ge\frac9{16}\cdot\frac n{\lambda_n}-1\ge\frac n{2\lambda_n},
\]
so the last logarithm is at most $1$, and hence
\[
-\log_2 P\le N\big(\log_2 e+1+m\log_2\frac{4m}\eta\big)\le N\big(3+m\log_2\frac{4m}\eta\big).
\]

\end{itemize}
On the event that $S$ is placed in this way and every point of $R$ lies in one of the $K'$ boxes of $\Theta_{\mathrm{cl}}$ constructed above, which has probability at least $P\nu^{n-N}$, the graph almost surely has $S$ isolated and $R$ partitioned into cliques indexed by the boxes. The graph is determined by the assignment of the $n-N$ vertices of $R$ to the $K'$ boxes, since two vertices of $R$ are adjacent if and only if they lie in the same box. So these graphs form a family $\mathcal F$ with $|\mathcal F|\le K'^{\,n-N}$. Lemma~\ref{lem:cs} gives
\[
H_2(G_n)\le2\log_2\frac1P+(n-N)\big(2\log_2\frac1\nu+\log_2 K'\big).
\]
Since $K'\le(2r_n)^{-m}=n/(2^m\lambda_n)\le n$, because $\lambda_n\ge(1-\eta)(1-\alpha)\ge\frac9{16}$ and $m\ge1$, and $N\le n$, the bound on $H_2$ follows.

For $H_\infty$, use instead the single box $[0,r_n)^m\subseteq\Theta_{\mathrm{cl}}$. On the event that $S$ is placed as above and every point of $R$ lies in this box, which has probability at least $P\,r_n^{m(n-N)}$, the graph has $S$ isolated and $R$ a clique. Hence
\[
\max_gp(g)\ge P\,r_n^{m(n-N)}
\]
and
\[
H_\infty(G_n)\le\log_2\frac1P+m(n-N)\log_2\frac1{r_n}.
\]
Since $r_n^{-m}=n/\lambda_n\le2n$, this gives
\[
H_\infty(G_n)\le\log_2\frac1P+(n-N)(\log_2 n+1).
\]

\end{proof}

\subsection{Proofs for the R\'enyi entropies}\label{sec:proofs-renyi}

The upper bounds on $H_2(G_n)$ apply the Cauchy--Schwarz inequality to families of graphs that are disjoint unions of cliques (Lemma~\ref{lem:packed}), and the lower bounds on $H_\infty(G_n)$ use a cover of every realizable graph by at most $\lceil1/r_n\rceil^m$ cliques (Lemma~\ref{lem:cover}). Near the critical point $nr_n^m=1$, the lower bounds rest instead on a lattice bound for packings of hard cubes (Lemma~\ref{lem:grid}). At a fixed radius, Sanov's theorem reduces the collision entropy to the extremal problem that defines $\gamma_{m,r}$ (Lemma~\ref{lem:collfixed}). By~\eqref{eq:renyi-order}, every bound on one of the two entropies also gives a bound on the other, up to a factor of~$2$. In the thermodynamic regime with $\lambda<1$, both the min-entropy and the collision entropy are governed by the probability that $G_n$ has no edges. The vertices then form a gas of non-overlapping cubes, and the constant $\tau_{m,\lambda}$ of Proposition~\ref{lem:hardcube} gives the exponential rate of this probability.

\begin{proof}[Proof of Theorem~\ref{thm:renyi-fixed}]
\emph{Upper bound for $H_\infty$.} If, for every coordinate $l$, the $l$-th coordinates of all $n$ points lie in an arc of length $r$, then every pair of points is at distance at most $r$ and the graph is complete. For one coordinate, the probability that $n$ uniform points lie in a common arc of length $r$ is $nr^{n-1}$ (the one-dimensional step in the proof of Lemma~\ref{lem:cover}, which holds for every arc length $a\le1/2$). By independence of the coordinates,
\[
\Pr(G_n=K_n)\ge(nr^{n-1})^m.
\]
Hence
\[
H_\infty(G_n)\le-\log_2\Pr(G_n=K_n)\le m(n-1)\log_2\frac1r-m\log_2 n.
\]

\emph{Lower bound for $H_\infty$, $r<1/3$.} By Lemma~\ref{lem:cover}, for every graph $g$,
\[
\log_2\frac1{\Pr(G_n=g)}\ge m(n-N_r)\log_2\frac1r-mN_r\log_2\frac{en}{N_r},
\]
where $N_r$ does not depend on $n$. Hence
\[
H_\infty(G_n)=\min_g\log_2\frac1{\Pr(G_n=g)}\ge mn\log_2\frac1r-O(\log_2n),
\]
since $N_r\log_2(en/N_r)=O(\log_2n)$.

\emph{Lower bound for $H_\infty$, $1/3\le r<1/2$.} Partition $\T^m$ into $3^m$ cubes of side $1/3\le r$. As in the covering step of Lemma~\ref{lem:cover}, every graph $g$ with $\Pr(G_n=g)>0$ has a partition of $[n]$ into at most $3^m$ cliques $C_1,\dots,C_N$ with
\[
\Pr(G_n=g)\le\prod_jP_1(|C_j|)^m,
\]
where $P_1(k)$ is the probability from Lemma~\ref{lem:sanov}. Fix $\varepsilon>0$. By Lemma~\ref{lem:sanov} there is $k_\varepsilon$ with
\[
\log_2\frac1{P_1(k)}\ge k\big(\log_2\frac1r-\varepsilon\big)
\]
for all $k\ge k_\varepsilon$. For $k<k_\varepsilon$ we have
\[
\log_2\frac1{P_1(k)}\ge0\ge k\big(\log_2\frac1r-\varepsilon\big)-k_\varepsilon\log_2\frac1r.
\]
So for every $k\ge1$,
\[
\log_2\frac1{P_1(k)}\ge k\big(\log_2\frac1r-\varepsilon\big)-k_\varepsilon\log_2\frac1r.
\]
Summing over the at most $3^m$ parts, with $\sum_j|C_j|=n$,
\[
\log_2\frac1{\Pr(G_n=g)}\ge mn\Big(\log_2\frac1r-\varepsilon\Big)-3^mm\,k_\varepsilon\log_2\frac1r .
\]
Therefore
\[
\liminf_n\frac1{mn}H_\infty(G_n)\ge\log_2\frac1r-\varepsilon
\]
for every $\varepsilon>0$; with the upper bound this gives
\[
H_\infty(G_n)=mn\log_2\frac1r-o(n).
\]

\emph{Collision entropy.} By Lemma~\ref{lem:collfixed}, $H_2(G_n)=n\log_2\frac1{\gamma_{m,r}}+o(n)$, with $\gamma_{m,r}$ as in~\eqref{eq:gamma}, and Lemma~\ref{lem:translation} gives
\[
\log_2\frac1{\gamma_{m,r}}\le m\log_2\frac1{qr^2+(1-(2q+1)r)_+^2}.
\]
Moreover, since $H_\infty(G_n)\le H_2(G_n)$ by~\eqref{eq:renyi-order}, necessarily $\log_2(1/\gamma_{m,r})\ge m\log_2(1/r)$.

\end{proof}

\begin{proof}[Proof of Theorem~\ref{thm:renyi-dense}]
\emph{Upper bound.} Apply Lemma~\ref{lem:packed} with $k=\lfloor1/(2r_n)\rfloor$, which is at least $1$ for $r_n<1/2$ and satisfies $kr_n\le1/2<1$. Since $k\le1/(2r_n)$, we have $1/k-r_n\ge2r_n-r_n=r_n$, so $s=\min\{r_n,1/k-r_n\}=r_n$. Therefore
\[
H_2(G_n)\le mn\big(2\log_2\frac1{r_n}-\log_2k\big).
\]
Since $k\ge1/(2r_n)-1=(1-2r_n)/(2r_n)$,
\begin{align*}
2\log_2\frac1{r_n}-\log_2k&\le2\log_2\frac1{r_n}-\log_2\frac{1-2r_n}{2r_n}\\
&=\log_2\frac1{r_n}+\log_2\frac2{1-2r_n},
\end{align*}
which is the claimed upper bound.

\emph{Lower bound.} We use Lemma~\ref{lem:cover}, whose hypothesis $N_{r_n}\le n$ holds for large $n$ by the next estimate. Since $\lceil1/r_n\rceil\le1/r_n+1$,
\[
N_{r_n}\le\Big(\frac1{r_n}+1\Big)^m=r_n^{-m}(1+r_n)^m=r_n^{-m}(1+o(1)),
\]
and $nr_n^m\to\infty$ gives $x\eqdef n/N_{r_n}\to\infty$ and, in particular, $N_{r_n}=o(n)$. For every graph $g$, Lemma~\ref{lem:cover} yields
\[
\log_2\frac1{\Pr(G_n=g)}\ge mn\log_2\frac1{r_n}-mN_{r_n}\log_2\frac1{r_n}-mN_{r_n}\log_2\frac{en}{N_{r_n}}.
\]
The error terms, divided by the main term $mn\log_2\frac1{r_n}$, are $N_{r_n}/n=1/x\to0$ and
\[
\frac{N_{r_n}\log_2\frac{en}{N_{r_n}}}{n\log_2\frac1{r_n}}=\frac{\log_2(ex)}{x\log_2\frac1{r_n}}\to0,
\]
since $\log_2(ex)/x\to0$ as $x\to\infty$ and $\log_2\frac1{r_n}\ge1$. Hence
\[
H_\infty(G_n)\ge mn\log_2\frac1{r_n}\,(1-o(1)),
\]
and $H_2\ge H_\infty$. Hence
\[
H_2(G_n)\ge H_\infty(G_n)\ge mn\log_2\frac1{r_n}(1-o(1)),
\]
which together with the upper bound proves the theorem.
\end{proof}

\begin{proposition}[Hard-cube constant]\label{lem:hardcube}
Let $0<\lambda<1$ and $Z_n(\rho)$ be as in Section~\ref{sec:regimes}. For every sequence $\rho_n$ with $n\rho_n^m\to\lambda$, the limit $\tau_{m,\lambda}$ in~\eqref{eq:tau} exists, is finite and positive, and depends only on $m$ and $\lambda$. More generally, $-\frac1{N_n}\log_2 Z_{N_n}(\rho_n)\to\tau_{m,\lambda}$ for all integers $N_n\to\infty$ and radii $\rho_n$ with $N_n\rho_n^m\to\lambda$. The function $\lambda\mapsto\tau_{m,\lambda}$ is nondecreasing and continuous on $(0,1)$.
\end{proposition}

\begin{proof}[Proof of Proposition~\ref{lem:hardcube}]
The cubes of side $\rho$ centered at the points are disjoint exactly when the points are pairwise at distance greater than $\rho$, so $-\ln Z_n$ is the excess free energy of $n$ hard parallel cubes at packing fraction $n\rho^m$. We prove existence and continuity by splitting the torus into small cells; the argument is self-contained.

\medskip\noindent\emph{Notation and two monotonicity facts.} Put $F_n(\rho)=-\ln Z_n(\rho)\in[0,\infty]$, and, for $t\in(0,1)$ (a variable, not the limit $\lambda$ of the statement),
\[
\phi_n(t)=\frac{F_n\Big(\Big(\frac tn\Big)^{\frac1m}\Big)}{n}+\ln t,\qquad\text{so that}\qquad\phi_n(n\rho^m)=\frac{F_n(\rho)}{n}+\ln(n\rho^m).
\]
Since $Z_n(\rho)$ is nonincreasing in $\rho$, the function $\phi_n$ is nondecreasing, and so is $t\mapsto\phi_n(t)-\ln t=F_n\big((t/n)^{1/m}\big)/n$. Let $n'\ge n$ be any integer. Since the first $n$ of $n'$ independent uniform points are $n$ independent uniform points, $Z_{n'}(\rho)\le Z_n(\rho)$, that is, $F_n(\rho)\le F_{n'}(\rho)$. Taking $\rho=(t/n)^{1/m}=(t'/n')^{1/m}$ with $t'=t n'/n$, we get
\[
\frac{F_n(\rho)}{n}\le\frac{F_{n'}(\rho)}{n}=\frac{n'}{n}\cdot\frac{F_{n'}(\rho)}{n'}=\frac{n'}{n}\big(\phi_{n'}(t')-\ln t'\big),
\]
because $\phi_{n'}(t')=F_{n'}(\rho)/n'+\ln t'$. Adding $\ln t$ to both sides and using $\phi_n(t)=F_n(\rho)/n+\ln t$ gives
\begin{equation}\label{eq:hc-T}
\phi_n(t)\le\frac{n'}{n}\Big(\phi_{n'}\big(\tfrac{n'}{n}t\big)-\ln\big(\tfrac{n'}{n}t\big)\Big)+\ln t\qquad(n'\ge n).
\end{equation}

\medskip\noindent\emph{Step 1: a cell inequality.} Let $k\ge2$, $K=k^m$, $0<\rho<1/k$, $s=1/k-\rho$ and $\rho'=\rho/s=k\rho/(1-k\rho)$. Let $n_1,\dots,n_K\ge0$ be integers with $n=\sum_in_i\ge1$ and $b=\max_in_i$. We claim that
\begin{equation}\label{eq:hc-cells}
\phi_n(n\rho^m)\le\sum_{i:\,n_i\ge1}\frac{n_i}{n}\,\phi_{n_i}\big(n_i\rho'^m\big)+\frac{K\,(1+\frac12\ln b)}{n}.
\end{equation}
Split $\T^m$ into the $K$ cells $i/k+[0,1/k)^m$, $i\in\{0,\dots,k-1\}^m$, and let $S_i$ be the sub-cube of side $s$ at the lower corner of the $i$-th cell. Two points in different sub-cubes are at distance more than $\rho$. Two points of the same $S_i$ differ by less than $s<1/2$ in every coordinate, so their toroidal distance is their Euclidean $\ell_\infty$ distance. The map $x\mapsto(x-c_i)/s$, where $c_i$ is the corner of $S_i$, maps $S_i$ onto $[0,1)^m$, preserves the uniform distribution, and multiplies Euclidean distances by $1/s$. Hence $n_i$ independent uniform points of $S_i$ are pairwise more than $\rho$ apart if and only if their images, which are $n_i$ independent uniform points of $[0,1)^m$, are pairwise more than $\rho/s=\rho'$ apart in the Euclidean $\ell_\infty$ distance. This has probability $f_{n_i}$, where $f_j$ is the probability that $j$ independent uniform points of $[0,1)^m$ are pairwise at Euclidean $\ell_\infty$ distance more than $\rho'$. Moreover $f_j\ge Z_j(\rho')$, because the toroidal distance is at most the Euclidean one.

Let $E$ be the event that, for every $i$, exactly $n_i$ of the $n$ points lie in $S_i$ and these $n_i$ points are pairwise more than $\rho$ apart. Since $n_1+\dots+n_K=n$, every point then lies in one of the sub-cubes. By the above, on $E$ all $n$ points are pairwise more than $\rho$ apart, so $Z_n(\rho)\ge\Pr(E)$. There are $n!/\prod_in_i!$ ways to decide which labels go to which sub-cube, they give disjoint events, and each has probability $\prod_is^{mn_i}f_{n_i}$. Hence
\[
\Pr(E)=\frac{n!}{\prod_in_i!}\prod_is^{mn_i}f_{n_i},
\]
and, since $f_{n_i}\ge Z_{n_i}(\rho')$ and $\prod_is^{mn_i}=s^{mn}$, we get
\[
Z_n(\rho)\ge\frac{n!}{\prod_in_i!}\,s^{mn}\prod_iZ_{n_i}(\rho').
\]
Taking $-\ln$ of both sides gives
\[
F_n(\rho)\le-\ln n!+\sum_i\ln n_i!-mn\ln s+\sum_iF_{n_i}(\rho'),
\]
where $F_j=-\ln Z_j$. A cell with $n_i=0$ contributes nothing, since $0!=1$ and $Z_0=1$, so all sums may be restricted to the cells with $n_i\ge1$. We use the bounds
\[
x\ln x-x\le\ln x!\le x\ln x-x+1+\frac12\ln x
\]
for integers $x\ge1$. The lower bound for $x=n$ gives $-\ln n!\le-n\ln n+n$. The upper bound for each $n_i\ge1$, together with $\sum_in_i=n$, at most $K$ occupied cells, and $n_i\le b$, gives
\[
\sum_{i:\,n_i\ge1}\ln n_i!\le\sum_{i:\,n_i\ge1}n_i\ln n_i-n+K\big(1+\tfrac12\ln b\big).
\]
Adding the two bounds, the terms $+n$ and $-n$ cancel, and therefore
\[
F_n(\rho)\le\sum_{i:\,n_i\ge1}\Big(F_{n_i}(\rho')+n_i\ln n_i\Big)-n\ln n-mn\ln s+K\big(1+\tfrac12\ln b\big).
\]
Divide by $n$ and add $\ln(n\rho^m)$ to both sides. Since $(n\rho^m/n)^{1/m}=\rho$, the left side becomes $F_n(\rho)/n+\ln(n\rho^m)=\phi_n(n\rho^m)$. On the right side, the terms $-\ln n$ and $+\ln n$ cancel, and $-m\ln s+m\ln\rho=m\ln(\rho/s)=m\ln\rho'$. Hence the right side equals
\[
\frac1n\sum_{i:\,n_i\ge1}\Big(F_{n_i}(\rho')+n_i\ln n_i\Big)+m\ln\rho'+\frac{K(1+\frac12\ln b)}{n}.
\]
Since $\sum_{i:\,n_i\ge1}n_i/n=1$, we have
\[
m\ln\rho'=\sum_{i:\,n_i\ge1}\frac{n_i}{n}\,m\ln\rho',
\]
and the sum becomes
\[
\sum_{i:\,n_i\ge1}\frac{n_i}{n}\Big(\frac{F_{n_i}(\rho')}{n_i}+\ln n_i+m\ln\rho'\Big)
=\sum_{i:\,n_i\ge1}\frac{n_i}{n}\Big(\frac{F_{n_i}(\rho')}{n_i}+\ln(n_i\rho'^m)\Big).
\]
Finally, $\big(n_i\rho'^m/n_i\big)^{1/m}=\rho'$, so the bracket equals $\phi_{n_i}(n_i\rho'^m)$. This is~\eqref{eq:hc-cells}.

\medskip\noindent\emph{Step 2: finiteness.} Let $k\ge2$, $n=k^m$ and $t\in(0,1)$. Put $\rho=(t/n)^{1/m}$, so that $t=n\rho^m=(k\rho)^m$, that is, $k\rho=t^{1/m}<1$, and
\[
\rho'=\frac{k\rho}{1-k\rho}=\frac{t^{\frac1m}}{1-t^{\frac1m}}.
\]
Take $n_i=1$ for all $K=n$ cells in~\eqref{eq:hc-cells}, so that $b=1$. The sum on the right has $n$ terms, each equal to $\frac1n\phi_1(\rho'^m)$, and the error term is $K(1+\frac12\ln b)/n=1$. A single point is always far from all other points, so $Z_1\equiv1$, $F_1=0$ and $\phi_1(t)=\ln t$; thus $\phi_1(\rho'^m)=m\ln\rho'$. Therefore
\[
\phi_{k^m}(t)\le m\ln\rho'+1=m\ln\frac{t^{\frac1m}}{1-t^{\frac1m}}+1\eqdef C(t).
\]
This bound covers only the $n$ of the form $k^m$. For any $n$, let $k=\lceil n^{1/m}\rceil$ and $n'=k^m\ge n$. Then $n'$ is a perfect power, so the bound above applies to it, and~\eqref{eq:hc-T} transfers it back to $n$:
\[
\phi_n(t)\le\frac{n'}{n}\Big(\phi_{n'}\big(\tfrac{n'}{n}t\big)-\ln\big(\tfrac{n'}{n}t\big)\Big)+\ln t\le\frac{n'}{n}\Big(C\big(\tfrac{n'}{n}t\big)-\ln\big(\tfrac{n'}{n}t\big)\Big)+\ln t.
\]
Here $n'/n\to1$ as $n\to\infty$, because $n\le n'<(n^{1/m}+1)^m$, so $\frac{n'}{n}t\in(0,1)$ and $k\ge2$ for large $n$. Since $C$ is continuous, the right side tends to $C(t)$, and hence
\[
\limsup_n\phi_n(t)\le C(t).
\]
Also $\phi_n(t)\ge\ln t$ because $F_n\ge0$. Put
\[
\phi^+(t)=\limsup_n\phi_n(t),\qquad \phi_-(t)=\liminf_n\phi_n(t).
\]
They are nondecreasing and take values in $[\ln t,C(t)]$ for $0<t<1$. Hence, for each $t\in(0,1)$, $\phi_n(t)$ is bounded for all large $n$ (for small $n$ it may be $+\infty$).

\medskip\noindent\emph{Step 3: $\phi^+(t)\le\phi_-(t'')$ for $0<t<t''<1$.} Let $n_0$ be large enough that $\theta_0\eqdef(t/n_0)^{1/m}$ satisfies $t(1-\theta_0)^{-m}<t''$. For $n>n_0$ let
\[
k=\Big\lceil\Big(\frac n{n_0}\Big)^{\frac1m}\Big\rceil,\qquad n'=k^mn_0\ge n,
\]
so that $n'/n\to1$ as $n\to\infty$, because $n'<(n^{1/m}+n_0^{1/m})^m$. Apply~\eqref{eq:hc-cells} to $n'$ points, with $n_i=n_0$ for all $K=k^m$ cells and $\rho=(t/n)^{1/m}$, so that $n'\rho^m=\frac{n'}{n}t$. Since $k\sim(n/n_0)^{1/m}$, we get $k\rho\to(t/n_0)^{1/m}=\theta_0<1$, so $\rho<1/k$ for large $n$. With $\rho'=k\rho/(1-k\rho)$ as in Step~1,
\[
n_0\rho'^m=n_0(k\rho)^m(1-k\rho)^{-m}\to t(1-\theta_0)^{-m}<t''.
\]
Hence $n_0\rho'^m\le t''$ for large $n$. In~\eqref{eq:hc-cells} the left side is $\phi_{n'}(n'\rho^m)=\phi_{n'}(\frac{n'}{n}t)$. On the right side the $K$ cells give $K$ equal terms $\frac{n_0}{n'}\phi_{n_0}(n_0\rho'^m)$, whose sum is $\phi_{n_0}(n_0\rho'^m)$ because $Kn_0=n'$, and the error term is $K(1+\frac12\ln n_0)/n'=(1+\frac12\ln n_0)/n_0$. Since $\phi_{n_0}$ is nondecreasing, for large $n$
\[
\phi_{n'}\big(\tfrac{n'}{n}t\big)\le\phi_{n_0}(n_0\rho'^m)+\frac{1+\frac12\ln n_0}{n_0}\le\phi_{n_0}(t'')+\frac{1+\frac12\ln n_0}{n_0}.
\]
By~\eqref{eq:hc-T} and the last display, for large $n$
\[
\phi_n(t)\le\frac{n'}{n}\Big(\phi_{n_0}(t'')+\frac{1+\frac12\ln n_0}{n_0}-\ln\big(\tfrac{n'}{n}t\big)\Big)+\ln t.
\]
As $n\to\infty$ we have $n'/n\to1$, so the right side tends to $\phi_{n_0}(t'')+(1+\frac12\ln n_0)/n_0$, and therefore
\[
\phi^+(t)\le\phi_{n_0}(t'')+\frac{1+\frac12\ln n_0}{n_0}.
\]
This holds for every $n_0$ with $t(1-\theta_0)^{-m}<t''$, that is, for all large $n_0$, because $\theta_0=(t/n_0)^{1/m}\to0$. The left side does not depend on $n_0$, and $(1+\frac12\ln n_0)/n_0\to0$. Letting $n_0\to\infty$ along a sequence with $\phi_{n_0}(t'')\to\phi_-(t'')$ gives $\phi^+(t)\le\phi_-(t'')$, which proves the claim.

\medskip\noindent\emph{Step 4: a convexity inequality.} Let
\[
0<t_1<t_*<t_3<1,\qquad \beta=\frac{t_3}{t_1},\qquad q=\frac{t_3-t_*}{t_3-t_1}\in(0,1),\qquad p=\frac{qt_1}{t_*}.
\]
Then $q+(1-q)\beta=t_*/t_1$. We show
\begin{equation}\label{eq:hc-convex}
\phi^+(t_*)\le p\,\phi^+(t_1+)+(1-p)\,\phi^+(t_3+),
\end{equation}
where
\[
\phi^+(t+)=\lim_{\varepsilon\downarrow0}\phi^+(t+\varepsilon)
\]
exists by monotonicity. For large $n$ let
\[
k=\big\lfloor n^{\frac1{2m}}\big\rfloor,\qquad K=k^m,\qquad \nu=\frac nK\to\infty,\qquad a=\Big\lceil\frac\nu{q+(1-q)\beta}\Big\rceil,\qquad b=\lceil\beta a\rceil,
\]
\[
K_a=\lfloor qK\rfloor,\qquad K_b=K-K_a,\qquad n'=K_aa+K_bb.
\]
Since $b\ge a$ and $K_b\ge(1-q)K$, we have
\[
n'=Ka+K_b(b-a)\ge K\big(qa+(1-q)b\big).
\]
Since $b\ge\beta a$ and $a\ge\nu/(q+(1-q)\beta)$,
\[
qa+(1-q)b\ge qa+(1-q)\beta a=\big(q+(1-q)\beta\big)a\ge\nu.
\]
Hence $n'\ge\nu K=n$. For the upper bound, put $\psi=q+(1-q)\beta$. Since $K_a\ge qK-1$ and $K_a+K_b=K$,
\[
n'=Kb-K_a(b-a)\le K\big(qa+(1-q)b\big)+(b-a).
\]
By the ceilings, $a<\nu/\psi+1$ and $b<\beta a+1$, so
\begin{align*}
qa+(1-q)b&<qa+(1-q)\beta a+(1-q)=\big(q+(1-q)\beta\big)a+(1-q)=\psi a+(1-q)\\
&<\nu+\psi+1-q=\nu+O(1),
\end{align*}
and $b-a\le(\beta-1)a+1=O(\nu)$. Hence
\[
n'\le K\nu+O(K)+O(\nu)=n+O(K)+O(\nu).
\]
Since
\[
K=k^m\sim n^{\frac12},\qquad \nu=\frac nK\sim n^{\frac12},
\]
this gives $n'\le n(1+O(1/\nu))$, so $n'/n\to1$. Apply~\eqref{eq:hc-cells} to $n'$ points, with the $K=k^m$ cells of Step~1 and the counts $n_i=a$ for $K_a$ of the cells and $n_i=b$ for the other $K_b$ cells. These are integers with sum $K_aa+K_bb=n'$, and their maximum is $b$. Take the radius $\rho=(t_*/n)^{1/m}$, so that $n\rho^m=t_*$ and $n'\rho^m=\frac{n'}{n}t_*$. Since
\[
(k\rho)^m=K\rho^m=\frac{Kt_*}n=\frac{t_*}\nu,
\]
we have
\[
k\rho=\Big(\frac{t_*}\nu\Big)^{\frac1m}\to0;
\]
in particular $\rho<1/k$ and $k\ge2$ for large $n$, as~\eqref{eq:hc-cells} requires. Then $\rho'=k\rho/(1-k\rho)$, and~\eqref{eq:hc-cells} reads
\[
\phi_{n'}\Big(\frac{n'}nt_*\Big)\le\frac{K_aa}{n'}\,\phi_a(a\rho'^m)+\frac{K_bb}{n'}\,\phi_b(b\rho'^m)+\frac{K(1+\frac12\ln b)}{n'}.
\]
Moreover, $\rho'$ satisfies
\[
a\rho'^m=\frac{a}{\nu}\,t_*(1-k\rho)^{-m}\to \frac{t_*}{q+(1-q)\beta}=t_1,
\]
because $k\rho\to0$ and $a/\nu\to1/(q+(1-q)\beta)$. The latter holds because, by definition, $a=\lceil\nu/(q+(1-q)\beta)\rceil$, so $a\ge\nu/(q+(1-q)\beta)$ and $a<\nu/(q+(1-q)\beta)+1$. Likewise, because $b/a\to\beta$,
\[
b\rho'^m\to\beta t_1=t_3.
\]
The weights converge. Indeed,
\[
\frac{K_aa}{n'}=\frac{K_a}{K}\cdot\frac a\nu\cdot\frac n{n'},
\]
where $K_a/K\to q$ because $qK-1<K_a\le qK$, $a/\nu\to1/(q+(1-q)\beta)$ as shown above, and $n/n'\to1$. Hence, since $q/(q+(1-q)\beta)=qt_1/t_*=p$ and $n'=K_aa+K_bb$,
\[
\frac{K_aa}{n'}\to\frac{q}{q+(1-q)\beta}=p,\qquad\frac{K_bb}{n'}=1-\frac{K_aa}{n'}\to1-p.
\] The error term satisfies
\[
\frac{K(1+\frac12\ln b)}{n'}\le\frac{1+\frac12\ln b}{\nu}\to0,
\]
because $n'\ge n=K\nu$, and $\nu=n/K\sim n^{1/2}$ and $b=O(\nu)=O(n^{1/2})$, so that $\ln b=O(\ln n)$.

Given $\varepsilon>0$, for large $n$ we have $a\rho'^m\le t_1+\varepsilon$ and $b\rho'^m\le t_3+\varepsilon$, so, by monotonicity of $\phi_a$, $\phi_a(a\rho'^m)\le\phi_a(t_1+\varepsilon)$. By the definition of $\phi^+$ as a $\limsup$, there is $N_0$ with
\[
\phi_N(t_1+\varepsilon)\le\phi^+(t_1+\varepsilon)+\varepsilon
\]
for all $N\ge N_0$, and $a\ge N_0$ for large $n$ because $a\to\infty$. The same argument applies to $\phi_b$, with $b\to\infty$ and $t_3$ in place of $t_1$. Hence
\[
\phi_a(a\rho'^m)\le\phi^+(t_1+\varepsilon)+\varepsilon,\qquad\phi_b(b\rho'^m)\le\phi^+(t_3+\varepsilon)+\varepsilon.
\]
We insert these bounds, the limits of the weights and the limit of the error term into the display for $\phi_{n'}$ above. Since the weights tend to $p$ and $1-p$, which sum to $1$, for every $\delta>0$ and large $n$,
\[
\phi_{n'}\Big(\frac{n'}nt_*\Big)\le p\,\phi^+(t_1+\varepsilon)+(1-p)\,\phi^+(t_3+\varepsilon)+\varepsilon+\delta.
\]
By~\eqref{eq:hc-T} with $t=t_*$,
\[
\phi_n(t_*)\le\frac{n'}n\Big(\phi_{n'}\Big(\frac{n'}nt_*\Big)-\ln\Big(\frac{n'}nt_*\Big)\Big)+\ln t_*.
\]
Since $n'/n\to1$, we have $\frac{n'}n\to1$ and $-\ln\big(\frac{n'}nt_*\big)+\ln t_*\to0$. Taking $\limsup_n$ on the left side, and then letting $\delta\downarrow0$, gives
\[
\phi^+(t_*)\le p\,\phi^+(t_1+\varepsilon)+(1-p)\,\phi^+(t_3+\varepsilon)+\varepsilon.
\]
Here $p$ does not depend on $\varepsilon$. Letting $\varepsilon\downarrow0$ replaces $\phi^+(t_1+\varepsilon)$ and $\phi^+(t_3+\varepsilon)$ by $\phi^+(t_1+)$ and $\phi^+(t_3+)$, and removes $\varepsilon$. This gives~\eqref{eq:hc-convex}.

\medskip\noindent\emph{Step 5: continuity and the limit.} The function $\phi^+$ is nondecreasing and bounded on compact subsets of $(0,1)$ by Step~2. Fix $t_*\in(0,1)$ and $t_3\in(t_*,1)$. Let $t_1\uparrow t_*$, so that $q\to1$ and $p\to1$. Since
\[
\phi^+(t_1+)\le\phi^+(t_*-)\eqdef\lim_{t\uparrow t_*}\phi^+(t)
\]
and $\phi^+(t_3+)\le C(t_3+\varepsilon)$ is bounded, \eqref{eq:hc-convex} gives $\phi^+(t_*)\le\phi^+(t_*-)$, so $\phi^+$ is left-continuous. For right-continuity, let $0<t_1<t_*<t_2<t_3<1$. Apply~\eqref{eq:hc-convex} with $t_2$ in place of $t_*$:
\[
\phi^+(t_2)\le p_2\,\phi^+(t_1+)+(1-p_2)\,\phi^+(t_3+),\qquad p_2=\frac{(t_3-t_2)\,t_1}{(t_3-t_1)\,t_2}.
\]
Since $t_1<t_*$ and $\phi^+$ is nondecreasing, $\phi^+(t_1+)\le\phi^+(t_*)$, and $p_2>0$, so
\[
\phi^+(t_2)\le p_2\,\phi^+(t_*)+(1-p_2)\,\phi^+(t_3+).
\]
Now let $t_2\downarrow t_*$. The left side tends to $\phi^+(t_*+)$, and $p_2\to p_*$, where
\[
p_*=\frac{(t_3-t_*)\,t_1}{(t_3-t_1)\,t_*}.
\]
Hence
\[
\phi^+(t_*+)\le p_*\,\phi^+(t_*)+(1-p_*)\,\phi^+(t_3+).
\]
Finally let $t_1\uparrow t_*$. Then $p_*\to1$, and $\phi^+(t_3+)$ is finite and does not depend on $t_1$, so $(1-p_*)\,\phi^+(t_3+)\to0$. Therefore
\[
\phi^+(t_*+)\le\phi^+(t_*).
\]
The reverse inequality holds because $\phi^+$ is nondecreasing, so
\[
\phi^+(t_*+)=\phi^+(t_*).
\]
Together with the left-continuity shown above, $\phi^+$ is continuous on $(0,1)$. By Step~3, $\phi^+(t_1)\le\phi_-(t)$ for all $t_1<t$. The right side does not depend on $t_1$, and $\phi^+(t_1)\to\phi^+(t)$ as $t_1\uparrow t$ by left-continuity, so $\phi^+(t)\le\phi_-(t)$. Since $\phi_-(t)\le\phi^+(t)$ by definition, $\phi_-(t)=\phi^+(t)$, and this common value is finite by Step~2. Hence $\phi_n(t)$ converges to the finite limit $\phi(t)\eqdef\phi^+(t)=\phi_-(t)$. The function $\phi=\phi^+$ is continuous by the above and nondecreasing by Step~2.

Finally, let $n\rho_n^m\to\lambda\in(0,1)$ and fix $\varepsilon>0$ with $\lambda\pm\varepsilon\in(0,1)$. For large $n$,
\[
\Big(\frac{\lambda-\varepsilon}n\Big)^{\frac1m}\le\rho_n\le\Big(\frac{\lambda+\varepsilon}n\Big)^{\frac1m},
\]
and since $Z_n$ is nonincreasing in $\rho$, the function $\rho\mapsto-\frac1n\ln Z_n(\rho)$ is nondecreasing. Applying it to these three radii gives
\[
\frac{F_n\Big(\Big(\frac{\lambda-\varepsilon}n\Big)^{\frac1m}\Big)}n\le-\frac{\ln Z_n(\rho_n)}n\le\frac{F_n\Big(\Big(\frac{\lambda+\varepsilon}n\Big)^{\frac1m}\Big)}n.
\]
By the definition of $\phi_n$, $F_n\big((t/n)^{1/m}\big)/n=\phi_n(t)-\ln t$ for every $t\in(0,1)$. Taking $t=\lambda\mp\varepsilon$ gives
\[
\phi_n(\lambda-\varepsilon)-\ln(\lambda-\varepsilon)\ \le\ -\frac{\ln Z_n(\rho_n)}{n}\ \le\ \phi_n(\lambda+\varepsilon)-\ln(\lambda+\varepsilon)\ .
\]
Letting $n\to\infty$ and then $\varepsilon\downarrow0$, continuity of $\phi$ shows that $-\frac1n\ln Z_n(\rho_n)\to\phi(\lambda)-\ln\lambda$. The same argument, with $n$ replaced by $N_n$, applies to integers $N_n\to\infty$ and radii $\rho_n$ with $N_n\rho_n^m\to\lambda$, because $\phi_N(t)\to\phi(t)$ as $N\to\infty$ for every $t\in(0,1)$, and gives $-\frac1{N_n}\ln Z_{N_n}(\rho_n)\to\phi(\lambda)-\ln\lambda$. So the limit $\tau_{m,\lambda}=(\phi(\lambda)-\ln\lambda)/\ln2$ exists, depends only on $m$ and $\lambda$, is finite by Step~2, is continuous, and is nondecreasing because $F_n\big((\lambda/n)^{1/m}\big)/n$ is nondecreasing in $\lambda$ for each $n$.

\medskip\noindent\emph{Positivity.} Let $L=\lceil1/\rho_n\rceil$ and $N=L^m$, and partition $\T^m$ into $N$ half-open cubes of side $1/L\le\rho_n$. Two points in the same cube are at distance less than $\rho_n$, so points that are pairwise more than $\rho_n$ apart lie in distinct cubes. Add the points one at a time, and let $D_k$ be the event that $X_1,\dots,X_k$ lie in distinct cells. Given $D_{k}$, the $(k+1)$-st point is uniform and independent of the first $k$ points, which occupy $k$ cells, each of volume $1/N$. It lies in a new cell with probability $(1-k/N)_+$, so
\[
\Pr(D_{k+1}\mid D_k)=\Big(1-\frac kN\Big)_+
\]
and $\Pr(D_1)=1$. Multiplying over $k$ gives
\[
Z_n(\rho_n)\le\Pr(D_n)=\prod_{k=0}^{n-1}\Big(1-\frac kN\Big)_+,
\]
and since $-\ln(1-x)\ge x$, 
\[
-\ln Z_n(\rho_n)\ge\sum_{k=0}^{n-1}\frac kN=\frac{n(n-1)}{2N}.
\]
Now $\rho_n\to0$ because $n\rho_n^m\to\lambda$, so $N\le\rho_n^{-m}(1+\rho_n)^m$ and $N/n\to1/\lambda$ at most. Therefore $\tau_{m,\lambda}\ge(\lambda/2)\log_2e>0$.
\end{proof}

\begin{proof}[Proof of Theorem~\ref{thm:renyi-thermo}]
Throughout, $\lambda_n\eqdef nr_n^m\to\lambda$, so that $r_n^m=\lambda_n/n$ and $r_n=O(n^{-1/m})\to0$. We use the following elementary facts.
\begin{itemize}
\item By definition,
\[H_\infty(G_n)=-\log_2\max_g\Pr(G_n=g),\qquad H_2(G_n)=-\log_2\sum_g\Pr(G_n=g)^2.\]
\item $Z_K(r_n)$ is nonincreasing in $K$: removing one of $K+1$ points that are pairwise more than $r_n$ apart leaves $K$ such points, so $Z_{K+1}(r_n)\le Z_K(r_n)$.
\item The empty graph has probability $Z_n(r_n)$. Hence
\[\max_g\Pr(G_n=g)\ge Z_n(r_n),\qquad\sum_g\Pr(G_n=g)^2\ge Z_n(r_n)^2,\]
that is,
\begin{equation}\label{eq:emptyupper}
H_\infty(G_n)\le-\log_2 Z_n(r_n),\qquad H_2(G_n)\le-2\log_2 Z_n(r_n).
\end{equation}
\end{itemize}

\medskip\noindent\emph{Part~1 ($\lambda>1$), lower bound.} Since $r_n\to0$, we have $r_n<1/3$ for large $n$, so Lemma~\ref{lem:cover} applies once $N_{r_n}\le n$. Because $\lceil1/r_n\rceil\le1/r_n+1$ and $r_n^{-m}=n/\lambda_n$,
\[
N_{r_n}\le\Big(\frac1{r_n}+1\Big)^m=\frac n{\lambda_n}(1+r_n)^m=\frac n{\lambda_n}+O\big(n^{1-\frac1m}\big).
\]
As $\lambda_n\to\lambda>1$, this gives $N_{r_n}\le n$ for large $n$, and
\[
n-N_{r_n}\ge n\Big(1-\frac1{\lambda_n}\Big)-O\big(n^{1-\frac1m}\big).
\]
Next,
\[
m\log_2\frac1{r_n}=\log_2(r_n^{-m})=\log_2 n-\log_2\lambda_n=\log_2 n-O(1).
\]
Finally, $x\mapsto x\log_2(en/x)$ is increasing on $(0,n]$ and $N_{r_n}\le n$, so
\[
N_{r_n}\log_2\frac{en}{N_{r_n}}\le n\log_2 e=O(n).
\]
Lemma~\ref{lem:cover} therefore gives, for every graph $g$,
\[
\log_2\frac1{\Pr(G_n=g)}\ge(n-N_{r_n})\big(\log_2 n-O(1)\big)-O(n)\ge\Big(1-\frac1{\lambda_n}\Big)n\log_2 n-O(n).
\]
Taking the minimum over $g$ gives
\[
H_\infty(G_n)\ge\Big(1-\frac1{\lambda_n}\Big)\,n\log_2 n-O(n).
\]
Since $\lambda_n\to\lambda$, this is $(1-1/\lambda)\,n\log_2 n\,(1-o(1))$, and $H_2(G_n)\ge H_\infty(G_n)$ by~\eqref{eq:renyi-order}.

\medskip\noindent\emph{Part~1 ($\lambda>1$), upper bound.} Fix $\eta,\alpha\in(0,1/4]$. We check the hypotheses of Lemma~\ref{lem:gasclusters} for large $n$: $(1-\eta)(1-\alpha)<1<\lambda_n$ because $\lambda_n\to\lambda>1$; and $4r_n\le\alpha$ and $(2m+8)\,r_n\le\eta$ because $r_n\to0$. The lemma gives
\begin{gather*}
H_2(G_n)\le2n\Big(3+m\log_2\frac{4m}\eta\Big)+D_n\Big(\log_2 n+2m\log_24+2\log_2\frac1\alpha\Big),\\
D_n=\frac{(\lambda_n-1+\eta+\alpha)\,n}{\lambda_n}+1.
\end{gather*}
Here $\eta$ and $\alpha$ are fixed, so the first term and the constants in the second bracket are $O(n)$ and $O(1)$ respectively, and
\[
D_n\log_2 n=\frac{\lambda_n-1+\eta+\alpha}{\lambda_n}\,n\log_2 n+O(\log_2 n).
\]
Dividing by $n\log_2 n$ and letting $n\to\infty$ gives
\[
\limsup_{n\to\infty}\frac{H_2(G_n)}{n\log_2 n}\le\frac{\lambda-1+\eta+\alpha}\lambda.
\]
Letting $\eta\downarrow0$ and $\alpha\downarrow0$ gives
\[\limsup\frac{H_2}{n\log_2 n}\le1-\frac1\lambda.\]
By~\eqref{eq:renyi-order}, $H_\infty\le H_2$, so the same bound holds for $H_\infty$. Together with the lower bound,
\[
H_2(G_n)\sim H_\infty(G_n)\sim\Big(1-\frac1\lambda\Big)\,n\log_2 n.
\]

\medskip\noindent\emph{Part~2 ($\lambda<1$), upper bounds.} By Proposition~\ref{lem:hardcube} applied with $\rho_n=r_n$,
\[
-\log_2 Z_n(r_n)=\tau_{m,\lambda}\,n+o(n),
\]
where $\tau_{m,\lambda}$ is defined in~\eqref{eq:tau}. Hence~\eqref{eq:emptyupper} gives
\[H_\infty(G_n)\le\tau_{m,\lambda}\,n+o(n),\qquad H_2(G_n)\le2\tau_{m,\lambda}\,n+o(n).\]

\medskip\noindent\emph{Part~2 ($\lambda<1$), lower bound for $H_\infty$.} Let $g$ be a graph on $[n]$ with $K$ components, and put $j=n-K$. Fix a spanning forest of $g$ with one root in each component. On the event $\{G_n=g\}$, the roots of different components are non-adjacent, that is, pairwise more than $r_n$ apart, and every non-root vertex lies within distance $r_n$ of its parent. Integrating out the non-root vertices from the leaves towards the roots, each one is confined to a ball of volume $(2r_n)^m$, and then the roots are integrated against the non-adjacency constraint. This gives, as in the first claim of Lemma~\ref{lem:collide},
\begin{equation}\label{eq:gbound}
\Pr(G_n=g)\le Z_K(r_n)\,(2r_n)^{mj}.
\end{equation}
Fix $\varepsilon\in(0,1)$; then $(1-\varepsilon)\lambda<1$ because $\lambda<1$. Two cases arise.
\begin{itemize}
\item \emph{$j\ge n/\log_2\log_2 n$.} Then $(2r_n)^m=2^m\lambda_n/n$, so
\[
(2r_n)^{mj}=\Big(\frac{2^m\lambda_n}n\Big)^j=2^{-j(\log_2 n-\log_2(2^m\lambda_n))}\le2^{-\frac{n\log_2 n}{\log_2\log_2 n}(1-o(1))}=2^{-\omega(n)},
\]
and $Z_K\le1$, so~\eqref{eq:gbound} gives
\[
\Pr(G_n=g)\le2^{-\omega(n)}.
\]
\item \emph{$j<n/\log_2\log_2 n$.} Then $K=n-j\ge(1-\varepsilon)n$ for large $n$, and since $Z_K$ is nonincreasing in $K$ and $(2r_n)^{mj}\le1$, \eqref{eq:gbound} gives
\[\Pr(G_n=g)\le Z_{n'}(r_n),\]
where $n'=\lceil(1-\varepsilon)n\rceil$. Moreover
\[
n'r_n^m=\frac{n'}n\lambda_n\to(1-\varepsilon)\lambda<1,
\]
so Proposition~\ref{lem:hardcube} applies to $n'$ points at radius $r_n$ (note that $n'\to\infty$ as $n\to\infty$) and gives
\[
-\log_2 Z_{n'}(r_n)=\tau_{m,(1-\varepsilon)\lambda}\,n'+o(n)\ge(1-\varepsilon)\,\tau_{m,(1-\varepsilon)\lambda}\,n-o(n).
\]

\end{itemize}
In both cases,
\[
\max_g\Pr(G_n=g)\le2^{-(1-\varepsilon)\tau_{m,(1-\varepsilon)\lambda}\,n+o(n)},
\]
that is,
\[
\liminf\frac{H_\infty(G_n)}n\ge(1-\varepsilon)\,\tau_{m,(1-\varepsilon)\lambda}.
\]
Letting $\varepsilon\downarrow0$ and using the continuity of $\lambda\mapsto\tau_{m,\lambda}$ on $(0,1)$ gives
\[
H_\infty(G_n)\ge\tau_{m,\lambda}\,n-o(n).
\]
Together with the upper bound, $H_\infty(G_n)=\tau_{m,\lambda}\,n+o(n)$.

\medskip\noindent\emph{Part~2 ($\lambda<1$), lower bound for $H_2$.} By Lemma~\ref{lem:collide},
\[
\sum_g\Pr(G_n=g)^2\le(n+1)\sum_{j=0}^n\Big(\frac{4e^2a_n^2}j\Big)^jZ_{n-j}(r_n)^2,\qquad a_n=n(2r_n)^m=2^m\lambda_n,
\]
where the term with $j=0$ is $Z_n(r_n)^2$. Since $a_n\to2^m\lambda$, the constant $C\eqdef\sup_n4e^2a_n^2$ is finite. Fix $\delta\in(0,1)$ and put $n_\delta=n-\lfloor\delta n\rfloor$, so that $n_\delta/n\to1-\delta$ and $n_\delta r_n^m\to(1-\delta)\lambda<1$. By Proposition~\ref{lem:hardcube},
\begin{equation}\label{eq:nd}
-\log_2 Z_{n_\delta}(r_n)=\tau_{m,(1-\delta)\lambda}\,n_\delta+o(n)=(1-\delta)\,\tau_{m,(1-\delta)\lambda}\,n+o(n).
\end{equation}
We split the sum over $j$.
\begin{itemize}
\item \emph{$0\le j\le\delta n$.} Then $n-j\ge n_\delta$, so $Z_{n-j}(r_n)\le Z_{n_\delta}(r_n)$ by monotonicity. Since $\sum_{j\ge1}(C/j)^j<\infty$ (the $j$-th root of the $j$-th term is $C/j\to0$), these terms contribute at most
\[
(n+1)\big(1+\sum_{j\ge1}\Big(\frac Cj\Big)^j\big)Z_{n_\delta}(r_n)^2=O(n)\,Z_{n_\delta}(r_n)^2.
\]

\item \emph{$\delta n<j\le n$.} Then $C/j<C/(\delta n)<1$ for large $n$, so 
\[
\Big(\frac Cj\Big)^j\le\Big(\frac C{\delta n}\Big)^j\le\Big(\frac C{\delta n}\Big)^{\delta n}.
\]
Also $Z_{n-j}\le1$, and there are at most $n$ such $j$. These terms therefore contribute at most
\[
(n+1)\,n\,\Big(\frac C{\delta n}\Big)^{\delta n}=2^{-\delta n\log_2 n+O(n)}=2^{-\Omega(n\log_2 n)}.
\]
This is negligible compared with 
\[
Z_{n_\delta}(r_n)^2\ge Z_n(r_n)^2=2^{-2\tau_{m,\lambda}n+o(n)}=2^{-O(n)},
\]
so these terms contribute $o(1)\cdot Z_{n_\delta}(r_n)^2$.
\end{itemize}
Combining the two cases,
\[
\sum_g\Pr(G_n=g)^2=O\big(n\,Z_{n_\delta}(r_n)^2\big),
\]
and by~\eqref{eq:nd},
\[
H_2(G_n)\ge-\log_2 O(n)-2\log_2 Z_{n_\delta}(r_n)\ge2(1-\delta)\,\tau_{m,(1-\delta)\lambda}\,n-o(n).
\]
Letting $\delta\downarrow0$ and using the continuity of $\lambda\mapsto\tau_{m,\lambda}$ gives
\[H_2(G_n)\ge2\tau_{m,\lambda}\,n-o(n).\]
Together with the upper bound, $H_2(G_n)=2\tau_{m,\lambda}\,n+o(n)$.
\end{proof}

\begin{proof}[Proof of Theorem~\ref{thm:renyi-critical}]
Put $\lambda_n=nr_n^m\to1$ and $\epsilon_n=1-\lambda_n$, so that $\delta_n=(-\epsilon_n)_+$, and note that $\ell_n\to\infty$, $\ell_n\le\log_2\log_2 n$ and $\ell_n\le\log_2(1/\epsilon_n)$ when $\epsilon_n>0$. For $\kappa\in\{1,2\}$ put
\[
U_\kappa=\kappa m\ell_n+\delta_n\log_2 n,
\]
so that $U_\kappa\to\infty$ and $U_\kappa=o(\log_2 n)$.

\emph{Upper bounds.} Suppose first that $\epsilon_n\ge1/\log_2 n$. Then $1-\lambda_n^{1/m}\ge\epsilon_n/m$ by concavity of $t\mapsto t^{1/m}$. Let $a=1/\lceil n^{1/m}\rceil$. Then
\[
\frac{r_n}a=r_n\lceil n^{\frac1m}\rceil\le r_nn^{\frac1m}+r_n=\lambda_n^{\frac1m}+r_n,
\]
so 
\[
1-\frac{r_n}a\ge\frac{\epsilon_n}m-r_n\ge\frac{\epsilon_n}{2m}>0.
\]
Here $r_n\le\epsilon_n/(2m)$ for large $n$, since $r_n=O(n^{-1/m})$ and $\epsilon_n\ge1/\log_2 n$. In particular $a>r_n$, so Lemma~\ref{lem:zlower}(b) applies and gives $Z_n(r_n)\ge n!\,(a-r_n)^{mn}$. Moreover $a-r_n=a\big(1-\frac{r_n}a\big)\ge a\,\frac{\epsilon_n}{2m}$, so
\[
-\log_2 Z_n(r_n)\le-\log_2 n!+mn\log_2\frac1a+mn\log_2\frac{2m}{\epsilon_n}.
\]
We bound the first two terms by
\[\log_2 n!\ge n\log_2\frac ne,\qquad mn\log_2\frac1a\le n\log_2 n+O(n^{1-\frac1m}),
\]
where the second estimate uses $\frac1a=\lceil n^{1/m}\rceil\le n^{1/m}+1$ and $\log_2(1+x)\le x\log_2 e$. Hence
\[
-\log_2 n!+mn\log_2\frac1a\le n\log_2 e+O\big(n^{1-\frac1m}\big)=O(n),
\]
and
\[
-\log_2 Z_n(r_n)\le mn\log_2\frac{2m}{\epsilon_n}+O(n).
\]
Finally, $\epsilon_n\ge1/\log_2 n$ gives $\frac1{\epsilon_n}\le\log_2 n$, so $\ell_n=\log_2\frac1{\epsilon_n}$ and
\[
mn\log_2\frac{2m}{\epsilon_n}=mn\ell_n+mn\log_2(2m).
\]
Therefore
\[
-\log_2 Z_n(r_n)\le mn\ell_n+O(n).
\]
The empty graph gives
\[H_\infty\le-\log_2 Z_n(r_n),\qquad H_2\le-2\log_2 Z_n(r_n).\]

Suppose next that $\epsilon_n<1/\log_2 n$, so that $\ell_n=\log_2\log_2 n$. Apply Lemma~\ref{lem:gasclusters} with $\eta=\alpha=1/\log_2 n$ for $H_2$, and with $\eta=m/\log_2 n$ and $\alpha=4r_n$ for $H_\infty$. Its conditions hold for large $n$, because $(1-1/\log_2 n)^2\le1-1/\log_2 n<\lambda_n$ and $r_n=O(n^{-1/m})$. Since
\[
\frac{\lambda_n-1+\eta+\alpha}{\lambda_n}\le\delta_n+2(\eta+\alpha),
\]
it gives
\begin{align*}
H_\infty&\le mn\log_2\log_2 n+(1+o(1))\,\delta_n\,n\log_2 n+O(n),\\
H_2&\le2mn\log_2\log_2 n+(1+o(1))\,\delta_n\,n\log_2 n+O(n).
\end{align*}
In both cases the $O(n)$ terms are $o(n\ell_n)$, which proves the upper bounds.

\emph{Lower bounds.} Let $L=\lceil1/r_n\rceil$. Since $r_n^{-m}=n/\lambda_n$ and $(1+r_n)^m\le1+2mr_n$ for large $n$,
\[
\frac n{\lambda_n}\ \le\ L^m\ \le\ \Big(1+\frac1{r_n}\Big)^m\ \le\ \frac n{\lambda_n}\,(1+2mr_n).
\]
For $0\le j\le n$, put $x=j/n$ and
\[\sigma_j=\frac{L^m-n+j}n=\frac{L^m}n-1+x.\]
Since $L^m/n\le(1+2mr_n)/\lambda_n$ and $1-\lambda_n=\epsilon_n$,
\[
\sigma_j\le\frac{\epsilon_n+2mr_n}{\lambda_n}+x.
\]
We apply Lemma~\ref{lem:grid} with $K=n-j$, which is allowed since $r_n\le1/3$ for large $n$. Here $L^m-K=n\sigma_j$ and $K=n(1-x)$, so $Z_{n-j}(r_n)=0$ unless $\sigma_j>0$, and for $j<n$ and $\sigma_j>0$,
\[
Z_{n-j}(r_n)\le\Big(\frac{e\,\sigma_j}{1-x}\Big)^{m(n-j)}.
\]
Since $Z_{n-j}(r_n)\le1$, taking $-\log_2$ gives
\[
-\log_2 Z_{n-j}(r_n)\ \ge\ m\,(n-j)\log_2^+\frac{1-x}{e\,\sigma_j},
\]
where $\log_2^+y=\max\{\log_2y,0\}$ and $\log_2 0=-\infty$. For $j=n$, both sides are $0$, since $Z_0(r_n)=1$ and $\log_2^+0=0$. By Lemma~\ref{lem:collide},
\[\Pr(G_n=g)\le Z_{n-j}(r_n)(2r_n)^{mj}\]
for every graph with $n-j$ components, and
\[\sum_g\Pr(G_n=g)^2\le(n+1)\sum_{j=0}^n\Big(\frac Cj\Big)^jZ_{n-j}(r_n)^2,\]
with $a_n=n(2r_n)^m\to2^m$ and $C\eqdef\sup_n4e^2a_n^2<\infty$. We have $(2r_n)^m=2^m\lambda_n/n$, and
\[j\log_2\frac jC=j\log_2\frac nC+n\cdot\frac jn\log_2\frac jn\ge j\log_2\frac nC-n\log_2 e\]
because $x\log_2 x\ge-\log_2 e$ for $x\in[0,1]$ (with $0\log_2 0=0$). Put $\beta_n=\log_2 n-c$ with $c=\max\{m+1,\log_2 C\}$, so that for large $n$
\[\beta_n\le\log_2\frac n{2^m\lambda_n},\qquad \beta_n\le\log_2\frac nC.\]
For $\kappa\in\{1,2\}$ and $j$ with $\sigma_j>0$ let
\[
\Phi_\kappa(j)=n\Big(x\beta_n+\kappa m\,(1-x)\log_2^+\frac{1-x}{e\,\sigma_j}\Big).
\]
A graph with $n-j$ components has probability $0$ if $\sigma_j\le0$, because then $Z_{n-j}(r_n)=0$. If $\sigma_j>0$, then the first bound above, $(2r_n)^m=2^m\lambda_n/n$ and $\beta_n\le\log_2\frac n{2^m\lambda_n}$ give
\[
-\log_2\Pr(G_n=g)\ge-\log_2 Z_{n-j}(r_n)+j\log_2\frac n{2^m\lambda_n}\ge m(n-j)\log_2^+\frac{1-x}{e\,\sigma_j}+j\beta_n=\Phi_1(j).
\]
Hence
\[H_\infty\ge\min_j\Phi_1(j),\]
where the minimum is over $j$ with $\sigma_j>0$. For the collision entropy, each of the $n+1$ terms in the second bound is at most the largest one, so
\[
H_2\ge-2\log_2(n+1)+\min_j\Big(j\log_2\frac jC-2\log_2 Z_{n-j}(r_n)\Big).
\]
Since $j\log_2\frac jC\ge j\beta_n-n\log_2e$ (by the display above and $\beta_n\le\log_2\frac nC$) and
\[
-2\log_2 Z_{n-j}(r_n)\ge2m(n-j)\log_2^+\frac{1-x}{e\,\sigma_j},
\]
the bracket is at least $\Phi_2(j)-n\log_2 e$. Therefore
\[H_2\ge\min_j\Phi_2(j)-O(n),\]
where again the minimum is over $j$ with $\sigma_j>0$.
Since $U_\kappa\to\infty$, it suffices to show that
\[
\Phi_\kappa(j)\ge(1-o(1))\,nU_\kappa
\]
uniformly in $j$.

Let $x_0=(\delta_n-2mr_n)_+/\lambda_n$. If $\sigma_j>0$, then $x\ge x_0$. Indeed, if $\delta_n\le2mr_n$ then $x_0=0\le x$. Otherwise $\delta_n>0$, so $\epsilon_n=-\delta_n$ and $0<\sigma_j\le x-(\delta_n-2mr_n)/\lambda_n$, which gives $x>x_0$. Write $x=x_0+y$ with $y\ge0$. Since $\lambda_n\to1$ and $r_n\log_2 n\to0$, we have
\[
x_0\beta_n\ge(1-o(1))\,\delta_n\log_2 n-o(1).
\]
Put $y_1=3\kappa m\log_2\log_2 n/\log_2 n$.
\begin{itemize}
\item If $y\ge y_1$, then
\[
y\beta_n\ge(3-o(1))\,\kappa m\log_2\log_2 n\ge\kappa m\ell_n
\]
for large $n$. The second term of $\Phi_\kappa(j)$ is nonnegative, so $\Phi_\kappa(j)\ge nx\beta_n$, and $U_\kappa\to\infty$ absorbs the $-o(1)$ in the bound for $x_0\beta_n$. Hence
\[
\Phi_\kappa(j)\ge n\,(x_0\beta_n+y\beta_n)\ge(1-o(1))\,nU_\kappa.
\]

\item If $y<y_1$, then $x<\chi_n\eqdef x_0+y_1\to0$. Moreover, $\sigma_j\le s_0+y$, where $s_0=((\epsilon_n)_++2mr_n)/\lambda_n$, because $(\epsilon_n+2mr_n)/\lambda_n+x_0\le s_0$ in each of the cases $\delta_n>2mr_n$, $0<\delta_n\le2mr_n$ and $\delta_n=0$. Since $\log_2^+$ is nondecreasing and nonnegative,
\[
\log_2^+\frac{1-x}{e\,\sigma_j}\ge\log_2^+\frac{1-\chi_n}{e\,(s_0+y)}\ge\log_2\frac{1-\chi_n}{e\,(s_0+y)},
\]
and $1-x>1-\chi_n$. It follows that, with $\kappa'=\kappa m(1-\chi_n)$,
\[
\frac{\Phi_\kappa(j)}n\ \ge\ x_0\beta_n+y\beta_n+\kappa'\log_2\frac1{s_0+y}-\kappa'\log_2\frac e{1-\chi_n}.
\]
The function
\[
y\mapsto y\beta_n+\kappa'\log_2\frac1{s_0+y}
\]
is convex on $[0,\infty)$, and its minimum is at least
\[
\kappa'\log_2\min\Big\{\frac1{s_0},\frac{\beta_n}{\kappa'\log_2 e}\Big\}.
\]
Here
\[
\log_2\frac{\beta_n}{\kappa'\log_2 e}\ge\log_2\log_2 n-O(1).
\]
Moreover, $\log_2(1/s_0)\ge\ell_n-O(1)$. Recall $s_0=((\epsilon_n)_++2mr_n)/\lambda_n$ and $\ell_n=\log_2\min\{1/(\epsilon_n)_+,\log_2 n\}$.
\begin{itemize}
\item If $(\epsilon_n)_+\ge2mr_n$, then $s_0\le2(\epsilon_n)_+/\lambda_n$, so
\[
\log_2\frac1{s_0}\ge\log_2\frac1{(\epsilon_n)_+}-\log_2\frac2{\lambda_n}\ge\ell_n-O(1),
\]
because $\ell_n\le\log_2\frac1{(\epsilon_n)_+}$ and $\lambda_n\to1$.
\item If $(\epsilon_n)_+<2mr_n$, then $s_0<4mr_n/\lambda_n$, so $\frac1{s_0}>\frac{\lambda_n}{4mr_n}\ge\log_2 n$ for large $n$, since $r_n=O(n^{-1/m})$. Hence $\log_2\frac1{s_0}\ge\log_2\log_2 n\ge\ell_n$.
\end{itemize} Since $\ell_n\le\log_2\log_2 n$ and $\ell_n\to\infty$, we get
\[
\frac{\Phi_\kappa(j)}n\ge x_0\beta_n+(1-o(1))\,\kappa m\ell_n\ge(1-o(1))\,U_\kappa.
\]

\end{itemize}
This proves the lower bounds.
\end{proof}

In the sparse regime we use Suen's inequality, which bounds the probability that none of a family of dependent indicator events occurs. Here the indicators are the events $\{i\sim j\}$.

\begin{theorem}[Suen's inequality, in Janson's form~{\cite[Thm.~2]{Janson}}]\label{thm:suen}
Let $(I_a)_{a\in\mathcal J}$ be a finite family of indicator random variables, and let $S=\sum_aI_a$. Let $\mathfrak D$ be a graph on $\mathcal J$ such that, whenever $J_1,J_2\subseteq\mathcal J$ are disjoint and no edge of $\mathfrak D$ joins $J_1$ and $J_2$, the families $(I_a)_{a\in J_1}$ and $(I_b)_{b\in J_2}$ are independent. Write $a\sim b$ if $a$ and $b$ are adjacent in $\mathfrak D$, and put
\[
\Delta=\sum_{\{a,b\}:\,a\sim b}\E(I_aI_b),\qquad \delta=\max_{a}\sum_{b\sim a}\E I_b,
\]
where the first sum is over unordered adjacent pairs. Then 
\[
\Pr(S=0)\le\exp\big(-\E S+\Delta e^{2\delta}\big).
\]

\end{theorem}

\begin{proof}[Proof of Theorem~\ref{thm:renyi-sparse}]
Write $\epsilon_n=n(2r_n)^m\to0$ and $\mu_n=\binom n2(2r_n)^m\sim2^{m-1}n^2r_n^m$. The claim is equivalent to
\[
H_\infty=\mu_n\log_2 e\,(1+o(1)),\qquad H_2=2\mu_n\log_2 e\,(1+o(1)).
\]

\emph{Upper bounds.} Lemma~\ref{lem:zlower}(a) gives
\[
Z_n(r_n)\ge\prod_{k=1}^n\big(1-(k-1)(2r_n)^m\big).
\]
Since $-\log_2(1-x)\le(x+x^2)\log_2 e$ for $x\le1/2$, this gives
\[
-\log_2 Z_n(r_n)\le\mu_n(1+\epsilon_n)\log_2 e.
\]
Hence
\[
H_\infty\le-\log_2 Z_n(r_n)\le\mu_n\log_2 e\,(1+o(1)),
\]
and $H_2\le2H_\infty$.

\emph{Lower bound for $H_2$.} Group the graphs $g$ according to their set $V$ of non-isolated vertices, with $|V|=t$. Fix $V$ and a graph $g$ with $V(g)=V$, and put $h=g[V]$. On $\{G_n=g\}$ we have $G_n[V]=h$, and $G_n$ has no edges inside $[n]\setminus V$, since every vertex outside $V$ is isolated in $g$. These two events involve disjoint sets of points, so they are independent, and hence
\[
p(g)\le\Pr(G_n[V]=h)\,Z_{n-t}(r_n).
\]
All edges of $g$ lie inside $V$, so $g$ is determined by $h$, and $h$ has no isolated vertex because $V$ is the set of non-isolated vertices of $g$. Squaring and writing
\[
\Pr(G_n[V]=h)^2\le\max_{h'}\Pr(G_n[V]=h')\cdot\Pr(G_n[V]=h),
\]
we obtain
\[
\sum_{g:\,V(g)=V}p(g)^2\le Z_{n-t}(r_n)^2\,\max_{h'}\Pr(G_n[V]=h')\sum_h\Pr(G_n[V]=h).
\]
The events $\{G_n[V]=h\}$ are disjoint for different $h$, so the last sum equals $\Pr\big(G_n[V]\text{ has no isolated vertex}\big)$, and
\[
\sum_{g:\,V(g)=V}p(g)^2\le Z_{n-t}(r_n)^2\,\max_h\Pr(G_n[V]=h)\cdot\Pr\big(G_n[V]\text{ has no isolated vertex}\big),
\]
where the maximum is over graphs $h$ on $V$ without isolated vertices.
\begin{itemize}
\item \emph{The maximum.} By the spanning-forest bound, 
\[
\Pr(G_n[V]=h)\le(2r_n)^{m(t-K(h))}\le(2r_n)^{\frac{mt}2},
\]
where $K(h)$ is the number of connected components of $h$, and the last inequality holds since every component of $h$ has at least two vertices, so $K(h)\le t/2$.
\item \emph{The second factor.} Suppose $G_n[V]$ has no isolated vertex. Then every vertex of $V$ has a neighbor in $V$, and we choose one such neighbor for each vertex. Let $F$ be the graph on $V$ whose edges join each vertex to its chosen neighbor. Each vertex has at most $t$ choices of a neighbor, so in total there are at most $t^t$ such graphs $F$, and $G_n[V]$ contains at least one of them. By the union bound it suffices to bound, for a fixed $F$, the probability $P_F$ that all edges of $F$ are present in $G_n$. Every vertex of $V$ lies on an edge of $F$, so every component of $F$ has at least two vertices, and $F$ has at most $t/2$ components. A spanning forest of $F$ has $t-K(F)\ge t/2$ edges, where $K(F)$ is the number of components of $F$, and all of them must be edges of $G_n$. By the spanning-forest bound, as in the previous item,
\[
P_F\le(2r_n)^{m(t-K(F))}\le(2r_n)^{\frac{mt}2}.
\]
Hence the second factor is at most $t^t(2r_n)^{mt/2}$. For $t=1$ a vertex of $V$ cannot have a neighbor in $V$, so the factor is $0$.
\end{itemize}
Combining the two bullets, for every $V$ with $|V|=t$,
\[
\sum_{g:\,V(g)=V}p(g)^2\le Z_{n-t}(r_n)^2\,(2r_n)^{\frac{mt}2}\cdot t^t(2r_n)^{\frac{mt}2}=Z_{n-t}(r_n)^2\,t^t(2r_n)^{mt}.
\]
There are $\binom nt$ sets $V$ of size $t$, and $\binom nt\le(en/t)^t$ for $t\ge1$, so
\[
\binom nt\,t^t(2r_n)^{mt}\le\Big(\frac{en}t\Big)^tt^t(2r_n)^{mt}=\big(e\,n(2r_n)^m\big)^t=(e\,\epsilon_n)^t.
\]
The graphs with exactly $t$ non-isolated vertices therefore contribute at most $(e\,\epsilon_n)^tZ_{n-t}(r_n)^2$ to $\sum_gp(g)^2$. For $t=0$ the only graph is the empty graph, which contributes $Z_n(r_n)^2$, in agreement with this bound, and for $t=1$ there is no such graph. Summing over $t$ gives
\[
\sum_gp(g)^2\le\sum_{\substack{0\le t\le n\\t\ne1}}\big(e\,\epsilon_n\big)^tZ_{n-t}(r_n)^2.
\]
The events $\{i\sim j\}$ have a dependency graph in which two pairs are joined when they share a vertex, and two edges at a common vertex are independent. Suen's inequality (Theorem~\ref{thm:suen}), applied to the indicators $A_{ij}$ of $\{i\sim j\}$, $1\le i<j\le s$, for the $\binom s2$ pairs among $s$ points, therefore gives
\[
Z_s(r_n)\ \le\ \exp\big(-\mu_s+s^3(2r_n)^{2m}e^{4\epsilon_n}\big).
\]
Indeed, here $\E S=\mu_s$. Each pair is adjacent in the dependency graph to $2(s-2)$ other pairs, so $\delta\le2s(2r_n)^m\le2\epsilon_n$ for $s\le n$. There are $s\binom{s-1}2\le s^3/2$ unordered pairs of pairs sharing a vertex, and $\E(A_{ij}A_{ik})=(2r_n)^{2m}$ for each of them by independence, so 
\[\Delta\le\frac12s^3(2r_n)^{2m},\qquad \Delta e^{2\delta}\le s^3(2r_n)^{2m}e^{4\epsilon_n}.
\]

We simplify this bound for $s=n-t$. Since
\[
\binom n2-\binom{n-t}2=\frac t2(2n-t-1)\le tn,
\]
the mean satisfies
\[
\mu_{n-t}=\binom{n-t}2(2r_n)^m\ge\mu_n-tn(2r_n)^m=\mu_n-t\epsilon_n.
\]
For the error term, $n^2(2r_n)^m=\frac{2n}{n-1}\mu_n\le4\mu_n$ for $n\ge2$, so
\[
n^3(2r_n)^{2m}=\epsilon_n\,n^2(2r_n)^m\le4\epsilon_n\mu_n=o(\mu_n),
\]
because $\epsilon_n\to0$. Put $\eta_n=4\epsilon_ne^{4\epsilon_n}\to0$. Then for every $0\le t\le n$,
\[
(n-t)^3(2r_n)^{2m}e^{4\epsilon_n}\le n^3(2r_n)^{2m}e^{4\epsilon_n}\le\eta_n\mu_n,
\]
and therefore
\[
Z_{n-t}(r_n)^2\le\exp\big(-2\mu_{n-t}+2\eta_n\mu_n\big)\le e^{-2\mu_n(1-\eta_n)}\,e^{2t\epsilon_n}.
\]
Substituting this into the bound
\[
\sum_gp(g)^2\le\sum_{0\le t\le n,\,t\ne1}(e\,\epsilon_n)^tZ_{n-t}(r_n)^2,
\]
and treating $t=0$ (where $e^{2t\epsilon_n}=1$) separately from $2\le t\le n$, we obtain
\[
\sum_gp(g)^2\le e^{-2\mu_n(1-\eta_n)}\Big(1+\sum_{t=2}^n\big(e\,\epsilon_ne^{2\epsilon_n}\big)^t\Big).
\]
Put $x_n=e\,\epsilon_ne^{2\epsilon_n}\to0$. For $x_n\le1/2$,
\[
\sum_{t=2}^nx_n^t\le\sum_{t\ge2}x_n^t=\frac{x_n^2}{1-x_n}\le2x_n^2=O(\epsilon_n^2).
\]
Hence, with $\eta_n=o(1)$,
\[
\sum_gp(g)^2\le e^{-2\mu_n(1-o(1))}\big(1+O(\epsilon_n^2)\big).
\]
Since $\epsilon_n^2=O(\mu_n(2r_n)^m)=o(\mu_n)$, it follows that $H_2\ge2\mu_n\log_2 e\,(1-o(1))$. This holds whether $\mu_n$ tends to $0$, stays bounded or tends to infinity.

\emph{Lower bound for $H_\infty$.} By~\eqref{eq:renyi-order}, $H_\infty\ge H_2/2$.
\end{proof}

\begin{acks}[Acknowledgments]
During the preparation of this work, the author used Anthropic's Claude Opus 5.5 Max interactively to detail the technical proofs and refine the language. The author reviewed, revised, and edited the content as needed and takes full responsibility for the content of the manuscript.
\end{acks}

\end{document}